\documentclass{article}

    \PassOptionsToPackage{numbers, compress}{natbib}

 \usepackage[main, final]{neurips_2026}

\usepackage{comment}
\usepackage[utf8]{inputenc} %
\usepackage[T1]{fontenc}    %
\usepackage{hyperref}       %
\usepackage{url}            %
\usepackage{booktabs}       %
\usepackage{amsfonts}       %
\usepackage{nicefrac}       %
\usepackage{microtype}      %
\usepackage{xcolor}         %
\usepackage{wrapfig}
\usepackage{subcaption}

\newcommand{\efficientparagraph}[1]{\noindent\textbf{#1.}\hspace{0.5em}}

\newcommand{\keepcomments}{0} 
\ifnum\keepcomments=1
\newcommand{\pl}[1]{{\color{pink}{Peihan: #1}}}
\newcommand{\ac}[1]{{\color{blue}{Alison: #1}}}
\newcommand{\rc}[1]{{\color{red}{Rachel: #1}}}
\newcommand{\ml}[1]{{\color{orange}{Mathias: #1}}}
\newcommand{\rg}[1]{{\color{green}{Roxana: #1}}}
\newcommand{\pierre}[1]{{\color{purple}{Pierre: #1}}}
\newcommand{\mc}[1]{{\color{magenta}{Mark: #1}}}
\newcommand{\todo}[1]{{\color{red}{TODO: #1}}}
\else
\newcommand{\pl}[1]{}
\newcommand{\ac}[1]{}
\newcommand{\rc}[1]{}
\newcommand{\ml}[1]{}
\newcommand{\rg}[1]{}
\newcommand{\pierre}[1]{}
\newcommand{\mc}[1]{}
\newcommand{\todo}[1]{}
\fi

\usepackage{amsmath, amssymb, amsthm, fullpage, algorithm}
\theoremstyle{plain}
\newtheorem{theorem}{Theorem}
\newtheorem{lemma}{Lemma}
\theoremstyle{definition}
\newtheorem{definition}{Definition}
\newtheorem{corollary}{Corollary} %
\newtheorem{remark}{Remark} %
\newtheorem{proposition}{Proposition} %

\DeclareMathOperator\E{\mathbb{E}} %

\newcommand\R{\mathbb{R}} %
\newcommand\N{\mathbb{N}} %
\usepackage[noend]{algpseudocode}
\usepackage{graphicx}

\title{Adaptive Target-Charging with Privacy Filters and Individual Accounting} %

\author{%
  Peihan Liu\\
  Columbia University\\
  \texttt{peihanliu@cs.columbia.edu} \\
  \And
  Alison Caulfield\\
  Columbia University \\
  \texttt{arc2294@columbia.edu}
  \\
  \And
  Mark Chen \\
  Stanford University \\
  \texttt{cmark@cs.stanford.edu}
  \\
  \And
  Rachel Cummings \\
  Columbia University \\
  \texttt{rac2239@columbia.edu} \\
  \And
  Roxana Geambasu \\
  Columbia University \\
  \texttt{roxana@cs.columbia.edu}
  \\
  \And
  Mathias L\'ecuyer \\
  University of British Columbia \\
  \texttt{mathias.lecuyer@ubc.ca} \\
  \And
  Pierre Tholoniat \\
  Google \\
  \texttt{ptholoniat@google.com} 
  \\
}

\begin{document}

\maketitle

\begin{abstract}
The target-charging technique (TCT), a generalization of the sparse vector technique, monitors whether query answers deviate beyond acceptable bounds while incurring privacy costs only upon significant deviations. We develop a more mature theory of TCT through three contributions. First, we generalize TCT and replace prior simulation-based analyses with a direct stochastic domination argument. This argument yields a tighter bound, and a modular proof structure that affords flexibility in the choice of privacy representation for the base mechanism as well as the composition accountant. Second, we provide an anytime-valid TCT guarantee that integrates with approximate R\'enyi DP filters. Third, we enable individual-level privacy filters. Together, these provide the first end-to-end TCT construction compatible with privacy filters and individual-level accounting, with practical relevance demonstrated through benchmarks inspired by the impending world-scale deployment of the W3C Attribution standard, which is fundamentally rooted in individual filters.

\end{abstract}

\section{Introduction}
\label{sec:introduction}

In many real-world applications of differential privacy (DP), the data curator is not interested in the exact value of a query, but in whether it falls within a specific range. For example, a curator may monitor emoji usage or new autocomplete terms~\cite{apple2025privacy}, track performance shifts in deployed models~\cite{roth2019honeycrisp}, or compare a query’s true value against a predicted baseline \cite{HR10}. Another common scenario is monitoring when bias from users who have exhausted their privacy budget exceeds a safe threshold, as in individual DP (IDP) systems for machine learning or private analytics~\cite{feldman2021individual,tholoniat2024cookie}.

The target-charging technique (TCT)~\cite{CL23} is well-suited to these settings. A generalization of the sparse vector technique~\cite{HR10,DNRRV09,RR10}, TCT detects when query answers fall within a target set (e.g., exceed a threshold) and incurs privacy cost only in those cases. Its more general formulation enables tighter privacy accounting compared to sparse vector, making it preferable in practice.

Despite this promise, existing TCT theory is too limited for modern DP systems: it does not support composition-efficient notions such as Rényi DP (RDP) or $f$-DP, adaptive budgeting, or integration with IDP accounting. Individual accounting is critical in settings where data points contribute unevenly to outputs, such as DP-SGD~\cite{feldman2021individual} and privacy-preserving advertising systems~\cite{tholoniat2024cookie}, where most users participate in a small fraction of queries. Composition-efficient accounting and adaptive budgeting are likewise essential, as real-world systems rely on privacy filters that compose loss across complex and adaptive workloads of many heterogeneous queries, some thresholded, others not. 

All three features are central to emerging deployments such as the W3C Attribution draft standard for privacy-preserving advertising measurement~\cite{w3c-attribution-2024}. Expected to run on billions of devices across major browsers (Chrome, Safari, and Firefox) and envisioned as a clean alternative to third-party tracking,
this standard relies on per-user IDP filters to achieve strong utility and privacy for conversion attribution measurements, a core functionality in online advertising~\cite{tholoniat2024cookie}. While these measurements are not inherently thresholded, attribution would benefit from privacy-efficient support for threshold queries to monitor bias within otherwise unthresholded queries---a gap that remains unresolved and threatens the standard's usability and adoption. Although TCT is a natural fit for this setting, its current theoretical limitations have so far precluded its use to resolve this problem.

This paper develops a more mature and practical theory of TCT, bringing it closer to adoption in real DP systems, which in our experience require an ``all-of-the-above'' combination of adaptivity, advanced composition support, and individual accounting. While such capabilities exist for some DP mechanisms, they are lacking for TCT, rendering it unusable in practice.

\paragraph{Our Contributions.}
We address three key limitations of the TCT theory~\cite{CL23}.
First, standard TCT is only defined in terms of $(\epsilon,\delta)$-DP. In \S\ref{subsec:recast}, we provide a new analysis of TCT through meta privacy Thm \ref{thm:meta_privacy}, that makes TCT compatible with any privacy accountant, thus enabling tighter accounting using RDP or $f$-DP. 
Second, the standard TCT algorithm has a deterministic halting rule, where the algorithm halts after a fixed number $\tau$ of query answers beyond the allowable bound have been observed. We instead develop data-dependent stopping for adaptive workloads, and in \S\ref{subsec:adaptive_stopping}, we provide two ``anytime bounds" that enable integration of TCT with more flexible privacy filters (formalized in \S\ref{subsec:rdp_filter}).
Third, standard TCT has few built-in support for per-user privacy filters. \S\ref{sec:individual-rdp-filter} integrates adaptive TCT with IDP filters, so that each user's privacy budget decrements only on TCT rounds where the user's data were relevant to the analysis. This saves substantially on overall privacy budgets, as most users are only relevant for a small number of queries.
Together, these results yield the first end-to-end TCT construction compatible with privacy filters, tighter privacy accounting, at the individual-level. 
In \S\ref{sec:eval}, we evaluate our TCT constructions on a simulated mixed DP analytics workload, with both thresholded and unthresholded queries inspired by W3C Attribution. We find that adaptive TCT substantially improves user retention over standard RDP, removes the need to pre-specify target-hit budgets with modest overhead, and retains clear advantages across realistic mixed workloads and a wide range of hit rates. Overall, these theoretical and experimental results bring TCT closer to deployment in DP systems requiring adaptivity, composition, and individual accounting, including W3C Attribution. %

\section{Related Work and Preliminaries}
\label{sec:related-work-and-preliminaries}

\textbf{Differential privacy (DP).}
A mechanism $\mathcal{M} : \mathcal{X}^n \to \Omega$ is $(\varepsilon, \delta)$-DP \citep{dwork2006calibrating} if $\Pr[\mathcal{M}(D^0) \in S] \leq e^\varepsilon \Pr[\mathcal{M}(D^1) \in S] + \delta$ for all measurable $S \subseteq \Omega$ and all neighboring $D^0 \sim D^1$ ($\delta = 0$ gives pure $\varepsilon$-DP). 
$\mathcal{M}$ is $(\alpha, \rho)$-RDP \citep{mironov2017renyi} if $D_\alpha(\mathcal{M}(D^0) \| \mathcal{M}(D^1)) \leq \rho$ with $D_\alpha(P \| Q) := \frac{1}{\alpha - 1} \log \mathbb{E}_{\omega \sim Q}[(P(\omega)/Q(\omega))^\alpha]$ being the Rényi Divergence; and $f$-DP \citep{dong2022gaussian} if $T(\mathcal{M}(D^0), \mathcal{M}(D^1)) \geq f$, where $T(P,Q)(\alpha) = \inf_{\phi:\Omega \to[0,1]} \{1-\mathbb E_Q[\phi] : \mathbb E_P[\phi]\le \alpha\}$ is the tradeoff function.
More generally, for a generalized probability distance $(\mathcal{D}, \preceq, \mathsf{D})$ \citep{VZ23}, i.e., a poset $(\mathcal{D}, \preceq)$ together with a mapping $\mathsf{D}$ that is closed under post-processing and jointly convex, a mechanism is $d$-$\mathcal{D}$ DP if $\mathsf{D}(\mathcal{M}(D^0), \mathcal{M}(D^1)) \preceq d$. This recovers pure and approximate DP when $\mathsf{D}$ is the (shifted) max-divergence, RDP at order $\alpha$ when $\mathsf{D}$ is the Rényi divergence of order $\alpha$, and $f$-DP when $\mathsf{D}$ is the tradeoff function.

\textbf{Individual / personalized differential privacy (IDP).}
Individual DP (IDP) \citep{ghosh2011selling, ebadi2015differential, jorgensen2015conservative} refines DP by tailoring the privacy guarantee to each user, i.e., a parameter $\epsilon_x$ for all neighbors $D^0 \sim_x D^1$ differing in $x$, rather than a single parameter over all $D^0 \sim D^1$. IDP is a useful tool in the design of markets for privacy \citep{cummings2015accuracy,chen2016truthful} and to save privacy cost in modern DP systems, e.g. advertising-measurement  \citep{tholoniat2024cookie} and machine learning~\citep{feldman2021individual,boenisch2023have,yu2022individual,koskela2022individual}

\textbf{Composition, filters, and odometers.}
The composition of DP mechanisms has been extensively studied via basic composition~\citep{dwork2006our}, advanced composition~\citep{dwork2010boosting}, the optimal composition for approximate DP~\citep{kairouz2015composition}, R\'enyi/zCDP composition~\citep{mironov2017renyi,bun2016concentrated}, and $f$-DP composition~\citep{dong2022gaussian}, with numerical accountants including \citep{sommer2018privacy,koskela2020computing,gopi2021numerical,doroshenko2022connect, ghazi2022faster,zhu2022optimal}. 
Privacy filters \cite{rogers2016privacy} extend composition to adaptive privacy parameters, i.e. the parameter of round $i$ may depend on the outputs of rounds $<i$, as long as the realized total privacy loss stays below a preset budget. Exact filters are known for RDP \cite{feldman2021individual,lecuyer2021practical} and Gaussian DP \cite{smith2022fully,koskela2022individual}, but not general $f$-DP mechanisms \cite{regehr2026natural,tran2026f}, though good approximations exist \cite{regehr2026natural}.
Privacy odometers, also introduced in \cite{rogers2016privacy}, enable pay-as-you-go composition, claiming a total privacy loss based on realized privacy loss, at a overhead relative to fixed budget filters \cite{rogers2016privacy,whitehouse2023fullyadaptivecompositiondifferential}.

\textbf{Sparse vector technique (SVT).}
This technique~\citep{DNRRV09,HR10,dwork2014algorithmic} is a classical DP primitive that answers a stream of queries while paying privacy \emph{only on the (typically few) high-utility answers}, halting after a preset number of such hits. SVT underlies many landmark DP algorithms for synthetic data and online query release, including SmallDB~\citep{blum2013learning} and private multiplicative weights~\citep{HR10}; a long line of subsequent work has refined the technique itself~\citep{lyu2016understanding,kaplan2021sparse,zhu2020improving}. The underlying ``test-then-charge'' principle has since been generalized: first to private selection from a candidate set~\citep{liu2019private,papernot2021hyperparameter}, and more recently to arbitrary mechanism/target pairs through the target-charging technique~\citep{CL23} that this paper builds on.
\begin{wrapfigure}{R}{0.56\textwidth}
\vspace{-1.5em}
\begin{minipage}{0.56\textwidth}
\begin{algorithm}[H]
\caption{Target Charging~\citep[Algorithm 1]{CL23}}
\label{alg:tct-original}
\begin{algorithmic}[1]
\Require Dataset $D$, hit budget $\tau \ge 1$, $q\in(0,1]$.
\State $C \gets 0$
\While{$C < \tau$}
    \State Receive $(\mathcal{M}_i,\top_i)$ where $\top_i$ is a $q$-target for $\mathcal{M}_i$
    \State $r_i \gets \mathcal{M}_i(D)$; \textbf{publish} $r_i$
    \If{$r_i \in \top_i$} $C \gets C + 1$ \EndIf
\EndWhile
\end{algorithmic}
\end{algorithm}
\end{minipage}
\vspace{-1em}
\end{wrapfigure}

\textbf{Target-charging technique (TCT).}
\citet{CL23} introduced TCT (Algorithm~\ref{alg:tct-original}), which iteratively increments a hit counter when $r_i$ lands in the target $\top_i$, halting once $\tau$ hits accumulate. Privacy cost only scales with the number of hits, at a cost of a failure probability. The construction relies on a structural decomposition of each mechanism's output law that separates ``free'' (data-independent) outputs from ``charged'' (private) ones, with the property that each private branch hits the $q$-target $\top_i$ with probability at least $q$.
\citet{CL23} formalize this for pure and approximate DP in the homogeneous setting.\footnote{That is, all mechanisms, although chosen adaptively, share the same privacy parameters. In the approximate-DP case, they allow heterogeneous $\delta_i$ across rounds; however, the core proof strategy fundamentally relies on a homogeneous $\varepsilon$} Their analysis~\citep[Lemma~2.2]{CL23} bounds the private-call count by $\approx \tau/q$ via concentration and then applies composition. For example, if each $\mathcal M_i$ is $\varepsilon$-DP, simple composition yields an $(\varepsilon',\delta)$-DP guarantee for Algorithm~\ref{alg:tct-original}, where $\varepsilon'\approx(\tau/q)\varepsilon$ and $\delta=e^{-\Omega(\tau)}$. Throughout the paper, we focus on the homogeneous setting and refer to homogeneous TCT simply as TCT.

The current TCT framework \citep{CL23} leaves three gaps that limit its applicability in modern DP systems. First, the hit budget $\tau$ must be fixed in advance: Algorithm~\ref{alg:tct-original} halts deterministically at the $\tau$-th hit and the tail probability $e^{-O(\tau)}$ is committed up front, ruling out data-dependent stopping. Second, the privacy analysis is restricted to pure/approximate DP under advanced composition, foreclosing the more informative representation and tighter accounting offered by RDP and $f$-DP. Third, while TCT does offer a SVT extension relying on individual privacy charging, it relies on fixed $\tau$ and is not compatible with general-purpose IDP filters.
\S~\ref{sec:tct-generalization-results}--\ref{sec:individual-rdp-filter} address these gaps in turn.

\section{Generalized TCT with Adaptive Stopping}
\label{sec:tct-generalization-results}

We generalize (homogeneous) TCT along three axes: (i) the privacy representation of the base mechanisms (pure/approximate DP, RDP, $f$-DP); (ii) the choice of composition accountant; and (iii) the stopping rule (fixed-budget or anytime). The starting point is a representation-agnostic generalized $q$-target, which lifts TCT to any privacy representation. Section~\ref{subsec:recast} develops both and gives the meta privacy theorem; Sections~\ref{subsec:tradeoff_eta}--\ref{subsec:adaptive_stopping} build on these to optimize the tail-vs-composition tradeoff and to extend the analysis to data-dependent stopping.

\begin{definition}[Generalized \(q\)-target]\label{def:q-target}
For a generalized probability distance $(\mathcal{D}, \preceq, \mathsf{D})$, let \(\mathcal{M} : \mathcal{X}^n \to \Omega\) be a $(d,\mathcal{D})$-DP, and let \(q \in [0,1]\).
A subset \(\top \subseteq \Omega\) is a \emph{generalized \(q\)-target} of \(\mathcal{M}\) if: for every pair of neighboring datasets \(D^0,D^1\), there exist \(p \in [0,1]\) and distributions \(C,B^0,B^1\) such that, writing \(Q^b\) for the law of \(\mathcal{M}(D^b)\), the following conditions hold for \(b \in \{0,1\}\): (i) $Q^b = p \cdot C + (1-p) \cdot B^b$; (ii)  $\min\{B^0(\top),B^1(\top)\} \ge q$; and (iii) the private-branch pair satisfies the same privacy guarantee as the original mechanism, i.e., $\mathsf D(B^0,B^1)\preceq d$ and $\mathsf D(B^1,B^0)\preceq d.$
\end{definition}
This recovers the original $q$-target of \citet{CL23} for pure DP, while the relationship under approximate DP is more subtle (\S\ref{app:generalized_qtarget}). The advantage over the $q$-target formulation is that condition~(iii) is stated without reference to any specific privacy parameter: under any privacy representation, the private branches automatically inherit the guarantee of $\mathcal{M}$. For instance, if $\mathcal{M}$ is $f$-DP then $T(B^0, B^1) \geq f$.

As with the original $q$-target, a generalized $q$-target always exists trivially: $\top = \Omega$ is a $1$-target.
However, even a positive $q$ does not necessarily yield privacy savings. If every decomposition has $p=0$, then every call is private, and target charging provides no reduction in the number of compositions. This limitation also applies to the original $q$-target formulation.
\begin{proposition}[Informal version of Proposition~\ref{prop:impossibility_universal_qtarget}]
For every $\varepsilon > 0$, there exists an $\varepsilon$-DP mechanism for which no decomposition with $p > 0$ and $q > 0$ exists.
\end{proposition}
Under fixed-order RDP, an even stronger limitation arises: the canonical NotPrior target \citep{CL23} need not admit any universal positive $q$ (\S\ref{app:nontrivial_qtarget}). 
Nevertheless, \emph{additional mechanism structure} can yield useful generalized targets, as illustrated by the examples of \citet{CL23} in the original setting.
We show that the same principle extends to generalized $q$-targets for RDP:
our Gaussian ConditionalRelease mechanism admits $q>0$ and a strictly positive public mass $p$ for every neighboring dataset in practical scenarios (\S\ref{app:nontrivial_example}).

\subsection{Recasting TCT}\label{subsec:recast}
We next recast the TCT privacy analysis into two modular steps: (1)~a stochastic-domination bound on the number of \emph{privacy-relevant calls} before halting, and (2)~black-box composition applied to this bound. This separation yields a tighter, q-dependent tail bound, handles adaptivity transparently, and is compatible with any privacy accountant; moreover, the domination bound is tight.

\begin{theorem}[Private-call count for TCT]\label{thm:adaptive_private_count}
In TCT (Algorithm~\ref{alg:tct-original} with generalized $q$-targets $\top_i$), let $N_\tau$ denote the number of private branch calls made before the algorithm halts after reaching $\tau$ target hits. Then, we have $N_\tau \preceq \mathrm{NegBinom}(\tau, q).$ In particular, let $n := \lceil (1+\eta)\tau/q \rceil$, for some $\eta>0$, we have $\delta_{\mathrm{tail}}:=\Pr[N_\tau > n] \le
\Pr[\mathrm{Binom}(n-1,q) \le \tau - 1]
\le
\exp({-\nicefrac{(\eta\tau - q + 1)^2}{2((1+\eta)\tau - q)}}).$ Moreover, the domination is tight.
\end{theorem}
\textit{Proof Sketch.}
By the generalized $q$-target decomposition, each mechanism's output can be coupled so that with probability $p_i$ a data-independent distribution $C_i$ is sampled (a \emph{public call}), and otherwise an indistinguishable pair $B_i^0,B_i^1$ is sampled (a \emph{private call}). In the (mechanism) non-adaptive case, these target-hit events are independent Bernoulli$(r_i^b)$ with $r_i^b\ge q$, so the number of hits among $n-1$ private draws is $\mathrm{PoissonBinom}(n-1,\{r_i^b\})\succeq \mathrm{Binom}(n-1,q)$, yielding the dominance result via binomial-negbinomial duality. Under (mechanism) adaptivity, the per-call hit probabilities may depend on the transcript, but a coupling with auxiliary uniforms preserves the same domination. Full proofs and the tightness witness are deferred to \S~\ref{app:nonadaptive_private_count_proof}, ~\ref{app:adaptive_private_count_proof}, and ~\ref{app:tightness_proof}.

Theorem~\ref{thm:adaptive_private_count} bounds the number of privacy-relevant calls in TCT, i.e., the number of compositions that must be paid for. Our binomial-tail characterization refines the Chernoff bound $\exp(-\tau\eta^2/(2(1+\eta)))$ used by \citet[Theorem~B.4]{CL23}. As in the original analysis, the counting argument is independent of the privacy accountant. Importantly, our framework extends this argument to generalized $q$-targets, allowing arbitrary \emph{privacy representations} of the base mechanisms.

To convert the bound on $N_\tau$ into a final privacy guarantee, we introduce an auxiliary a proof-only stopped augmented interaction that follows the original execution but stops immediately before its $(n+1)$-th private call, outputting a halt symbol instead of the future original transcript. Since it makes at most $n$ private calls, an $n$-fold  composition accountant applies \emph{unconditionally}. Post processing yields a \emph{clipped witness transcript} (Defn.~\ref{def:stopped_witness}) that coincides with the original transcript when $N_\tau\le n$, and a single halt symbol otherwise. By Theorem~\ref{thm:adaptive_private_count}, the probability that they differ is at most $\delta_{\mathrm{tail}}$ under either neighboring dataset, and Lemma~\ref{lem:privacy_transfer_truncation} then transfers the witness's privacy guarantee to the original interaction, extending the privacy analysis under failure events \citep{CL23} to the tradeoff-function setting. Crucially, this avoids conditioning the original interaction on $\{N_\tau\le n\}$, which need not preserve the composed privacy guarantee. The resulting privacy guarantee is formalized in Theorem~\ref{thm:meta_privacy}, and the formal construction and proofs are provided in \S~\ref{app:dilation}, with further discussion of the conditioning issue in Remark~\ref{rem:conditioning_failure}.

\begin{theorem}[Generalized Meta Privacy Theorem of TCT]\label{thm:meta_privacy}
In TCT with generalized $q$-targets $\{\top_i\}$, let $n = \lceil (1+\eta)\frac{\tau}{q}\rceil,$ and let $\delta_{\mathrm{tail}}$ be any upper bound on $\Pr[N_\tau > n]$, 
as given by Theorem~\ref{thm:adaptive_private_count}. Suppose each base mechanism $\mathcal M_i$ is $d$-$\mathcal D$ DP, and let $f_n$ be any valid tradeoff-function lower bound for the $n$-fold adaptive composition of $d$-$\mathcal D$ DP mechanisms. Then, adaptive TCT satisfies $\mathcal{S}_{\delta_{\mathrm{tail}}}(f_n)$-DP, where $\mathcal{S}_\delta(f)(\alpha) = \max\{ f(\alpha) - \delta, \, f(\min\{\alpha + \delta, 1\}) \}$ for $\alpha \in [0,1]$.
\end{theorem}

To illustrate, suppose $\mathcal{M}_i$ are $\varepsilon$-DP mechanisms paired with valid generalized $q$-targets $\top_i$. Instantiating Theorem~\ref{thm:meta_privacy} with basic composition gives $\mathcal S_{\delta_{\mathrm{tail}}}(f_{(n\varepsilon,0)})$-DP, where $f_{(n\varepsilon,0)}$ denotes the tradeoff function of $(n\varepsilon, 0)$-randomized response, which recovers the basic-composition guarantee of \citet[Theorem~B.4]{CL23}, while inheriting our tighter tail bound $\delta_{\mathrm{tail}}$. Instantiating with $f$-DP composition instead yields $\mathcal S_{\delta_{\mathrm{tail}}}(f_{(\varepsilon,0)}^{\otimes n})$-DP, tighter than both the basic and advanced composition bounds used in \citep{CL23}. More generally, when the $\mathcal M_i$ admit an $f$-DP guarantee,  the theorem directly yields $\mathcal S_{\delta_{\mathrm{tail}}}(f^{\otimes n})$-DP, preserving the finer privacy representation of the base mechanism end-to-end. When a composition accountant instead outputs an $(\varepsilon_{\mathrm{comp}}, \delta_{\mathrm{comp}})$-DP guarantee, the theorem gives $(\varepsilon_{\mathrm{comp}}, \min\{\delta_{\mathrm{comp}} + \delta_{\mathrm{tail}}, 1\})$-DP, recovering standard additive failure accounting.

\begin{remark}[Roles of the parameters]\label{rem:role_params}
The privacy guarantee of TCT depends on three parameters, each playing a distinct role. The target probability $q$ measures how efficiently TCT converts total calls into privacy-relevant calls: larger $q$ shrinks the effective composition length $n\approx \tau/q$ and simultaneously sharpens the tail $\delta_{\mathrm{tail}}$. In the limit $q=1$, every call hits its target and TCT reduces to standard $\tau$-fold composition. The hit budget $\tau$ controls both the concentration and the number of private calls: larger $\tau$ makes the stopping time more predictable, yielding $\delta_{\mathrm{tail}} = e^{-\Theta(\tau)}$, but proportionally increases the composition cost. Finally, $\eta$ is a slack parameter that converts the stochastic domination into a concrete truncation level $n=\lceil(1+\eta)\tau/q\rceil$: larger $\eta$ raises $n$ but lowers $\delta_{\mathrm{tail}}$. Thus $\eta$ governs the central tradeoff between composition cost and failure probability, and optimizing it is the focus of \S\ref{subsec:tradeoff_eta}.
\end{remark}

\subsection{Optimizing the slack parameter $\eta$}
\label{subsec:tradeoff_eta}

The slack parameter $\eta$ trades the number of compositions $n = \lceil(1+\eta)\tau/q\rceil$ against the tail $\delta_{\mathrm{tail}} = \Pr[\mathrm{Binom}(n-1, q) \leq \tau - 1]$, and no single $\eta$ is uniformly optimal across privacy regimes generally. We instead reparameterize the tradeoff in terms of the integer cutoff $n$, using $\eta=nq/\tau-1$, which leads to the following \emph{pointwise envelope}
\begin{equation}
\label{eq:optimal_tradeoff_envelope}
f^\star_{\mathrm{TCT}}(\alpha):= \sup_{n\ge n_0}\mathcal S_{\delta_n}(f_n)(\alpha),
\qquad n_0:=\lceil\tau/q\rceil,
\end{equation}
where $\delta_n$ can be any valid upper bound on $\Pr[N_\tau > n]$ and $f_n$ is any valid lower bound on the tradeoff function of the $n$-fold adaptive composition, e.g., $f_n = f^{\otimes n}$ in the homogeneous setting. Note that $f_n$ is monotone in $n$ (since more compositions can only loosen the bound). By Theorem~\ref{thm:meta_privacy}, each $\mathcal{S}_{\delta_n}(f_n)$ is a valid lower bound on the tradeoff function of adaptive TCT, and so is their pointwise supremum~\eqref{eq:optimal_tradeoff_envelope}. The envelope thus provides a bound at least as strong as any fixed choice of $n$ (or equivalently, $\eta$), effectively selecting the best cutoff at each $\alpha$ without committing to a single choice.

A natural question is whether this optimization is tractable, since the supremum in~\eqref{eq:optimal_tradeoff_envelope} is taken over an infinite set of feasible cutoffs. The following proposition shows that the envelope can be approximated by searching over finitely many cutoffs, with a simple stopping criterion and an explicit bound on the remaining approximation error.

\begin{proposition}[Direct envelope optimization]
\label{prop:direct_envelope_optimization}
For $N\ge n_0$, define $f^{\le N}_{\mathrm{TCT}} := \sup_{n_0\le n\le N}\mathcal S_{\delta_n}(f_n)$. Then:
(i) $f^{\le N}_{\mathrm{TCT}}$ is a valid lower bound on the tradeoff function of adaptive TCT;
(ii) $f^{\le N}_{\mathrm{TCT}} \leq f^\star_{\mathrm{TCT}} \leq f^{\le N}_{\mathrm{TCT}} \vee f_N$, where $\vee$ is pointwise maximum;
(iii) if $f^{\le N}_{\mathrm{TCT}}\ge f_N$ pointwise, then $f^{\le N}_{\mathrm{TCT}} = f^\star_{\mathrm{TCT}}$.
\end{proposition}
The intuition behind Proposition~\ref{prop:direct_envelope_optimization} is simple. After considering all $n\le N$, any larger $n>N$ can only yield a bound below $f_N$, since $\mathcal S_{\delta_n}(f_n)\le f_n\le f_N$. In particular, if the current partial envelope $f^{\le N}_{\mathrm{TCT}}$ already dominates $f_N$, then no larger $n$ can improve the bound, and thus the full envelope has been obtained.

This observation leads to a simple search algorithm. Starting from $N=n_0$, we incrementally increase $N$ and update the partial envelope as $f^{\le N}_{\mathrm{TCT}}=f^{\le N-1}_{\mathrm{TCT}}\vee\mathcal S_{\delta_N}(f_N)$. We stop once the partial envelope dominates $f_N$ pointwise, or more generally, once the possible improvement is within a prescribed tolerance. Importantly, every intermediate envelope is already a valid privacy guarantee by part (i), and part (ii) provides an explicit bound on the remaining approximation error , $0\le f^\star_{\mathrm{TCT}}(\alpha)-f^{\le N}_{\mathrm{TCT}}(\alpha)
\le (f_N(\alpha)-f^{\le N}_{\mathrm{TCT}}(\alpha))_+.$
More details are deferred to Appendix~\ref{app:eta_optimization}.

\subsection{Anytime-valid control of private-call counts}\label{subsec:adaptive_stopping}

Theorems~\ref{thm:adaptive_private_count} and ~\ref{thm:meta_privacy} fix the hit budget $\tau$ in advance. In interactive applications, however, the decision to stop may depend on previously observed outputs, so the number of target hits at termination can itself be random and data dependent. We therefore seek an \emph{anytime} version of Theorem~\ref{thm:adaptive_private_count}: a high-probability bound on the number of private calls that holds \emph{simultaneously for every} hit count. 
We want to emphasize that this is complementary to privacy filters and odometers~\citep{rogers2016privacy,whitehouse2023fullyadaptivecompositiondifferential}, which control \emph{cumulative privacy loss} along an adaptive sequence. Here, the object we control is a different process, namely the number of privacy-relevant calls. Our anytime bound is thus a tail bound on the auxiliary counting process $N_k$ that holds simultaneously for every $k = 1, 2, \dots$: a single deterministic budget $T_k$ satisfies $N_k \le T_k$ for all $k$ jointly, with high probability. This does not by itself constitute a privacy filter. Rather, it provides a useful machinery: for any possibly data-dependent stopping time $K$, we have $N_K\le T_K$ except with probability at most $\delta$.
To obtain an end-to-end privacy guarantee, one additionally needs a composition accountant valid under adaptive stopping, together with a privacy analysis that accommodates the failure event $N_K>T_K$.

\efficientparagraph{Setup}
Let $N_k$ denote the number of private calls needed to reach $k$ target hits. We seek a deterministic sequence $\{T_k\}_{k\ge 1}$ with $\Pr[\forall\, k\ge 1:\, N_k \le T_k] \ge 1-\delta,$ so that on this event, after $k$ hits, one accounts for at most $T_k$ compositions. The leading term $k/q$ in $T_k$ is the expectation of the dominating $\mathrm{NegBinom}(k,q)$ random variable, while the additional terms quantify the \emph{price of anytime validity}, i.e., the overhead required to obtain a simultaneous high-probability guarantee.
Throughout this subsection, $\delta \in (0,1)$, $q \in (0,1]$, and $N_k$ is as defined here.

A naive union of pointwise bounds with a single slack $\eta$ gives $T_k=\Omega(k\log(1/\delta)/q)$, since concentration improves with $k$ but a fixed $\eta$ cannot exploit this (\S~\ref{app:naive_union_bound}). We give two refinements. 

The first allocates the failure probability across hit counts as $\delta_k = 6\delta/(\pi^2 k^2)$, smaller for large $k$, larger for small $k$, and chooses the slack $\eta_k$ so that the $k$-th failure event has probability at most $\delta_k$. 
\begin{proposition}[Nonuniform-budget bound]\label{thm:dynamic_adaptive_tct}
Let $\beta_k=\log(\pi^2 k^2/(6\delta))$, $\eta_k=(\beta_k+\sqrt{\beta_k^2+2\beta_k k})/k$, and $T_k=(1+\eta_k)k/q$. Then $\Pr[\exists\, k\ge 1: N_k > T_k]\le \delta$.
\end{proposition}
The anytime overhead is $\Theta(\sqrt{k \log k}/q)$, already a substantial improvement over the fixed-slack naive approach $\Omega(k\log(1/\delta)/q)$. The $\log k$ factor, however, can be sharpened to $\log\log k$ asymptotically.
Our second approach exploits the martingale structure of the hit process. Combining a standard time-uniform martingale inequality~\citep{whitehouse2023fullyadaptivecompositiondifferential,whitehouse2025timeuniformselfnormalizedconcentrationvectorvalued} with stitching, and using only the subgaussianity of the centered hit indicators, already yields an anytime bound on $N_k$, giving the $\log k $ to $ \log\log k$ improvement over Approach 1. For TCT, we sharpen this further by exploiting the geometric structure of the hit process. Via the pathwise domination of Lemma~\ref{lemma:adaptive_domination}, $N_k$ is bounded by the $k$-th success time of an i.i.d. $\mathrm{Ber}(q)$ process, whose gaps between successes are i.i.d. $\mathrm{Geom}(q)$. Bounding the CGF of these geometric increments gives a variance proxy of order $(1-q)/q^2$, yielding a sharper dependence on $q$ than applying Hoeffding directly. Combining this with Ville's inequality and stitching yields the $(1-q)$ factor in the final bound.

\begin{proposition}[Stitched bound]
\label{thm:martingale_adaptive_tct}
Given $\delta \in (0,1)$ and $q\in(0,1]$, for $j\ge 1$, define $\delta_j = \nicefrac{6}{\pi^2 j^2}\delta$ and $\beta_j = \log\nicefrac{1}{\delta_j}
= \log\nicefrac{\pi^2 j^2}{6\delta},$ and let $j(k) := \lceil \log_2(k\vee 2)\rceil.$ Then, it follows that $\Pr[\exists k \ge 1 : N_k > T_k] \le \delta,$
where $T_k= \nicefrac{k}{q} + ( \nicefrac{8\beta_{j(k)}}{q}  \vee  \nicefrac{\sqrt{ c' (1-q)k \beta_{j(k)}}}{q} )$ and  $c' = \nicefrac{(73\sqrt{73} - 379)(1+\sqrt{2})^2}{216}$. In particular, for $q\in(0,1)$, $T_k= \nicefrac{k}{q} + \Theta(\nicefrac{\sqrt{(1-q) k \log\log k}}{q})$ is tight in the worst case.
\end{proposition}
Compared to Approach~1, this improves the overhead from $\Theta(\nicefrac{\sqrt{k\log k}}{q})$ to $\Theta(\nicefrac{\sqrt{(1-q)k\log\log k}}{q})$ by replacing the pointwise tail with a time-uniform inequality controlling all times within an epoch and unions only across epochs, which gives us the $\log$ factor improvement. Full proofs are in Appendix~\ref{app:adaptive_stopping_proofs}.

\section{Approximate RDP Filter for Adaptive TCT}
\label{subsec:rdp_filter}

A privacy filter is a stopping rule that halts an adaptive composition of mechanisms before a pre-specified privacy budget is exceeded \citep{rogers2016privacy, lecuyer2021practical}. 
Filters are necessary to let TCT share a single fixed privacy budget with queries using adaptive privacy parameters, the deployment pattern motivated in \S\ref{sec:introduction}.
While \S\ref{sec:tct-generalization-results} is representation-agnostic, this section specializes to approximate RDP, since $f$-DP and approx-DP filters face the caveats of \citep{regehr2026natural} and \citep{whitehouse2023fullyadaptivecompositiondifferential} respectively, and are left to future work.

\begin{definition}[$\delta$-approximate RDP, equivalently \cite{papernot2021hyperparameter,carmon2023resqueing}]
\label{def:failure_form_rdp}
Fix a placeholder $\bot_{\mathrm{clip}} \notin \Omega$. A randomized algorithm $\mathcal{M}: \mathcal{X}^* \to \Omega$ is $\delta$-approximate $(\alpha, \varepsilon)$-RDP if for every neighboring datasets $D \sim D'$, there exists a coupled algorithm $\mathcal{M}^{\star}: \mathcal{X}^* \to \Omega\cup \{\bot_{\mathrm{clip}}\}$ with $D_\alpha\left(\mathcal{M}^{\star}(D) \| \mathcal{M}^{\star}(D')\right) \leq \varepsilon$ and $\Pr[\mathcal{M}(D) \neq \mathcal{M}^{\star}(D)], \Pr[\mathcal{M}(D') \neq \mathcal{M}^{\star}(D')] \leq \delta$.
\end{definition}

\efficientparagraph{Setup} Throughout this section, we fix $\alpha>1$, $\rho>0$, $q\in(0,1]$, and $\delta_\infty\in(0,1)$. At each released prefix, every TCT query admits a generalized $q$-target, whose private branches satisfy $(\alpha,\rho)$-RDP. TCT queries may be interleaved with non-TCT queries, each satisfying conditional $(\alpha,\varepsilon_i')$-RDP for some $\varepsilon_i'\ge0$. 
Let $(T_k)_{k\ge1}$ be a deterministic, nonnegative, nondecreasing anytime schedule from \S\ref{subsec:adaptive_stopping}, such that, under either neighboring dataset, $\Pr[\mathcal G_\infty]\ge1-\delta_\infty$ with $\mathcal G_\infty:=\{\forall k\ge1:N_k\le T_k\}.$

\begin{wrapfigure}{R}{0.58\textwidth}
\vspace{-1.5em}
\begin{minipage}{0.58\textwidth}
\begin{algorithm}[H]
\caption{$\mathrm{FilterComp}^{\mathrm{TCT}}$ (full version in Alg.~\ref{alg:tct_rdp_filter_full})}
\label{alg:tct_rdp_filter}
\begin{algorithmic}[1]
\Require Dataset $D$, RDP budget $\varepsilon_{\mathrm{RDP}}$, increments $\phi_\alpha$ from Defn.~\ref{def:rdp_instantiation}
\State $h \gets 0$; $S \gets \phi_\alpha(0)$
\For{round $i = 1, 2, \ldots$}
    \State Receive a TCT query $(\mathcal{M}_i, \top_i)$ (set $\varepsilon_i' \gets 0$), or a non-TCT query $\mathcal{M}_i$ with charge $\varepsilon_i'$
    \If{$S+\varepsilon_i' > \varepsilon_{\mathrm{RDP}}$} \textbf{halt} \EndIf
    \State Release $R_i \sim \mathcal{M}_i(D)$; $S\gets S+\varepsilon_i'$
    \If{round $i$ is TCT and $R_i\in\top_i$}
        $h\gets h+1$; $S\gets S+\phi_\alpha(h)$
    \EndIf
\EndFor
\end{algorithmic}
\end{algorithm}
\end{minipage}
\vspace{-2em}
\end{wrapfigure}

\efficientparagraph{Reservation-based accounting}
The filter cannot observe private TCT branches, but it can observe target hits. On $\mathcal G_\infty$, after $h$ hits, at most $T_{h+1}$ private calls are needed through the next hit. Thus, the filter reserves $T_{h+1}\rho$ for TCT, including private calls during non-hits. Hence, this reservation can be defined via the following per-hit increments.
\begin{definition}[Per-hit RDP charge increment]
\label{def:rdp_instantiation}
The \emph{per-hit charge increment} at observed hit count $t \ge 1$ is $\phi_\alpha(t) := (T_{t+1} - T_t)\,\rho,$ with initial charge $\phi_\alpha(0) := T_1\rho$ at registration.
\end{definition}
The increments telescope to the desired reservation, $\phi_\alpha(0)+\sum_{t=1}^h\phi_\alpha(t)=T_{h+1}\rho.$
Algorithm~\ref{alg:tct_rdp_filter} maintains this reservation together with the accumulated non-TCT charges in a bookkeeping state $S$, rejecting any query whose proposed charge would exceed the budget. Note that $S$ tracks \emph{reserved} rather than realized privacy cost.

\begin{theorem}[Approximate RDP filter for adaptive TCT, informal]
\label{thm:tct_rdp_filter}
Under the setup described above, Algorithm~\ref{alg:tct_rdp_filter} satisfies \(\delta_\infty\)-approximate \((\alpha,\varepsilon_{\mathrm{RDP}})\)-RDP.
\end{theorem}
\textit{Proof sketch.}
The proof has three ingredients. \textbf{First}, we use the generalized $q$-target decompositions to augment the transcript with hidden public/private branch indicators. Each round consists of a zero-cost branch-information microstep followed by an output microstep whose privacy charge is predictable.
\textbf{Second}, we construct a stopped augmented transcript that halts before any private TCT call would cause the cumulative private-call count to exceed the reservation $T_{h+1}$, where $h$ is the current observed hit count. Together with the filter's check, this ensures that the cumulative privacy charge never exceed $\varepsilon_{\mathrm{RDP}}$, in this stopped interaction. The adaptive RDP composition argument of \citet[Theorem~1]{lecuyer2021practical} then establishes an unconditional $(\alpha,\varepsilon_{\mathrm{RDP}})$-RDP guarantee for the stopped augmented interaction.
\textbf{Third}, on the good event $\mathcal G_\infty=\{\forall k\ge1:N_k\le T_k\}$, clipping never occurs. Thus, the stopped and original augmented transcripts can be coupled to agree with probability at least $1-\delta_\infty$ under either dataset. Dropping the augmentation, which is a deterministic post-processing, preserves the RDP bound and cannot increase the disagreement probability, yielding the claimed $\delta_\infty$-approximate RDP guarantee. Full details are deferred to \S\ref{app:rdp_filter_proof}.

\section{Integration with Individual RDP Filters}
\label{sec:individual-rdp-filter}
We extend the global RDP filter of \S\ref{subsec:rdp_filter} to individual privacy accounting~\citep{feldman2021individual}. Our global filter analysis uses the same worst-case privacy bound for \emph{every individuals} in the dataset, even when some individuals are irrelevant to a particular query. For example, a counting query on individuals with a specified attribute is unaffected by removing individuals without that attribute, so those individuals incur no privacy cost.
Individual accounting exploits this observation by tracking privacy costs separately for \emph{each individual}. Individuals are charged only on potentially relevant rounds and retired individually when their own privacy budget checks fail, allowing the interaction to continue on the remaining dataset. We first formalize the deletion-neighbor relation and the individual privacy notion. 

\efficientparagraph{Individual privacy and activity}
We define $D^{-x}:=D\setminus\{x\}$ and $\mathcal S(x):=\{(D,D^{-x}):x\in D\}$ for deletion pairs pinned to $x$ \cite{feldman2021individual}, and let $\mathcal S(x,n):=\{(D,D^{-x})\in\mathcal S(x):|D|\le n\}$.

\begin{definition}[$\delta_x$-approximate individual RDP]
\label{def:individual_failure_rdp}
Fix $x\in\mathcal X$, $\alpha>1$, $\varepsilon_x\ge0$, and $\delta_x\in[0,1]$. A randomized algorithm $\mathcal M$ satisfies $\delta_x$-approximate $(\alpha,\varepsilon_x)$-individual RDP for $x$ if, for every $(D,D^{-x})\in\mathcal S(x,n)$, there exists a coupled algorithm $\mathcal M_x^\star$ on a common transcript space such that
$D_\alpha^{\leftrightarrow}(\mathcal M_x^\star(D^0)\Vert\mathcal M_x^\star(D^1))\le \varepsilon_x$ and $\Pr_b[\mathcal M(D^b)\ne\mathcal M_x^\star(D^b)]\le\delta_x$ for $b\in\{0,1\}$, where $D^0=D$, $D^1=D^{-x}$, and $D_\alpha^{\leftrightarrow}(\mu\Vert\nu):=\max\{D_\alpha(\mu\Vert\nu),D_\alpha(\nu\Vert\mu)\}$.
\end{definition}

The key challenge is to identify relevant individuals while preserving the neighboring relation under filtering. To apply the individual privacy guarantee for $x$, the filtered inputs from $D$ and $D^{-x}$ must remain a deletion-neighbor pair pinned to $x$. A naive approach might determine each record's relevance using the current dataset. However, deleting $x$ could then change whether another $y$ is considered relevant and subsequently retained, causing the filtered inputs to differ by both $x$ and $y$. To avoid this issue, we introduce a individual-wise dataset-independent notion of \emph{potential relevance}.

\begin{definition}[Active indicator and active set]
Fix a round $i$ and a released prefix, let $\mathcal M_i$ denote the selected mechanism and $Q_i(D)$ denote its output distribution on $D$ at this prefix. Define the activity indicator as $\gamma_i(x)=\mathbf1\{\exists (D,D^{-x})\in\mathcal S(x,n): Q_i(D)\ne Q_i(D^{-x})\},$ and the active set as $\mathcal A_i(D):=\{x\in D:\gamma_i(x)=1\}.$
\end{definition}

This definition has two nice properties. \textbf{First}, $\gamma_i(x)=0$ means that removing $x$ leaves the selected mechanism's output distribution unchanged, for every deletion pair pinned to $x$, so inactive individuals incur zero individual privacy cost.
\textbf{Second}, since $\gamma_i(x)$ is defined independently of which other individuals are currently retained, the active set is deletion-stable, i.e., $\mathcal A_i(D^{-x})=\mathcal A_i(D)\setminus\{x\}$. Thus, removing $x$ does not change any other record's activity status (see Remark~\ref{remark:deletion-stability}). Together with the accounting and filter rules established below, this ensures that the filtered inputs remain identical or form a deletion-neighbor pair pinned to $x$ throughout the execution.

\begin{wrapfigure}{R}{0.58\textwidth}
\vspace{-2.4em}
\begin{minipage}{0.58\textwidth}
\begin{algorithm}[H]
\caption{$\mathrm{FilterComp}^{\mathrm{TCT}}_{\mathrm{ind}}$ (full version in Alg.~\ref{alg:filter_comp_individual_tct})}
\label{alg:tct_individual_rdp}
\begin{algorithmic}[1]
\Require Dataset $D$, individual budgets $\{\varepsilon_{\mathrm{RDP}}^{(x)}\}$, TCT costs $\{\rho^{(x)}\}$, schedule $(T_k)_{k\ge0}$
\State $L\gets D$; $F^{(x)}\gets(0,0,0)$ for every $x\in D$
\For{round $i=1,2,\ldots$}
    \State Receive a TCT query $(\mathcal M_i,\top_i)$ or a non-TCT query $\mathcal M_i$ with individual charges $\varepsilon_i^{\prime(x)}$
    \State $\mathcal A_i\gets\{x\in L:\gamma_i(x)=1\}$
    \State Let $\mathcal C_i\subseteq\mathcal A_i$ be the records passing the pre-round budget checks
    \State Update $F^{(x)}$ for $x\in\mathcal C_i$; $L\gets(L\setminus\mathcal A_i)\cup\mathcal C_i$
    \State Release $R_i\sim\mathcal M_i(L)$
    \If{round $i$ is TCT and $R_i\in\top_i$}
        \State Update $F^{(x)}$ for each $x\in\mathcal C_i$; retire those unable to reserve the next hit
    \EndIf
\EndFor
\end{algorithmic}
\end{algorithm}
\end{minipage}
\vspace{-2em}
\end{wrapfigure}

We emphasize that activity is determined before filtering, and active individuals must still pass their individual budget checks to participate in the query.
Building on this notion, \S\ref{subsec:individual-tct} extends the TCT results to individual setting by restricting attention to active rounds. We then use these results to develop an individual RDP filter below.

\efficientparagraph{Individual charges and reservations}
Fix $\alpha>1$, $q\in(0,1]$, $\delta_\infty\in(0,1)$, and individual budgets $\varepsilon_{\mathrm{RDP}}^{(x)}>0$. As in \S\ref{subsec:rdp_filter}, every TCT query admits a generalized $q$-target, whose private branches satisfy $D_\alpha^{\leftrightarrow}(B^{0,(x)}\Vert B^{1,(x)})\le\rho^{(x)}$, and each interleaved non-TCT query satisfies $D_\alpha^{\leftrightarrow}(\mathcal M_i(D^0)\Vert \mathcal M_i(D^1))\le\varepsilon_i^{\prime(x)}$.

As in the global filter, since the latent private-branch indicators are not observable, we use an anytime-valid schedule $(T_k)_{k\ge1}$ from \S\ref{subsec:adaptive_stopping}, with $T_0=0$ and failure probability at most $\delta_\infty$, to reserve budget based on observed target hits.

For each individual $x$, the filter maintains $\smash{F^{(x)}=(S^{(x)},h^{(x)},J^{(x)})}$, initialized at $(0,0,0)$, tracking non-TCT charges, attributed TCT hits, and the reservation index $\smash{J^{(x)}\in\{h^{(x)},h^{(x)}+1\}}$. In particular, $\smash{J^{(x)}=h^{(x)}+1}$  means that the filter has reserved a cumulative TCT budget of $\smash{T_{h^{(x)}+1}\rho^{(x)}}$ to cover all TCT calls through the next attributed hit, while $\smash{J^{(x)}=h^{(x)}}$ means that this next-hit reservation has not been made.
We emphasize that, unlike the global filter, which reserves $T_1\rho$ at initialization, the individual filter is initialized as $0$ and reserves $T_1\rho^{(x)}$ \emph{only when $x$ is first active} in a TCT round, provided its individual budget permits.

Operationally, the filter maintains a retained dataset $L$, initialized as the input dataset $D$. At round $i$, the filter checks whether each active individual among those still retained $x\in\mathcal A_i$ can afford the $i$-th query. Specifically, $x$ passes its pre-round budget check if $\smash{S^{(x)}+T_{h^{(x)}+1}\rho^{(x)} \le\varepsilon_{\mathrm{RDP}}^{(x)}}$ for TCT rounds, and if $\smash{ S^{(x)}+\varepsilon_i^{\prime(x)}+T_{J^{(x)}}\rho^{(x)} \le\varepsilon_{\mathrm{RDP}}^{(x)}}$ for non-TCT rounds.
The first check reserves the cumulative TCT budget $\smash{T_{h^{(x)}+1}\rho^{(x)}}$ through the next attributed hit, while the second checks ensures that the additional non-TCT charge fits within the remaining budget alongside the existing TCT reservations.

The $i$-th query is then executed on $(L\setminus\mathcal A_i)\cup\mathcal C_i$, where $\mathcal C_i\subseteq\mathcal A_i$ denotes the individuals that pass their individual pre-round budget checks. Thus, inactive individuals remain without additional charge, while active individuals that fail their checks are permanently retired before the release. On a TCT hit, each $x\in\mathcal C_i$ increments its hit count $h^{(x)}$ and extend its cumulative TCT reservation to $\smash{T_{h^{(x)}+1}\rho^{(x)}}$ to cover private calls through the next attributed hit. If this reservation fails, $x$ is retired after the current release. Together, these rules maintain the per-individual budget invariant $\smash{S^{(x)}+T_{J^{(x)}}\rho^{(x)} \le\varepsilon_{\mathrm{RDP}}^{(x)}}.$

\begin{theorem}[Approximate individual RDP filter for adaptive TCT; informal]
\label{thm:tct_individual_rdp}
Under the setup above, for every adaptive analyst satisfying the stated conditions, Algorithm~\ref{alg:tct_individual_rdp} satisfies $\delta_\infty$-approximate $\smash{(\alpha,\varepsilon_{\mathrm{RDP}}^{(x)})}$-individual RDP for every record $x$.
\end{theorem}
\textit{Proof Sketch.}
The main challenge beyond the global filter in \S\ref{subsec:rdp_filter} is to ensure that individual filtering preserves the neighboring relation. At any common prefix, deletion-stable activity and individual budget checks ensure that all records shared by the two neighboring datasets have identical accounting states and retirement decisions. Thus, the filtered execution datasets are either identical or differ only by $x$. 
Once this is established, the remainder follows the argument of Theorem~\ref{thm:tct_rdp_filter}, using $x$-specific privacy charges and reservations. The per-individual budget invariant yields an exact $\smash{(\alpha,\varepsilon_{\mathrm{RDP}}^{(x)})}$-RDP guarantee for the stopped augmented interaction; the individual anytime bound of \S\ref{subsec:individual-tct} ensures that clipping occurs with probability at most $\delta_\infty$ under either dataset; finally, dropping the augmentation yields the claimed approximate individual-RDP guarantee. Full details are deferred to \S\ref{app:individual_rdp_tct_proof}.

\section{Evaluation}
\label{sec:eval}

We validate our theoretical contributions via simulation of a representative DP analytics workload: a centralized server answering Laplace threshold queries under privacy constraints. Our code is available at \url{https://github.com/arcaulfield/adaptive-act}.

\textbf{Evaluation questions.}
We study three questions. \textbf{Q1:} Does Algorithm~\ref{alg:tct_individual_rdp} improve user retention (rounds until budget exhaustion) over standard RDP composition? \textbf{Q2:} How sensitive is Algorithm \ref{alg:tct-original} (Std. TCT) to mis-specifying the number of target hits, and what overhead does Adaptive TCT incur to avoid this tuning? \textbf{Q3:} How does Adaptive TCT's retention benefit vary with the empirical target-hit rate, including under mixed workloads and partial participation? Together, these questions test whether the theoretical advantage of Adaptive TCT translates into longer user retention, avoidance of advance hit-count specification, and robustness across realistic hit-rate and participation regimes.

\textbf{Methodology.}
We simulate $N=10{,}000$ users, each with RDP budget $\varepsilon_{\mathrm{RDP}}=1.0$. To model a heavy-tailed minority of high-activity users, we draw contribution intensities i.i.d. from $\mathrm{Beta}(0.5,2.0)$ (mean 0.2). Each round evaluates a Laplace threshold query: output $\top$ if $A_r+\mathrm{Lap}(1/\epsilon)\ge T$, where $A_r$ is the total attributed conversions at round $r$. We set $\varepsilon=0.01$ and $\alpha=75$, yielding per-round cost $\rho=3.75\times10^{-3}$ and target rate $q\approx0.4975$. The threshold $T$ is calibrated so $2\%$ of rounds produce a hit. We run these computationally lightweight simulations on a standard CPU-only machine.

We compare Adaptive TCT ({\bf A-TCT}) to standard RDP composition ({\bf Std. RDP}). A-TCT includes two schedules: \emph{Zeta-2} (Prop. \ref{thm:dynamic_adaptive_tct}) and \emph{Stitched} (Prop. \ref{thm:martingale_adaptive_tct}). Registration prepays $K_1\rho$ and failure probability $\delta_{\infty}$; subsequent cost accrues only on hits. Standard RDP charges $\rho$ every round.

We consider three participation models: \textbf{(S1)} full participation, all TCT; \textbf{(S2)} full participation with $50\%$ non-TCT rounds; \textbf{(S3)} $50\%$ subsampling with $50\%$ non-TCT interleaving (most realistic).

\begin{figure}[t]
    \centering
    \setlength{\tabcolsep}{1pt} %
    \renewcommand{\arraystretch}{1.0} %

    \begin{tabular}{ccc}
        \textbf{S1} &
        \textbf{S2} &
        \textbf{S3} \\[-0.2em]

        \includegraphics[width=0.32\textwidth]{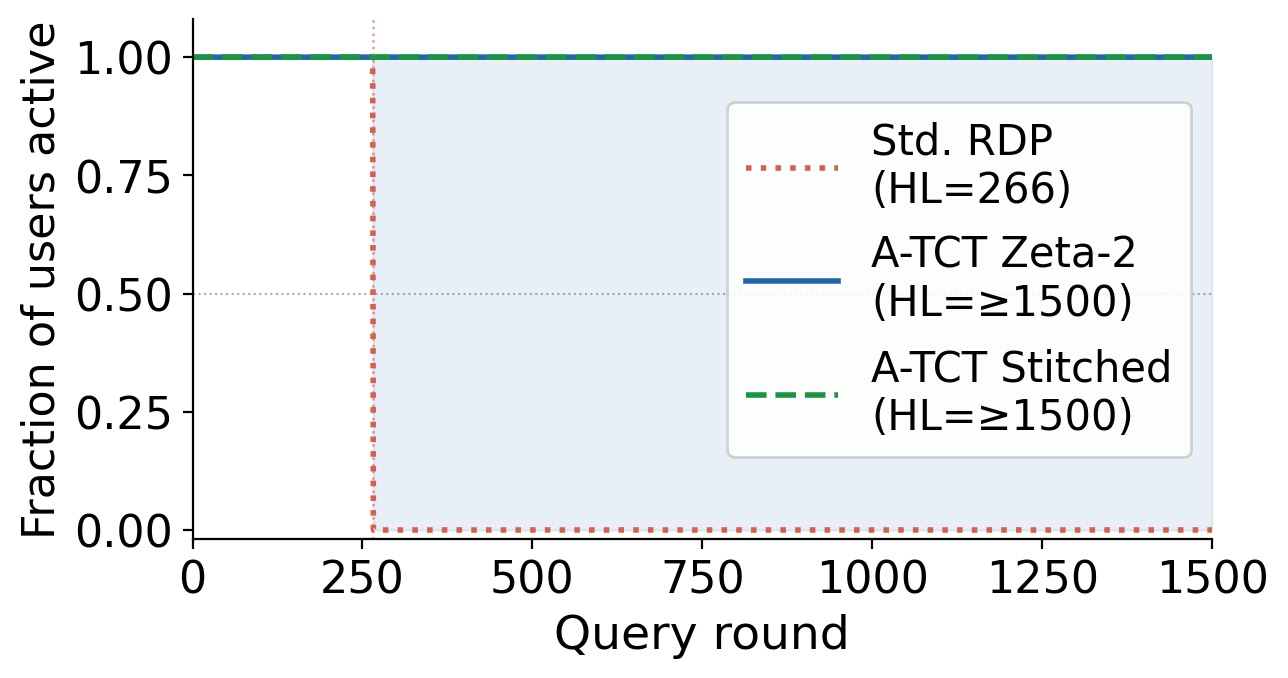} &
        \includegraphics[width=0.32\textwidth]{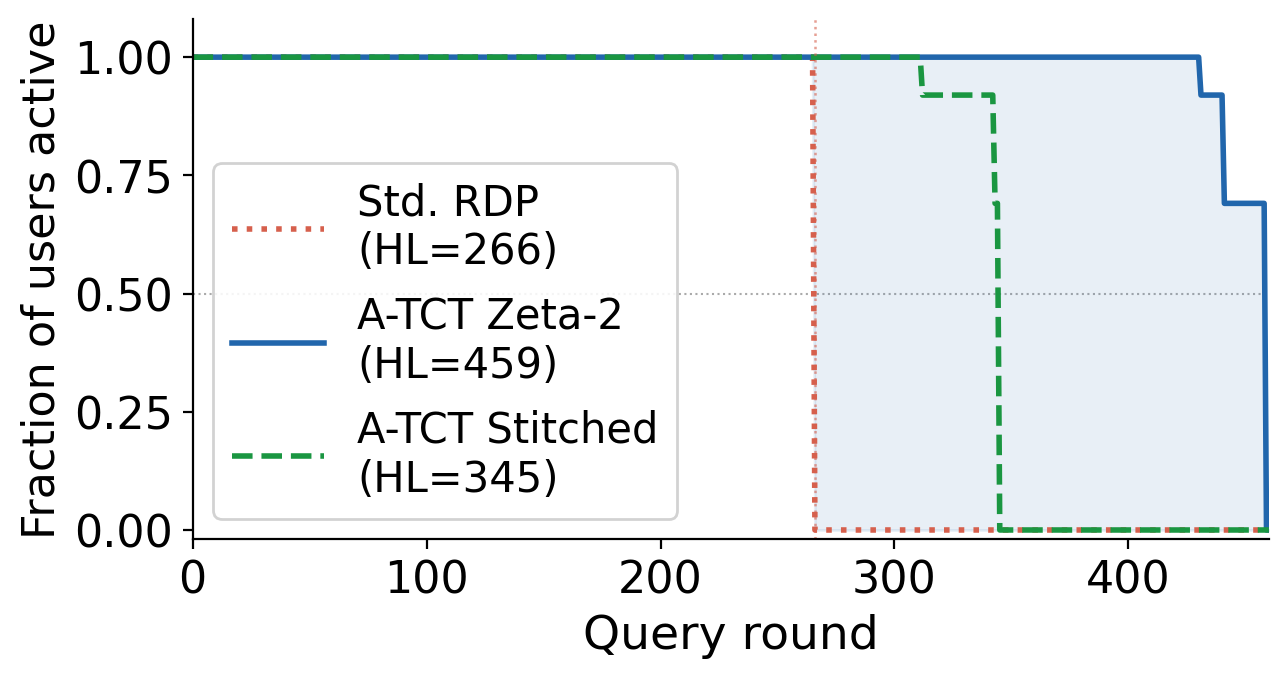} &
        \includegraphics[width=0.32\textwidth]{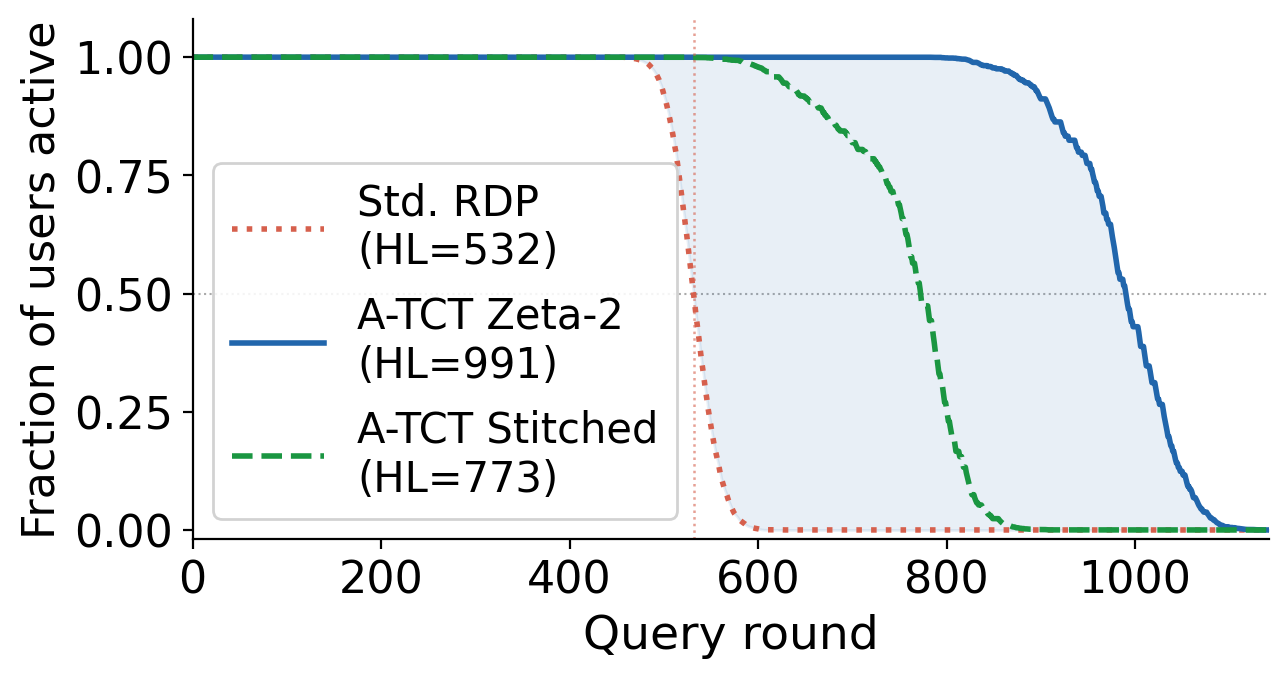} \\[-0.3em]

        \includegraphics[width=0.32\textwidth]{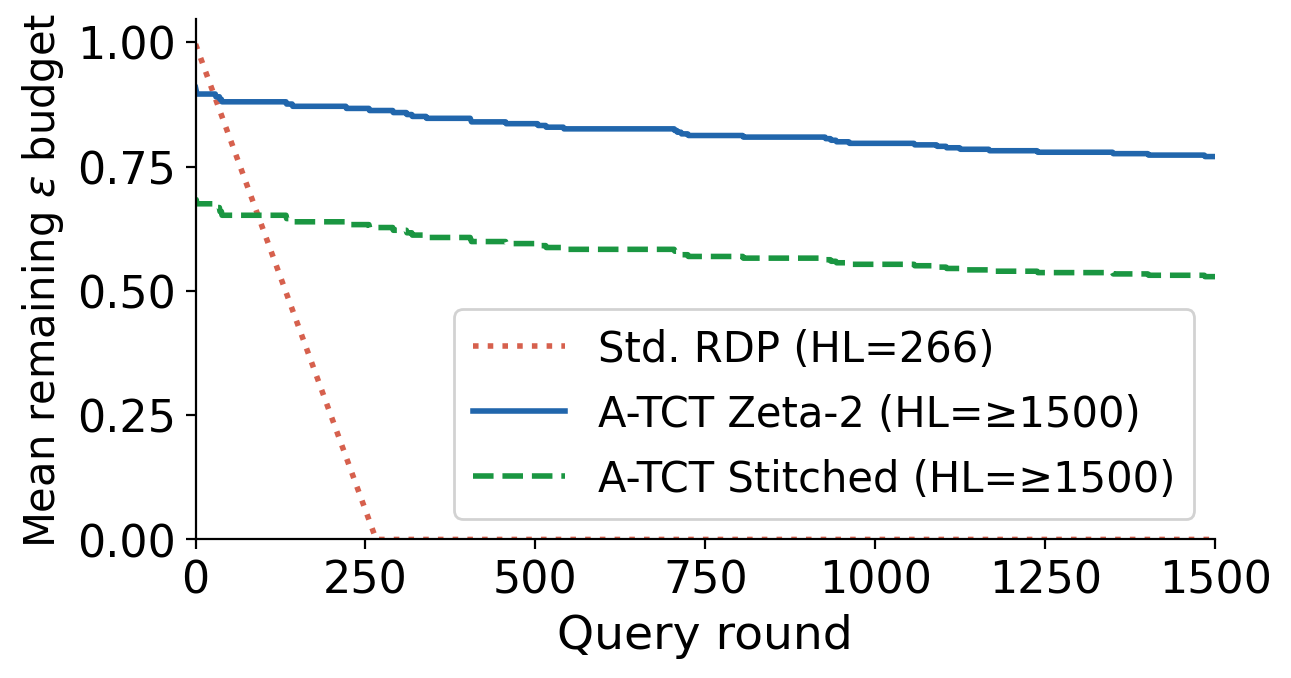} &
        \includegraphics[width=0.32\textwidth]{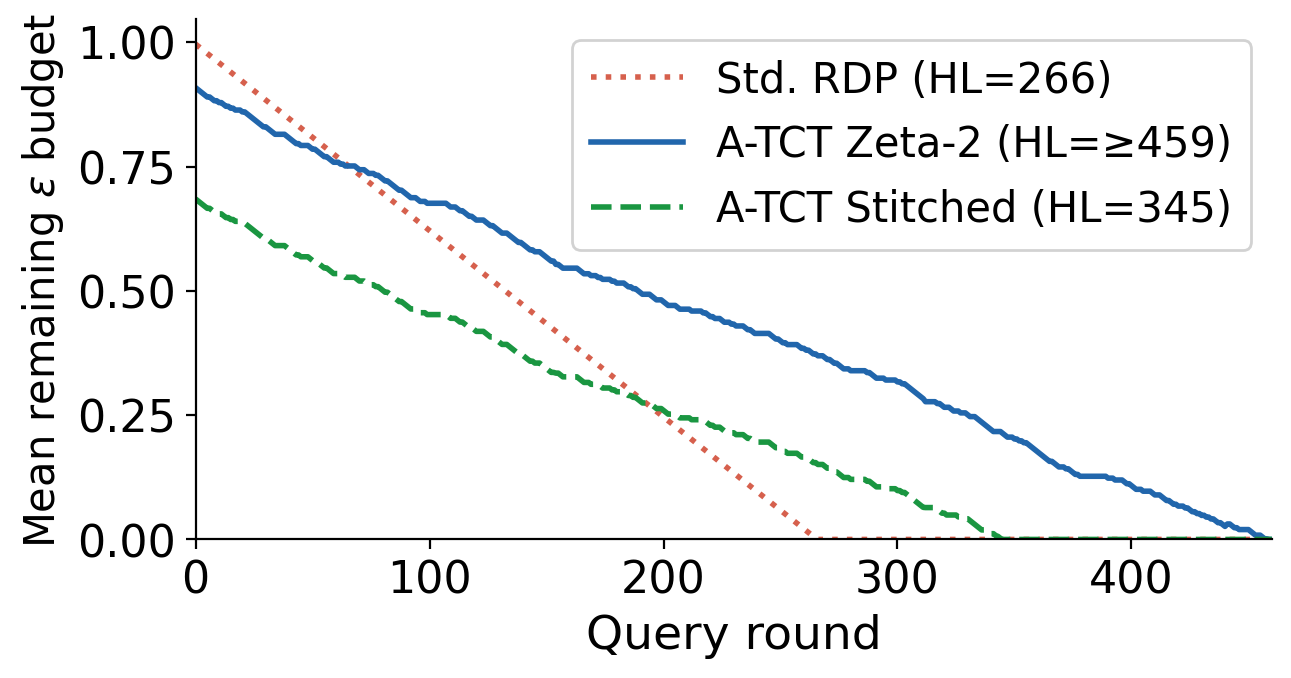} &
        \includegraphics[width=0.32\textwidth]{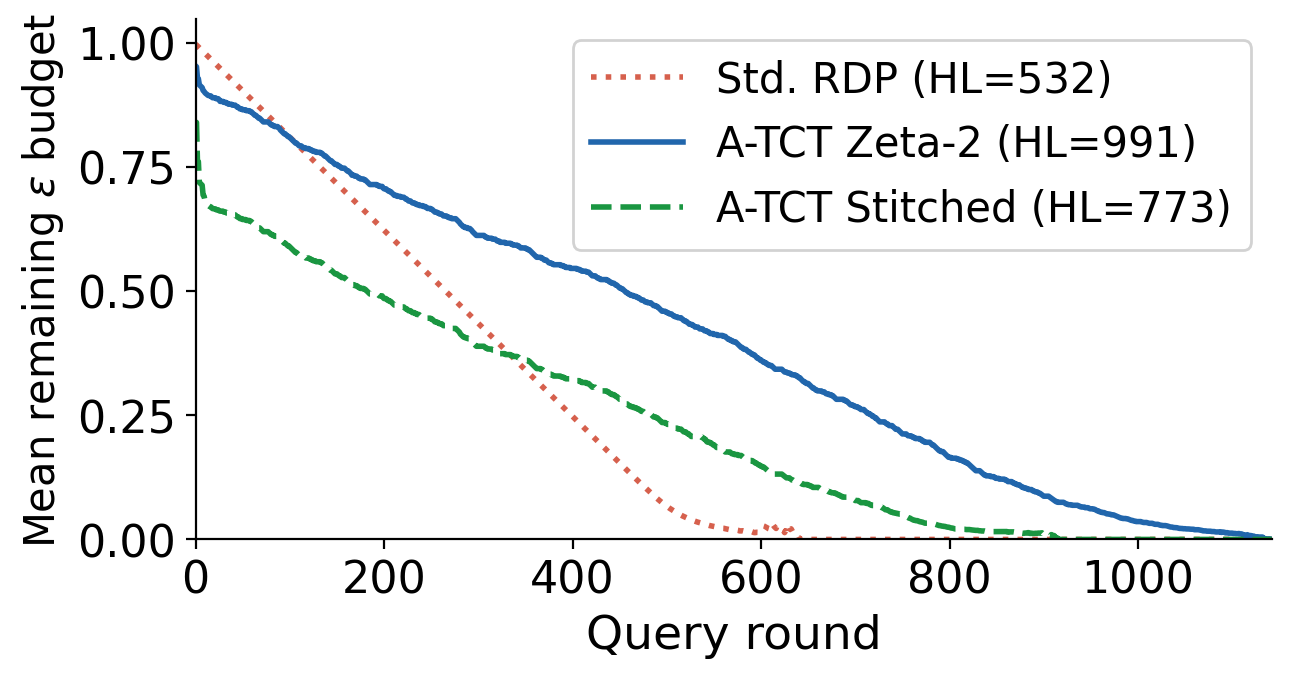}
    \end{tabular}

    \vspace{-0.25em}

    \caption{\textbf{Q1: User retention and budget degradation under A-TCT vs. Std. RDP.} ($\varepsilon=0.01$, $\alpha=75$, $\rho=0.00375$, $\delta_{\infty} = 10^{-2}$, $N=10000$)
    Top row: fraction of users retaining a positive privacy budget. Bottom row: mean remaining $\varepsilon_{\mathrm{RDP}}$ budget. Columns show S1, S2, and S3.}
    \vspace{-0.3cm}
    \label{fig:h1_retention_budget_grid}
\end{figure}

\textbf{Q1: User longevity under RDP filters.}
We measure \emph{half-life}, the round when $50\%$ of users exhaust their budget. Under standard RDP, depletion is determined solely by $\rho$. Under A-TCT, users pay a one-time registration charge (9.1\% for Zeta-2, 31.5\% for Stitched) and incur additional cost only on rare hit rounds (2\%). As a result, most users experience very few charges over the 1500-round experiment and retain most of their budget.

Figure~\ref{fig:h1_retention_budget_grid} shows both user retention and remaining budget across S1--S3. In all settings, Adaptive TCT extends user lifetime relative to standard RDP. In S1, all A-TCT users survive the full 1500 rounds, while standard RDP reaches half-life at round~266. In S2, standard RDP reaches 266, while Zeta-2 reaches $459$ rounds (+73\%) and Stitched 345 (+30\%). In S3, standard RDP reaches 532 rounds, while Zeta-2 reaches 991 (+86\%) and Stitched 773 (+45\%). The budget plots show the same pattern: RDP depletes smoothly, while A-TCT depletes in sparse, hit-driven steps. Comparing schedules, Zeta-2 consistently outperforms Stitched in this regime: although Stitched has better asymptotic scaling, its larger constant leads to a 3.4$\times$ higher registration charge, which dominates when users see few hits, with crossover near $k \approx 150$.

\begin{figure}[t]
    \centering

    \begin{minipage}[t]{0.32\textwidth}
        \centering
        \includegraphics[width=\linewidth]{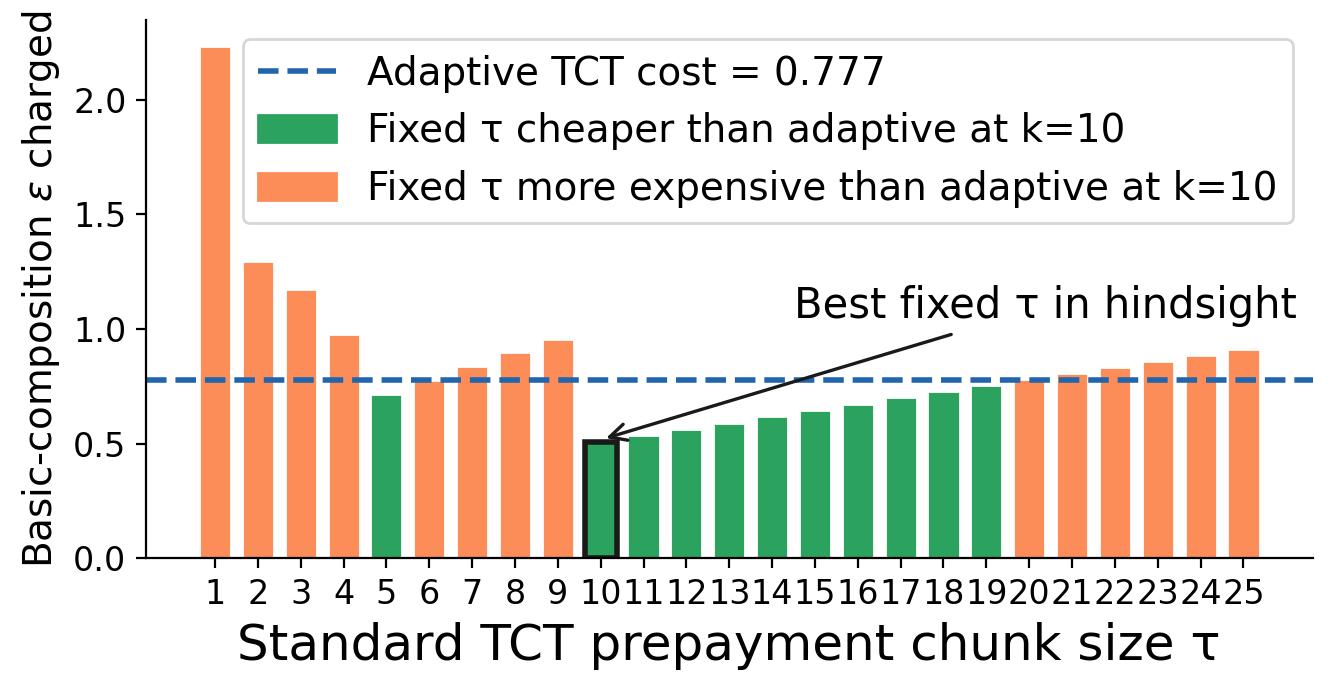}
        \captionof{figure}{\textbf{Q2: Fixed-$\tau$ cost for $k=10$ hits.} ($\varepsilon = 0.01$,  $\delta=10^{-2}$, S1)}
        \label{fig:adaptivity_fixed_tau}
    \end{minipage}%
    \hspace{0.015\textwidth}%
    \begin{minipage}[t]{0.32\textwidth}
        \centering
        \includegraphics[width=\linewidth]{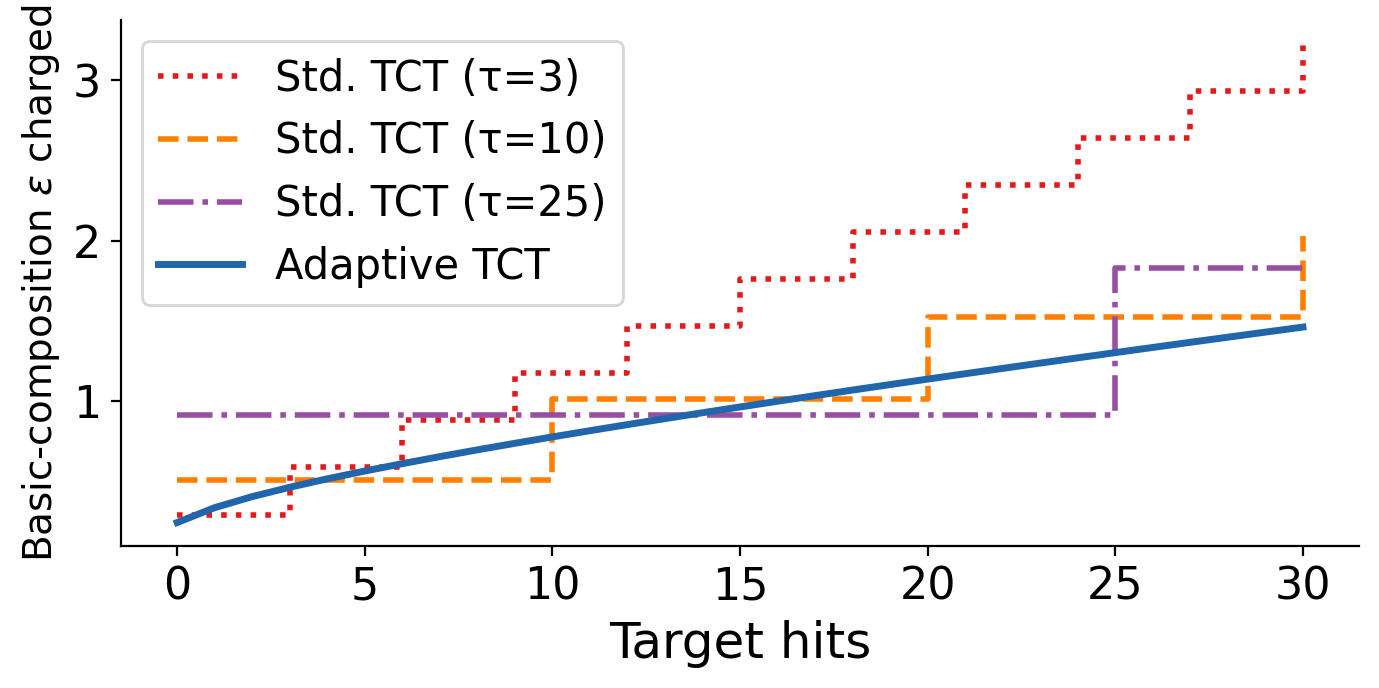}
        \captionof{figure}{\textbf{Q2: Cost across realized hit counts.} ($\varepsilon = 0.01$,  $\delta=10^{-2}$, S1)}
        \label{fig:adaptivity_diff_tau}
    \end{minipage}%
    \hspace{0.015\textwidth}%
    \begin{minipage}[t]{0.32\textwidth}
        \centering
        \includegraphics[width=\linewidth]{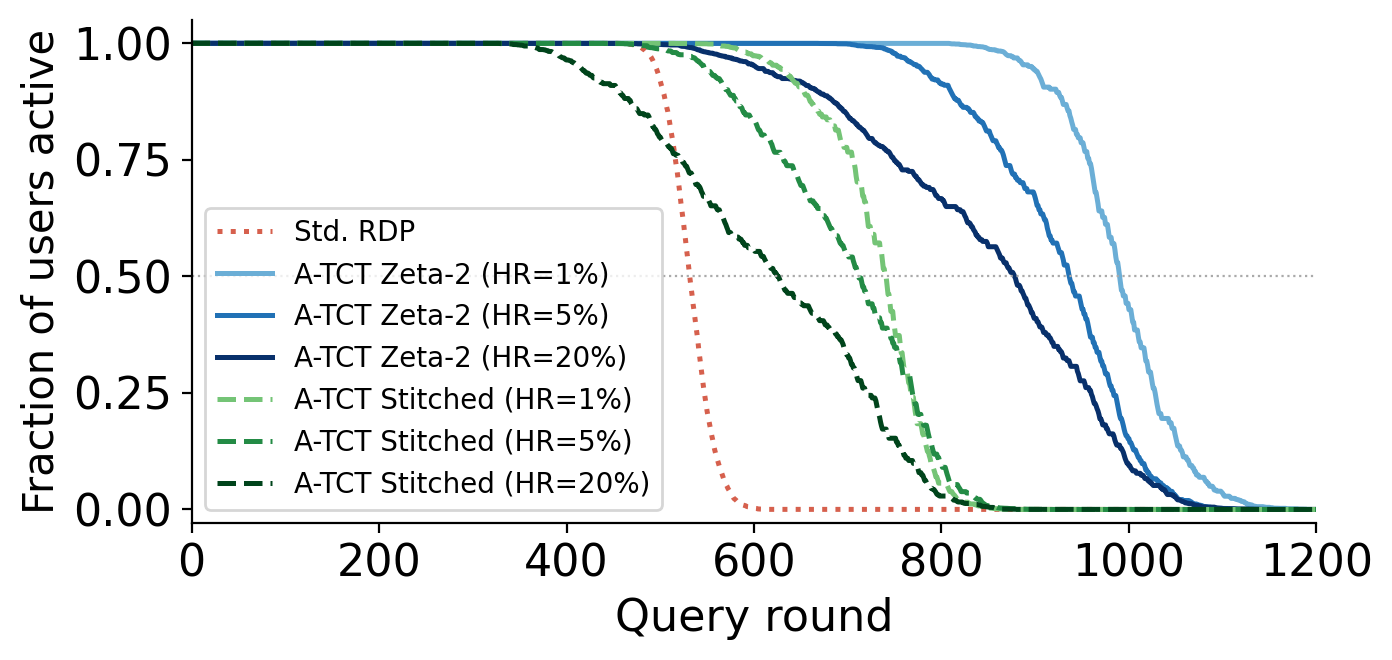}
        \captionof{figure}{\textbf{Q3: Retention under different hit rates (HR).} ($\varepsilon = 0.01$,  $\alpha=75$, $N=5000$, S3 )}
        \label{fig:h4_hit_rate_s3}
    \end{minipage}
    \vspace{-0.3cm}
\end{figure}

\textbf{Q2: Adaptivity overhead.}
Algorithm \ref{alg:tct-original} (standard non-adaptive TCT, labeled here Std. TCT) requires committing to $\tau$ at registration and prepaying $K_\tau$. We compare this to our A-TCT for the same realized number of hits, using basic composition to isolate the effect of having to choose $\tau$ before observing the workload. For $k=10$, sweeping $\tau\in\{1,\ldots,25\}$, the oracle choice $\tau=10$ yields cost $0.508$, while misspecification incurs $15\%$ to more than $4\times$ overhead (Figure~\ref{fig:adaptivity_fixed_tau}). A-TCT prepays only $K_1\varepsilon=0.244$ and reaches total cost $0.777$ after ten hits, within $\approx 1.6\times$ of the oracle without requiring prior knowledge of $k$.

Across $k\in[1,30]$, Std. TCT exhibits staircase behavior---over-reserving when $\tau$ is large and repeatedly re-paying when $\tau$ is small---while A-TCT grows smoothly with the realized hit count (Figure~\ref{fig:adaptivity_diff_tau}). Thus, Std. TCT is sensitive to choosing the wrong target-hit budget in advance, while A-TCT pays a modest anytime overhead to avoid this tuning problem entirely.

\textbf{Q3: TCT-favorable regimes.}
The benefit of TCT depends on the empirical hit rate $h$ relative to $q$. When $h\ll q$, most rounds incur no cost and as $h$ approaches $q$, savings diminish. We sweep $h\in\{0.01,0.05,0.20\}$ and evaluate all participation models.

Figure~\ref{fig:h4_hit_rate_s3} reports results for S3, the most conservative setting. Even when one in five TCT rounds produces a hit ($h=0.20$), A-TCT retains a $65\%$ half-life advantage over standard RDP. So, A-TCT's advantage is beyond very rare target events: it persists at higher hit rates and tapers as $h$ approaches $q$.

\begin{ack}

This work was supported in part by the Center for Smart Streetscapes, an NSF Engineering Research Center, under grant agreement EEC-2133516. M.L. is supported by NSERC (RGPIN-2022-04469) and a Canada CIFAR AI Chair with Amii.

A.C. did this work as part of an M.S. at Columbia while employed by Microsoft;
the work is unrelated to that employment. M.C. did this work as an undergraduate
at Columbia. R.G. did this work at Columbia, in part under a part-time engagement
with Meta; the work is unrelated to her current part-time role at Google. P.T.
began this work as a Ph.D. student at Columbia and continued it at Google.
\end{ack}

\bibliographystyle{plainnat}
\bibliography{mybib}

\begin{thebibliography}{46}
\providecommand{\natexlab}[1]{#1}
\providecommand{\url}[1]{\texttt{#1}}
\expandafter\ifx\csname urlstyle\endcsname\relax
  \providecommand{\doi}[1]{doi: #1}\else
  \providecommand{\doi}{doi: \begingroup \urlstyle{rm}\Url}\fi

\bibitem[Apple(2025)]{apple2025privacy}
Apple.
\newblock Understanding aggregate trends for apple intelligence using
  differential privacy, 2025.
\newblock URL
  \url{https://machinelearning.apple.com/research/differential-privacy-aggregate-trends}.

\bibitem[Blum et~al.(2013)Blum, Ligett, and Roth]{blum2013learning}
Avrim Blum, Katrina Ligett, and Aaron Roth.
\newblock A learning theory approach to noninteractive database privacy.
\newblock \emph{Journal of the ACM (JACM)}, 60\penalty0 (2):\penalty0 1--25,
  2013.

\bibitem[Boenisch et~al.(2023)Boenisch, M{\"u}hl, Dziedzic, Rinberg, and
  Papernot]{boenisch2023have}
Franziska Boenisch, Christopher M{\"u}hl, Adam Dziedzic, Roy Rinberg, and
  Nicolas Papernot.
\newblock Have it your way: Individualized privacy assignment for dp-sgd.
\newblock \emph{Advances in Neural Information Processing Systems},
  36:\penalty0 19073--19103, 2023.

\bibitem[Bun and Steinke(2016)]{bun2016concentrated}
Mark Bun and Thomas Steinke.
\newblock Concentrated differential privacy: Simplifications, extensions, and
  lower bounds.
\newblock In \emph{Theory of cryptography conference}, pages 635--658.
  Springer, 2016.

\bibitem[Carmon et~al.(2023)Carmon, Jambulapati, Jin, Lee, Liu, Sidford, and
  Tian]{carmon2023resqueing}
Yair Carmon, Arun Jambulapati, Yujia Jin, Yin~Tat Lee, Daogao Liu, Aaron
  Sidford, and Kevin Tian.
\newblock Resqueing parallel and private stochastic convex optimization.
\newblock In \emph{2023 IEEE 64th Annual Symposium on Foundations of Computer
  Science (FOCS)}, pages 2031--2058. IEEE, 2023.

\bibitem[Chen et~al.(2016)Chen, Chong, Kash, Moran, and
  Vadhan]{chen2016truthful}
Yiling Chen, Stephen Chong, Ian~A Kash, Tal Moran, and Salil Vadhan.
\newblock Truthful mechanisms for agents that value privacy.
\newblock \emph{ACM Transactions on Economics and Computation (TEAC)},
  4\penalty0 (3):\penalty0 1--30, 2016.

\bibitem[Cohen and Lyu(2023)]{CL23}
Edith Cohen and Xin Lyu.
\newblock The target-charging technique for privacy analysis across interactive
  computations.
\newblock \emph{Advances in neural information processing systems}, 2023.

\bibitem[Cummings et~al.(2015)Cummings, Ligett, Roth, Wu, and
  Ziani]{cummings2015accuracy}
Rachel Cummings, Katrina Ligett, Aaron Roth, Zhiwei~Steven Wu, and Juba Ziani.
\newblock Accuracy for sale: Aggregating data with a variance constraint.
\newblock In \emph{Proceedings of the 2015 conference on innovations in
  theoretical computer science}, pages 317--324, 2015.

\bibitem[Dong et~al.(2022)Dong, Roth, and Su]{dong2022gaussian}
Jinshuo Dong, Aaron Roth, and Weijie~J Su.
\newblock Gaussian differential privacy.
\newblock \emph{Journal of the Royal Statistical Society Series B: Statistical
  Methodology}, 84\penalty0 (1):\penalty0 3--37, 2022.

\bibitem[Doroshenko et~al.(2022)Doroshenko, Ghazi, Kamath, Kumar, and
  Manurangsi]{doroshenko2022connect}
Vadym Doroshenko, Badih Ghazi, Pritish Kamath, Ravi Kumar, and Pasin
  Manurangsi.
\newblock Connect the dots: Tighter discrete approximations of privacy loss
  distributions.
\newblock \emph{arXiv preprint arXiv:2207.04380}, 2022.

\bibitem[Dwork and Roth(2014)]{dwork2014algorithmic}
Cynthia Dwork and Aaron Roth.
\newblock The algorithmic foundations of differential privacy.
\newblock \emph{Foundations and trends{\textregistered} in theoretical computer
  science}, 9\penalty0 (3-4):\penalty0 211--487, 2014.

\bibitem[Dwork et~al.(2006{\natexlab{a}})Dwork, Kenthapadi, McSherry, Mironov,
  and Naor]{dwork2006our}
Cynthia Dwork, Krishnaram Kenthapadi, Frank McSherry, Ilya Mironov, and Moni
  Naor.
\newblock Our data, ourselves: Privacy via distributed noise generation.
\newblock In \emph{Annual international conference on the theory and
  applications of cryptographic techniques}, pages 486--503. Springer,
  2006{\natexlab{a}}.

\bibitem[Dwork et~al.(2006{\natexlab{b}})Dwork, McSherry, Nissim, and
  Smith]{dwork2006calibrating}
Cynthia Dwork, Frank McSherry, Kobbi Nissim, and Adam Smith.
\newblock Calibrating noise to sensitivity in private data analysis.
\newblock In \emph{Theory of Cryptography: Third Theory of Cryptography
  Conference, TCC 2006, New York, NY, USA, March 4-7, 2006. Proceedings 3},
  pages 265--284. Springer, 2006{\natexlab{b}}.

\bibitem[Dwork et~al.(2009)Dwork, Naor, Reingold, Rothblum, and
  Vadhan]{DNRRV09}
Cynthia Dwork, Moni Naor, Omer Reingold, Guy~N. Rothblum, and Salil Vadhan.
\newblock On the complexity of differentially private data release: efficient
  algorithms and hardness results.
\newblock In \emph{Proceedings of the 41st Annual ACM Symposium on Theory of
  Computing}, STOC '09, pages 381--390, 2009.

\bibitem[Dwork et~al.(2010)Dwork, Rothblum, and Vadhan]{dwork2010boosting}
Cynthia Dwork, Guy~N Rothblum, and Salil Vadhan.
\newblock Boosting and differential privacy.
\newblock In \emph{2010 IEEE 51st annual symposium on foundations of computer
  science}, pages 51--60. IEEE, 2010.

\bibitem[Ebadi et~al.(2015)Ebadi, Sands, and Schneider]{ebadi2015differential}
Hamid Ebadi, David Sands, and Gerardo Schneider.
\newblock Differential privacy: Now it's getting personal.
\newblock \emph{ACM Sigplan Notices}, 50\penalty0 (1):\penalty0 69--81, 2015.

\bibitem[Feldman and Zrnic(2021)]{feldman2021individual}
Vitaly Feldman and Tijana Zrnic.
\newblock Individual privacy accounting via a renyi filter.
\newblock \emph{Advances in Neural Information Processing Systems},
  34:\penalty0 28080--28091, 2021.

\bibitem[Ghazi et~al.(2022)Ghazi, Kamath, Kumar, and
  Manurangsi]{ghazi2022faster}
Badih Ghazi, Pritish Kamath, Ravi Kumar, and Pasin Manurangsi.
\newblock Faster privacy accounting via evolving discretization.
\newblock In \emph{International Conference on Machine Learning}, pages
  7470--7483. PMLR, 2022.

\bibitem[Ghosh and Roth(2011)]{ghosh2011selling}
Arpita Ghosh and Aaron Roth.
\newblock Selling privacy at auction.
\newblock In \emph{Proceedings of the 12th ACM conference on Electronic
  commerce}, pages 199--208, 2011.

\bibitem[Gopi et~al.(2021)Gopi, Lee, and Wutschitz]{gopi2021numerical}
Sivakanth Gopi, Yin~Tat Lee, and Lukas Wutschitz.
\newblock Numerical composition of differential privacy.
\newblock \emph{Advances in Neural Information Processing Systems},
  34:\penalty0 11631--11642, 2021.

\bibitem[Hardt and Rothblum(2010)]{HR10}
Moritz Hardt and Guy~N. Rothblum.
\newblock A multiplicative weights mechanism for privacy-preserving data
  analysis.
\newblock In \emph{Proceedings of the 2010 IEEE 51st Annual Symposium on
  Foundations of Computer Science}, FOCS '10, pages 61--70, 2010.

\bibitem[Jorgensen et~al.(2015)Jorgensen, Yu, and
  Cormode]{jorgensen2015conservative}
Zach Jorgensen, Ting Yu, and Graham Cormode.
\newblock Conservative or liberal? personalized differential privacy.
\newblock In \emph{2015 IEEE 31St international conference on data
  engineering}, pages 1023--1034. IEEE, 2015.

\bibitem[Kairouz et~al.(2015)Kairouz, Oh, and
  Viswanath]{kairouz2015composition}
Peter Kairouz, Sewoong Oh, and Pramod Viswanath.
\newblock The composition theorem for differential privacy.
\newblock In \emph{International conference on machine learning}, pages
  1376--1385. PMLR, 2015.

\bibitem[Kaplan et~al.(2021)Kaplan, Mansour, and Stemmer]{kaplan2021sparse}
Haim Kaplan, Yishay Mansour, and Uri Stemmer.
\newblock The sparse vector technique, revisited.
\newblock In \emph{Conference on Learning Theory}, pages 2747--2776. PMLR,
  2021.

\bibitem[Koskela et~al.(2020)Koskela, J{\"a}lk{\"o}, and
  Honkela]{koskela2020computing}
Antti Koskela, Joonas J{\"a}lk{\"o}, and Antti Honkela.
\newblock Computing tight differential privacy guarantees using fft.
\newblock In \emph{International Conference on Artificial Intelligence and
  Statistics}, pages 2560--2569. PMLR, 2020.

\bibitem[Koskela et~al.(2022)Koskela, Tobaben, and
  Honkela]{koskela2022individual}
Antti Koskela, Marlon Tobaben, and Antti Honkela.
\newblock Individual privacy accounting with gaussian differential privacy.
\newblock \emph{arXiv preprint arXiv:2209.15596}, 2022.

\bibitem[L{\'e}cuyer(2021)]{lecuyer2021practical}
Mathias L{\'e}cuyer.
\newblock Practical privacy filters and odometers with r$\backslash$'enyi
  differential privacy and applications to differentially private deep
  learning.
\newblock \emph{arXiv preprint arXiv:2103.01379}, 2021.

\bibitem[Liu and Talwar(2019)]{liu2019private}
Jingcheng Liu and Kunal Talwar.
\newblock Private selection from private candidates.
\newblock In \emph{Proceedings of the 51st Annual ACM SIGACT Symposium on
  Theory of Computing}, pages 298--309, 2019.

\bibitem[Lyu et~al.(2016)Lyu, Su, and Li]{lyu2016understanding}
Min Lyu, Dong Su, and Ninghui Li.
\newblock Understanding the sparse vector technique for differential privacy.
\newblock \emph{arXiv preprint arXiv:1603.01699}, 2016.

\bibitem[Mironov(2017)]{mironov2017renyi}
Ilya Mironov.
\newblock R{\'e}nyi differential privacy.
\newblock In \emph{2017 IEEE 30th computer security foundations symposium
  (CSF)}, pages 263--275. IEEE, 2017.

\bibitem[Papernot and Steinke(2021)]{papernot2021hyperparameter}
Nicolas Papernot and Thomas Steinke.
\newblock Hyperparameter tuning with renyi differential privacy.
\newblock \emph{arXiv preprint arXiv:2110.03620}, 2021.

\bibitem[Regehr et~al.(2026)Regehr, Hu, Leeman, Manurangsi, Tholoniat, and
  L{\'e}cuyer]{regehr2026natural}
Matthew Regehr, Bingshan Hu, Ethan Leeman, Pasin Manurangsi, Pierre Tholoniat,
  and Mathias L{\'e}cuyer.
\newblock Privacy filters are captured by residues: A characterization of free
  natural filters and the cost of adaptivity, 2026.
\newblock URL \url{https://arxiv.org/abs/2602.15815}.

\bibitem[Rogers et~al.(2016)Rogers, Roth, Ullman, and
  Vadhan]{rogers2016privacy}
Ryan~M Rogers, Aaron Roth, Jonathan Ullman, and Salil Vadhan.
\newblock Privacy odometers and filters: Pay-as-you-go composition.
\newblock \emph{Advances in Neural Information Processing Systems}, 29, 2016.

\bibitem[Roth and Roughgarden(2010)]{RR10}
Aaron Roth and Tim Roughgarden.
\newblock Interactive privacy via the median mechanism.
\newblock In \emph{Proceedings of the 42nd ACM Symposium on Theory of
  Computing}, STOC '10, pages 765--774, 2010.

\bibitem[Roth et~al.(2019)Roth, Noble, Falk, and Haeberlen]{roth2019honeycrisp}
Edo Roth, Daniel Noble, Brett~Hemenway Falk, and Andreas Haeberlen.
\newblock Honeycrisp: Large-scale differentially private aggregation without a
  trusted core.
\newblock In \emph{Proceedings of the 27th ACM Symposium on Operating Systems
  Principles}, pages 196--210, 2019.

\bibitem[Smith and Thakurta(2022)]{smith2022fully}
Adam Smith and Abhradeep Thakurta.
\newblock Fully adaptive composition for gaussian differential privacy.
\newblock \emph{arXiv preprint arXiv:2210.17520}, 2022.

\bibitem[Sommer et~al.(2018)Sommer, Meiser, and Mohammadi]{sommer2018privacy}
David Sommer, Sebastian Meiser, and Esfandiar Mohammadi.
\newblock Privacy loss classes: The central limit theorem in differential
  privacy.
\newblock \emph{Cryptology ePrint Archive}, 2018.

\bibitem[Tholoniat et~al.(2024)Tholoniat, Kostopoulou, McNeely, Sodhi,
  Varanasi, Case, Cidon, Geambasu, and L{\'e}cuyer]{tholoniat2024cookie}
Pierre Tholoniat, Kelly Kostopoulou, Peter McNeely, Prabhpreet~Singh Sodhi,
  Anirudh Varanasi, Benjamin Case, Asaf Cidon, Roxana Geambasu, and Mathias
  L{\'e}cuyer.
\newblock Cookie monster: Efficient on-device budgeting for
  differentially-private ad-measurement systems.
\newblock In \emph{Proceedings of the ACM SIGOPS 30th Symposium on Operating
  Systems Principles}, pages 693--708, 2024.

\bibitem[Tran et~al.(2026)Tran, Koskela, R{\"a}is{\"a}, and Honkela]{tran2026f}
Long Tran, Antti Koskela, Ossi R{\"a}is{\"a}, and Antti Honkela.
\newblock $ f $-differential privacy filters: Validity and approximate
  solutions.
\newblock \emph{arXiv preprint arXiv:2602.06756}, 2026.

\bibitem[Vadhan and Zhang(2023)]{VZ23}
Salil Vadhan and Wanrong Zhang.
\newblock Concurrent composition theorems for differential privacy.
\newblock In \emph{Proceedings of the 55th Annual ACM Symposium on Theory of
  Computing}, STOC 2023, page 507–519, New York, NY, USA, 2023. Association
  for Computing Machinery.
\newblock ISBN 9781450399135.
\newblock \doi{10.1145/3564246.3585241}.
\newblock URL \url{https://doi.org/10.1145/3564246.3585241}.

\bibitem[{W3C Private Advertising Technology Working
  Group}(2024)]{w3c-attribution-2024}
{W3C Private Advertising Technology Working Group}.
\newblock Attribution level~1.
\newblock W3C Working Draft, 2024.
\newblock URL \url{https://www.w3.org/TR/attribution/}.

\bibitem[Whitehouse et~al.(2023)Whitehouse, Ramdas, Rogers, and
  Wu]{whitehouse2023fullyadaptivecompositiondifferential}
Justin Whitehouse, Aaditya Ramdas, Ryan Rogers, and Zhiwei~Steven Wu.
\newblock Fully adaptive composition in differential privacy, 2023.
\newblock URL \url{https://arxiv.org/abs/2203.05481}.

\bibitem[Whitehouse et~al.(2025)Whitehouse, Wu, and
  Ramdas]{whitehouse2025timeuniformselfnormalizedconcentrationvectorvalued}
Justin Whitehouse, Zhiwei~Steven Wu, and Aaditya Ramdas.
\newblock Time-uniform self-normalized concentration for vector-valued
  processes, 2025.
\newblock URL \url{https://arxiv.org/abs/2310.09100}.

\bibitem[Yu et~al.(2022)Yu, Kamath, Kulkarni, Liu, Yin, and
  Zhang]{yu2022individual}
Da~Yu, Gautam Kamath, Janardhan Kulkarni, Tie-Yan Liu, Jian Yin, and Huishuai
  Zhang.
\newblock Individual privacy accounting for differentially private stochastic
  gradient descent.
\newblock \emph{arXiv preprint arXiv:2206.02617}, 2022.

\bibitem[Zhu and Wang(2020)]{zhu2020improving}
Yuqing Zhu and Yu-Xiang Wang.
\newblock Improving sparse vector technique with renyi differential privacy.
\newblock \emph{Advances in neural information processing systems},
  33:\penalty0 20249--20258, 2020.

\bibitem[Zhu et~al.(2022)Zhu, Dong, and Wang]{zhu2022optimal}
Yuqing Zhu, Jinshuo Dong, and Yu-Xiang Wang.
\newblock Optimal accounting of differential privacy via characteristic
  function.
\newblock In \emph{International Conference on Artificial Intelligence and
  Statistics}, pages 4782--4817. PMLR, 2022.

\end{thebibliography}
\newpage

\appendix
\section{Extended Preliminaries: The Public--Private Decomposition}
\label{app:mixture_view}

The (generalized) $q$-target definition (Definition~\ref{def:q-target}) relies on expressing the output law of a mechanism as a mixture of a common \emph{data-independent publich} distribution and a (pair of) \emph{data-dependent private} distributions. In this appendix we collect some foundational facts that justify this decomposition. The results are elementary, but we include them for completeness, as they clarify precisely when and why the TCT accounting is valid.

Throughout this appendix, we fix a pair of neighboring datasets $D^0\sim D^1$ and write $Q^b:=\text{Law}(\mathcal M(D^b))$, for $b\in\{0,1\}$. We write $R^b\sim Q^b$ to denote a random output drawn from $Q^b$ and write $Q^b(E)$ to denote the probability of a measurable set $E$. We assume that the output space $\Omega$ is standard Borel. 

\subsection{Existence of the Public--Private Decomposition}

\begin{proposition}[Existence of mixture views]\label{prop:existence_mixture}
Let $\mathcal M$ be an arbitrary mechanism and $D^0, D^1$ be neighboring datasets. Let $(R^0,R^1)$ be any coupling of $Q^0$ and $Q^1$, where $Q^b=\text{Law}(\mathcal M(D^b))$ for $b\in\{0,1\}$, and let $p =\Pr[R^0=R^1] \in [0,1]$. There exist probability measures $C,B^0,B^1$ such that
\begin{align*}
    Q^b=pC+(1-p)B^b, \quad b\in\{0,1\}.
\end{align*}
Moreover, the mixture can be sampled using a latent indicator variable $Y \sim \mathrm{Ber}(p)$. Namely, conditional on $Y=1$, the output has the common
law $C$, and conditional on $Y=0$, it has law $B^b$ on dataset $D^b$.
\end{proposition}
\begin{proof}
Fix an arbitrary coupling $(R^0, R^1)$ and let $p = \Pr[R^0 = R^1]$. Note that the cases $p=0$ and $p=1$ are trivial. When $p \in (0,1)$, we define
\begin{align*}
    C(E) &= \Pr[R^0 \in E | R^0 = R^1] = \Pr[R^1 \in E | R^0 = R^1], \\
    B^b(E) &=  \Pr[R^b \in E | R^0 \not = R^1]  \quad b \in \{0,1\},
\end{align*}
for all measurable $E$. Thus, it directly follows that $Q^b(E) = p C(E)+(1-p)B^b(E)$ for all measurable $E.$

To see the equivalent sampling interpretation, we fix a $b\in\{0,1\}$ and consider the following procedure: 1. sample a latent indicator $Y\sim\mathrm{Ber}(p)$, and 2. if $Y=1$, sample $\widetilde R^b\sim C$, and otherwise, sample $\widetilde R^b\sim B^b$. It is not hard to see that the resulting output satisfies $\Pr[\widetilde R^b\in E] = pC(E)+(1-p)B^b(E)=Q^b(E)$ for every measurable $E$. Thus, $\widetilde R^b\overset{d}{=}\mathcal M(D^b)$. Note that both the distribution of $Y$ and the conditional output law $C$ when $Y=1$ are identical under $D^0$ and $D^1$. Consequently, the public branch
does not distinguish between the two neighboring datasets.
\end{proof}
We emphasize that the mixture decomposition is not unique. In particular, the latent indicator parameter $p$ and thus the common conditional laws $C$ depend on the choice of coupling. Moreover, we do not require the private branch $B^0,B^1$ inherit the privacy parameters of $Q^0,Q^1$, as this is an additional requirement due to the generalized $q$-target definition, rather than a property of the mixture decomposition itself.

\subsection{Privacy Loss Concentrates on the Private Branch}

In the public-private decomposition, we separate a common component from the potentially distinguishable private branches, and since the common component is identical across  neighboring datasets, mixing it into the private branches can only reduce the distinguishability of the resulting output distributions. Indeed, for a decomposition $Q^b=pC+(1-p)B^b$, the mechanisms output laws $Q^0$ and $Q^1$ can be obtained from the private branches $B^0$ and $B^1$ respectively, by applying the same Markov kernel that replaces an output with an independent draw from $C$ with probability $p$. Consequently, by data processing, $T(Q^0,Q^1)\ge T(B^0,B^1),$ where $T$ denotes the tradeoff function. Thus, even if $\mathcal M$ is $f$-DP, i.e., $T(Q^0,Q^1)\ge f$, this does not imply $T(B^0,B^1)\ge f$.

The following proposition quantifies this relationship between the distinguishability of the original output distributions and that of their private branches in terms of arbitrary $f$-divergences.

\begin{proposition}[$f$-divergence reduction]\label{prop:f_div_reduction}
Under the decomposition of Proposition~\ref{prop:existence_mixture}, for any convex $f : \R^+ \to \R$ with $f(1)=0$,
\begin{align*}
    D_f(Q^0 \| Q^1) \leq (1-p) D_f(B^0 \| B^1),
\end{align*}
where $Q^b$ is the law of $M(D^b)$ for $b=\{0,1\}.$ In particular, for $\alpha>1$,
\begin{align*}
 e^{(\alpha-1)D_\alpha(Q^0\|Q^1)}-1
 \le (1-p)(e^{(\alpha-1)D_\alpha(B^0\|B^1)}-1).
\end{align*}
\end{proposition}
\begin{proof}
By joint convexity of $f$-divergences,
\begin{align*}
    D_f(Q^0 \| Q^1)= D_f(pC + (1-p)B^0 \| pC + (1-p)B^1)
    \leq p D_f(C \| C) + (1-p) D_f(B^0 \| B^1),
\end{align*}
and $D_f(C \| C) = f(1) = 0$.  For the Renyi claim, one can apply this inequality to $f_\alpha(t)=t^\alpha-1$ and use $D_{f_\alpha}(P\|Q)=e^{(\alpha-1)D_\alpha(P\|Q)}-1$.
\end{proof}

This distinction motivates the additional privacy requirement of private branches in Definition~\ref{def:q-target}, where, given a $(\mathsf D, d)$-DP mechanism, i.e., $\mathsf D(Q^0,Q^1)\preceq d$, we explicitly require its private branches to satisfy $\mathsf D(B^0,B^1)\preceq d$ as well.

To illustrate, in the context of $f$-DP, this requirement becomes $T(B^0,B^1)\ge f$, or equivalently,
\begin{align*}
    H_\lambda(B^1\|B^0) \le 1+f^*(-\lambda), \qquad \forall\lambda\ge 0,
\end{align*}
where $H_\lambda$ denotes the hockey-stick divergence and $f^*$ is the convex conjugate of $f$. In contrast, Proposition~\ref{prop:f_div_reduction} implies that, for
$p<1$ and $\lambda\ge 1$,
\begin{align*}
    H_\lambda(B^1\|B^0) \ge \frac{H_\lambda(Q^1\|Q^0)}{1-p}.
\end{align*}
Thus, the mixture decomposition provides a lower bound on the private-branch divergence, rather than the upper bound required for privacy.

\subsection{The Maximal Decomposition}
As discussed above, the public-private decomposition is generally not unique, and different couplings of the output distributions may yield different latent indicator parameter $p$. A natural question is how large this $p$ can be. The following fact characterizes this maximum in terms of the TV distance via the classical max coupling construction.

\begin{proposition}[Maximal mixture decomposition]\label{prop:maximal_mixture}
For any mechanism $\mathcal M$ and neighboring $D^0, D^1$, define $\lambda=Q^0+Q^1$ and write $q_b= dQ^b/ d\lambda$. Then, 
Then $Q^b=p^*C^*+(1-p^*)B^{b,*}$ with $C^*=\frac{\mu}{p^*}$ and $B^{b,*}=\frac{Q^b-\mu}{1-p^*},$ for $ b\in\{0,1\}$, where $\mu(E):=\int_E \min\{q_0(\omega),q_1(\omega)\} d\lambda(\omega)$ and $p^*=\mu(\Omega)=1-\operatorname{TV}(Q^0,Q^1).$
Furthermore, every decomposition $Q^b=pC+(1-p)B^b$ with a common probability measure $C$ satisfies $p\le p^*$. 

Consequently, there exists a coupling $(R^{0,*},R^{1,*})$ of $Q^0,Q^1$ satisfying
$\Pr[R^{0,*}=R^{1,*}]=p^*$
\end{proposition}

Although the maximal decomposition extracts the largest possible common component, it does not necessarily preserve the privacy guarantees of the original mechanism on the private branches. In fact, the private branches $B^{0,}$ and $B^{1,}$ are mutually singular whenever $Q^0\neq Q^1$, i.e., the output distributions are different across neighboring datasets.  

On the other hand, privacy guarantees constrain how small the maximal common probability $p^*$ can be. Intuitively, a stronger privacy guarantee makes the output distributions harder to distinguish, thereby forcing greater overlap between them. The following proposition quantifies this relationship for several standard privacy notions.

\begin{proposition}\label{prop:lb_pstar}
If $\mathcal M$ is $\varepsilon$-DP, then $p^* \geq \frac{2}{e^\varepsilon +1}$ for all neighboring datasets; if $M$ is $(\varepsilon,\delta)$-DP, then $p^* \geq \frac{2(1-\delta)}{e^\varepsilon +1}$ for all neighboring datasets; if $M$ is $f$-DP, $p^* \geq \inf_{\alpha \in [0,1]} \alpha + f(\alpha)$.
\end{proposition}
\begin{proof}
The first two claims follow from the standard sharp bound $\mathrm{TV}(Q^0,Q^1) \le \frac{e^\varepsilon-1+2\delta}{e^\varepsilon+1}$. For the third claim, by the testing interpretation of total variation, we have $ 1-\mathrm{TV}(Q^0,Q^1) =\inf_{a\in[0,1]}\{a+T(Q^0,Q^1)(a)\} \ge\inf_{a\in[0,1]}\{a+f(a)\}.$
\end{proof}

These bounds characterize the overlap guaranteed by the privacy parameters of the original mechanism, without imposing any privacy constraint on the private branches.
Nevertheless, they reveal an interesting connection to the canonical NotPrior target of \citet{CL23}, which we explore in Appendix~\ref{app:generalized-q-target-discussion}.

\section{Discussion on generalized $q$-target}
\label{app:generalized-q-target-discussion}

Appendix~\ref{app:mixture_view} shows the existence of the public-private mixture decomposition, but its private branches need not inherit the privacy guarantees of the original mechanism. Beyond the public-private mixture decomposition, generalized $q$-targets impose two additional requirements: 1. the private branches must each assign probability at least $q$ to the target set $\top$, i.e., $\min{B^0(\top),B^1(\top)}\ge q$; and 2. the private branches must preserve the privacy guarantees of the original mechanism, i.e., if $\mathcal M$ is $(\mathsf D,d)$-DP, then $\mathsf D(B^0,B^1)\preceq d$. Neither requirement is guaranteed by the mixture representation alone.

In this appendix, we investigate the implications and limitations of these additional requirements imposed by generalized $q$-targets under these additional requirements.
We first explore the connection between maximal coupling and the canonical NotPrior target of \citet{CL23}. We then investigate the limitations of generalized $q$-targets under worst-case privacy guarantees, clarify their relationship to the original $q$-target formulation, and provide a nontrivial example of a generalized $q$-target under RDP.

\subsection{NotPrior target and Maximal Coupling}

One of the key results of \citet{CL23} is the existence of a universal $q$-target for pure-DP mechanisms. Specifically, for any output $\bot\in\Omega$, they show that the NotPrior target $\top=\Omega\setminus{\bot}$ is a $q$-target with $q=1/(e^\varepsilon+1)$ for every pure $\varepsilon$-DP mechanism. Namely, there always \emph{exists} a public-private mixture decomposition in which the private branches remain $\varepsilon$-DP and each assigns probability at least $q$ to $\top$.

However, this guarantee alone does not ensure privacy savings through the public branch. While the $q$-target condition lower-bounds the target-hit probability under the private branches, it imposes no positive lower bound on the public-branch probability $p$. In particular, if every decomposition has $p=0$, then every mechanism invocation is privacy-relevant, and thus target charging provides no savings in the number of private calls.

At first glance, this limitation may seem surprising in light of the maximal coupling results in Appendix~\ref{app:mixture_view}, where Proposition~\ref{prop:lb_pstar} shows that every pure $\varepsilon$-DP mechanism satisfies $p^*\ge\frac{2}{e^\varepsilon+1}=2q>0.$ However, this bound concerns the maximal common mass without any privacy constraint on the residual branches. As we have seen, the maximal decomposition generally fails to preserve the original privacy guarantee. Thus, the positivity of $p^*$ does not resolve the question of whether a valid decomposition can have $p>0$.

\begin{remark}
    Interestingly, the relationship $p^*\ge 2q$ is sharp for binary randomized response. Taking one outcome as the default output $\bot$ and the other as the target $\top$, the two output distributions have common mass $1/(e^\varepsilon+1)=q$ on each outcome. Consequently, their total overlap is $p^*=2q$.

    The factor of two numerical relationship thus arises from the two equal contributions to the common mass, one from the default output and the other from the target. This relationship concerns unconstrained overlap and does not imply that the common mass can be extracted while preserving the original privacy guarantee on the private branches.
\end{remark}

In fact, the same randomized-response example reveals a stronger limitation. For any $\varepsilon>0$, $\varepsilon$-DP binary randomized response admits both a positive
NotPrior target parameter $q=1/(e^\varepsilon+1)$ and a positive maximal common probability $p^*=2/(e^\varepsilon+1)$. Nevertheless, every public-private decomposition whose private branches remain $\varepsilon$-DP must have $p=0$.

Thus, the existence of a nontrivial $q$-target and a positive maximal common probability together do not guarantee a decomposition with positive public mass that preserves the original privacy guarantee. We establish this formally in the next subsection.

\subsection{Existence of nontrivial $q$-targets}
\label{app:nontrivial_qtarget}

\citet{CL23} show that every $(\varepsilon,\delta)$-DP mechanism admits a trivial $1$-target. However, the utility of target charging does not come merely from the existence of a target, but from the existence of a \emph{nontrivial} target together with a useful decomposition. Indeed, if the only available target is the trivial $1$-target, then the resulting accountant essentially reduces to standard $\tau$-fold composition. More generally, even if a target with $q\in(0,1)$ exists, the guarantee may still be weak when the witnessing decomposition is trivial, namely when $p=0$. In that case there is no public branch, so every draw is private, and the factor $\tau/q$ is effectively estimating the total number of private queries.

The NotPrior target illustrates this distinction. Although \citet{CL23} establish a universal positive target parameter under pure and approximate DP, this guarantee places no positive lower bound on the public-branch probability. The following proposition shows that this is not a limitation of a particular decomposition construction. Rather, it reflects the nature of sparse-vector-style techniques. Such methods are beneficial precisely when the mechanism exhibits additional favorable structure, for example when most outputs coincide with a default or prior outcome. In those regimes, target charging can yield meaningful privacy savings, with the $q$-target's help. Outside such regimes, the analysis naturally essentially falls back to classical $\tau$-fold composition.

\begin{proposition}\label{prop:impossibility_universal_qtarget}
There is no universal nontrivial $q$-target with positive public mass for $\varepsilon$-DP mechanisms. More precisely, for every $\varepsilon>0$, there exists an $\varepsilon$-DP mechanism such that any $q$-target decomposition must have $p=0$. In particular, for this mechanism there is no $q$-target with $q\in(0,1)$ and $p\in(0,1)$.
\end{proposition}
\begin{proof}
Fix an $\varepsilon >0$ and take the randomized response as follows:
\begin{align*}
    Q^0(0) = \frac{e^\varepsilon}{e^\varepsilon+1} \quad, Q^0(1) = \frac{1}{e^\varepsilon+1}\\
    Q^1(0) = \frac{1}{e^\varepsilon + 1} \quad, Q^1(1) = \frac{e^\varepsilon}{e^\varepsilon+1}.
\end{align*}
Suppose there exists a $q$-target $\top$ with some $p>0$ such that $Q^b=pC+(1-p)B^b$ for $b\in\{0,1\}$, $B^b(\top) \geq q$, and $B^0\approx_{\varepsilon}B^1$. Denote $G= pC$ and $g_b=G(b)$ for $b\in\{0,1\}$, so $g_0,g_1\geq 0$ and $g_0+g_1=p$. Note that $B^b(0)=\frac{Q^b(0)-g_0}{1-p}$ and $Q^0(0) = e^\varepsilon Q^1(0)$, so 
$B^0\approx_{\varepsilon}B^1$ implies that $Q^0(0)-g_0 \leq e^\varepsilon(Q^1(0)-g_0)$, and thus $-g_0 \leq -e^\varepsilon g_0$, which forces $g_0=0$. Similarly, using the same argument on event $\{1\}$ would force $g_1 = 0$ as well. Therefore, $p=g_0+g_1=0$, which yields a contradiction.
\end{proof}

The same perspective applies to generalized $q$-targets. One should not expect a nontrivial generalized $q$-target to follow solely from a privacy predicate. In particular, there need not exist a universal nontrivial generalized $q$-target that is shared by all mechanisms satisfying a given privacy notion. This is intuitively unavoidable: a worst-case privacy guarantee alone cannot force privacy savings uniformly across all mechanisms in the class. Rather, useful generalized $q$-targets arise when the mechanism family enjoys additional structural properties. In such cases, one can hope to identify an appropriate generalized target and leverage the target-charging framework to obtain improved privacy accounting.

Moving beyond pure-DP, a different limitation arises: the universal NotPrior guarantee established by \citet{CL23} under pure-DP does not necessarily extend to other privacy notions.
In particular, under fixed-order RDP, there is no universal positive NotPrior target parameter $q$ that depends only on the privacy parameters and applies uniformly to all mechanisms. This limitation persists even when the trivial decomposition with $p=0$ is allowed. The following proposition formalizes this impossibility result.

\begin{proposition}[No universal NotPrior target for fixed-order RDP]
\label{prop:notprior-RDP-limitation}
Fix $\alpha>1$, $\rho>0$, and $q_0>0$. There exists an $(\alpha,\rho)$-RDP mechanism with output space ${\bot,\top}$ for which $\top$ is not a generalized $q_0$-target. In fact, for a particular pair of neighboring datasets, every mixture decomposition whose private branches remain $(\alpha,\rho)$-RDP must have $p=0$, and the maximum achievable target probability can be made arbitrarily small.
\end{proposition}

\begin{proof}
Note that $\lim_{t\rightarrow 0^+} t+(1-t)^{1-\alpha} = 1 < e^{(\alpha-1)\rho}$, so there exists a sufficiently small $t\in(0,\min\{q_0,1\})$ such that $t + (1-t)^{1-\alpha} \le e^{(\alpha-1)\rho}$. We fix $Q^0(\top)=t$.

Also note that for  $Q^1(\top)=u$ with arbitrary $u \in (0,t)$, we have $\lim_{u\rightarrow 0^+} D_\alpha(Q^0\|Q^1) = \infty$, so there exists $u \in (0,t)$ such that $D_\alpha(Q^0\|Q^1)=\rho$, with $Q^1(\top)=u$. 
Moreover, by our construction, $e^{(\alpha-1)D_\alpha(Q^1\|Q^0)} =\frac{u^\alpha}{t^{\alpha-1}}+\frac{(1-u)^\alpha}{(1-t)^{\alpha-1}} \le t+(1-t)^{1-\alpha} \le e^{(\alpha-1)\rho}$, so $D_\alpha(Q^1\|Q^0)\le \rho$.
Therefore, the mechanism is indeed $(\alpha,\rho)$-RDP, i.e., $D_\alpha(Q^0\|Q^1)\le \rho$ and $D_\alpha(Q^1\|Q^0)\le \rho$.

Now suppose there exists a mixture decomposition with $p>0$, $Q^b=pC+(1-p)B^b$, whose  private branches are also $(\alpha,\rho)$-RDP, then by Proposition~\ref{prop:f_div_reduction}, we have
\begin{align*}
     e^{(\alpha-1)\rho}-1 \le (1-p)(e^{(\alpha-1)D_\alpha(B^0\|B^1)}-1) \le (1-p)(e^{(\alpha-1)\rho}-1).
\end{align*}
Since $\rho>0$, it follows that $e^{(\alpha-1)\rho}-1\ne 0$, and thus the above implies $1 \le 1-p$, which forces $p =0$. Therefore, $B^b=Q^b$, and thus, any generalized target parameter satisfies $q\le\min_b B^b(\top)=u<t<q_0$. Therefore, $\top$ is not a generalized $q_0$-target. Furthermore, since $t$ can be chosen arbitrarily small, the maximum achievable target probability can approach zero.
\end{proof}

\begin{remark}[Privacy representation of the mechanism/target can differ from the representation used for privacy accounting]
    Although a general fixed-order RDP mechanism has no universal NotPrior $q$, an existing \emph{pure-DP} $q$-target can be used in an RDP accountant. The same witnessing private branches $B^0,B^1$ that are pure $\varepsilon$-DP are also $(\alpha,\rho_\alpha)$-RDP for every $\alpha>1$, with the standard conversion, $ \rho_\alpha\le \frac{\alpha\varepsilon^2}{2}.$ Therefore the stochastic domination of private-call counts uses the original $q$, while downstream composition or an RDP filter accounts for those calls in RDP. No new RDP-native target needs to be proved for this construction. This is the connection used by the pure-DP-based ConditionalRelease workload in our evaluation.
\end{remark}

Together, the randomized-response example and Proposition~\ref{prop:notprior-RDP-limitation} illustrate two distinct limitations of deriving generalized $q$-targets from worst-case privacy guarantees. Under pure-DP, NotPrior admits a universal positive target parameter $q$, but this does not ensure a positive public-branch probability $p$; under fixed-order RDP, even a universal positive target parameter for NotPrior need not exist.

However, they do not rule out useful generalized targets for mechanism families with additional structure. We next illustrate this possibility using Gaussian ConditionalRelease. The key property is that thresholding creates strict privacy slack relative to the underlying Gaussian mechanism. This slack allows a positive amount of common probability mass to be extracted without exceeding the original RDP budget on the private branches.

\subsection{A nontrivial generalized $q$-target example under RDP: Gaussian ConditionalRelease}
\label{app:nontrivial_example}

We provide an illustrative example of Gaussian ConditionalRelease below. Consider a real-valued score function $s(D)$ with positive finite global sensitivity $\Delta$, and assume that $s_\ell=\inf_D s(D)>-\infty$. Fix a threshold $t\in\mathbb R$ and a noise scale $\sigma>0$, and define the mechanism
\begin{align*}
 \mathcal M(D)=
 \begin{cases}
   Y_D, & Y_D\ge t,\\
   \bot, & Y_D<t,
 \end{cases}
\end{align*}
where $Y_D=s(D)+Z$ and $Z\sim\mathcal N(0,\sigma^2).$ Let  $\rho=\alpha\Delta^2/(2\sigma^2)$, so $Y_D$ is $(\alpha,\rho)$-RDP for every $\alpha>1$, and thus, by post processing, $\mathcal M$ satisfies $(\alpha,\rho)$-RDP. We next show that $\top:=[t,\infty)$ is a generalized $q$-target with $q=\Phi(\frac{s_\ell-t}{\sigma})>0$, and additionally that every neighboring pair admits a privacy-preserving decomposition with positive public mass $p>0$.

To establish this claim, fix neighboring datasets $D^0\sim D^1$ and write $Q^b:=\text{Law}(\mathcal M(D^b))$ for $b\in\{0,1\}$. For any $0\le p<\min_b Q^b(\{\bot\})$, we define
\begin{align*}
 C=\delta_\bot,\qquad
 B_p^b=\frac{Q^b-p\delta_\bot}{1-p}.
\end{align*}
By construction, $Q^b=pC+(1-p)B_p^b$. Moreover, each private branch assigns probability at least $q$ to the target,
\begin{align*}
B_p^b(\top) &=\frac{Q^b(\top)}{1-p} \ge Q^b(\top)
=\Phi(\frac{s(D^b)-t}{\sigma})
\ge q.
\end{align*}

It remains to show that $p$ can be chosen strictly positive while preserving the RDP guarantee on the private branches.

At $p=0$, we have $B_0^b=Q^b$. When $s(D^0)\ne s(D^1)$,\footnote{When $s(D^0)=s(D^1)$, both divergences are zero and thus are strictly smaller than $\rho>0$.} the post-processing map that collapses the entire region $(-\infty,t)$ to $\bot$ strictly decreases the Renyi divergence in both directions, i.e., $D_\alpha(Q^0\|Q^1)< D_\alpha(Y_{D^0}\|Y_{D^1})$ and $D_\alpha(Q^1\|Q^0)< D_\alpha(Y_{D^1}\|Y_{D^0})$.\footnote{It is not hard to check that such post-processing is not a sufficient statistic.} Consequently, $D_\alpha(Q^0\|Q^1) < D_\alpha(Y_{D^0}\|Y_{D^1}) = \frac{\alpha(s(D^0)-s(D^1))^2}{2\sigma^2} \le\rho,$ and the same strict bound holds in the reverse direction.

Furthermore, for $p \in [0, \min_b Q^b(\{\bot\}))$, both $D_\alpha(B_p^0\|B_p^1)$ and $D_\alpha(B_p^1\|B_p^0)$ are continuous functions of $p$ at $p=0$. Hence, there exist $\epsilon,\delta \in (0, \max_b Q^b(\top))$ such that  $D_\alpha(B_p^0\|B_p^1) \le \rho$ for all $p\in[0, \epsilon)$ and that $D_\alpha(B_p^1\|B_p^0) \le \rho$ for all $p\in[0, \delta)$. Choosing any $p \in (0, \min\{\epsilon,\delta\})$ yields a strictly positive public-branch probability $p > 0$ while preserving $(\alpha, \rho)$-RDP on both private branches $(B_p^0, B_p^1)$. Therefore, $\top$ is a generalized $q$-target admitting a positive public-branch probability for every neighboring pair.

We emphasize that the value of $p$ may depend on the neighboring datasets. The construction only guarantees $p>0$ for every neighboring pair, but it does not establish a \emph{uniform positive} lower bound on $p$ across all pairs.

\subsection{Generalized $q$-targets recover $q$-targets for pure DP in \citet{CL23}}
\label{app:generalized_qtarget}
We finally compare our definition with the original $q$-target formulations of \citet{CL23}. The relationship is immediate for pure DP, but more delicate for approximate DP because the original formulation permits an additional $\delta$-weighted exceptional branch.
\begin{proposition}
    If $\top$ is a $q$-target for a $\varepsilon$-DP mechanism $\mathcal M$, then $\top$ is a generalized $q$-target for $\mathcal M$. 
    
    If $\top$ is a $q$-target for a $(\varepsilon,\delta)$-DP mechanism $\mathcal M$, then for any neighboring datasets and any decomposition with parameter $p$, there exists a decomposition with parameter $p'$, whose private branches remain $(\varepsilon,\delta)$-DP and have target hit probability at least $(1-\delta)(1-p)q$. The resulting target probability need not admit a uniform positive lower bound across all neighboring pairs.
\end{proposition}
\begin{proof}
Given a $\varepsilon$-DP mechanism $\mathcal M$, the claim follows directly from the definitions. Indeed, a $q$-target in the sense of \citet{CL23} admits a decomposition $Q^b=pC+(1-p)B^b$ in which the private branches remain $\varepsilon$-DP and satisfy $\min_b B^b(\top)\ge q$. These are precisely the requirements of a generalized $q$-target under pure DP.

Given a $(\varepsilon,\delta)$-DP mechanism $\mathcal M$, suppose $\top$ is a $q$-target for $\mathcal M$, then there exists $p,C,B^b, E^b$ for $b\in \{0,1\}$ such that $Q^b = (1-\delta) (pC + (1-p) B^b) + \delta E^b$, $\min\{\Pr[B^0 \in \top], \Pr[B^1 \in \top]\} \geq q$, and $B^0 \approx_{\varepsilon} B^1$. Let $E^b = s F + (1-s) G^b$ for $b\in\{0,1\}$ and some $s\in[0,1]$, which is always feasible. Then it follows that 
\begin{align*}
    Q^b &= (1-\delta) (pC + (1-p) B^b) + \delta E^b \\
    &= (1-\delta) (pC + (1-p) B^b) + \delta (s F + (1-s) G^b) \\
    &= \delta s F + (1-\delta s) \left( \frac{(1-\delta) (pC + (1-p) B^b)}{1-\delta s} + \frac{\delta(1-s) G^b}{1-\delta s} \right)
    &= p' F + (1-p') I^b,
\end{align*}
where $p'= \delta s$ and $I^b = \frac{(1-\delta) (pC + (1-p) B^b)}{1-\delta s} + \frac{\delta(1-s) G^b}{1-\delta s}$. Moreover, $B^0 \approx_{\varepsilon} B^1$ implies that 
\begin{align*}
    I^0=\frac{(1-\delta) (pC + (1-p) B^0)}{1-\delta s} + \frac{\delta(1-s) G^0}{1-\delta s} &\leq \frac{(1-\delta) pC }{1-\delta s} + e^\varepsilon \frac{(1-\delta)  (1-p) B^1}{1-\delta s}  + \frac{\delta (1-s)}{1-\delta s} \\
    &\leq e^\varepsilon \frac{(1-\delta) pC }{1-\delta s} + e^\varepsilon \frac{(1-\delta)  (1-p) B^1}{1-\delta s}  + \frac{\delta (1-s)}{1-\delta s} \\
    &\leq e^\varepsilon I^1 + \frac{\delta (1-s)}{1-\delta s} \leq e^\varepsilon I^1 + \delta.
\end{align*}
Therefore, $I^0\approx_{\varepsilon,\delta}I^1$. Moreover, we have 
\begin{align*}
    I^0(\top)&=\frac{(1-\delta) (pC(\top) + (1-p) B^0(\top))}{1-\delta s} + \frac{\delta(1-s) G^0(\top)}{1-\delta s} \\
    &\geq \frac{(1-\delta)(1-p)q}{1-\delta s} \geq (1-\delta)(1-p)q,
\end{align*}
and similarly for $I^1$.
\end{proof}

We emphasize that the relationship under approximate DP is more subtle than under pure DP. The original approximate-DP $q$-target definition allows a $\delta$-weighted exceptional branch, whereas our generalized definition requires a public-private decomposition of the entire output distribution, with the private branches preserving the original $(\varepsilon,\delta)$-DP guarantee.

Consequently, although an approximate-DP $q$-target in the original sense yields, for each neighboring pair, a generalized mixture decomposition with private-branch target probability at least $(1-\delta)(1-p)q$, this bound depends on the public-branch probability $p$ of the original decomposition, which may vary across neighboring pairs. Without a uniform upper bound on $p$ strictly below one, the resulting target probability bound may approach zero. Thus, unlike in the pure-DP case, the original approximate-DP $q$-target guarantee does not, by this conversion alone, establish a generalized $q'$-target with a uniform positive parameter $q'>0$.

\section{Missing Proofs for the Generalized Meta-Privacy Lemma (Section~\ref{sec:tct-generalization-results})}
\label{app:tct_proofs}

Our proof strategy isolates the core probabilistic statement, a stochastic domination bound on the number of private calls before stopping, from the privacy argument. In the mechanism non-adaptive case, the domination follows from a direct Poisson-binomial versus binomial comparison. In the mechanism adaptive case, the same conclusion follows from transcript-conditional lower bounds on the hit probabilities via a coupling argument.

\subsection{Stochastic Dominance of Private counts $N_\tau$}
We present the mechanism non-adaptive case first because the Poisson--binomial dominance argument is more transparent when the hit indicators are independent.

\subsubsection{Stochastic Dominance of Private counts $N_\tau$: Mechanism Non-Adaptive Case (Theorem~\ref{thm:adaptive_private_count})}
\label{app:nonadaptive_private_count_proof}

\begin{lemma}[Mechanism Non-adaptive TCT]\label{lemma:non_adaptive_meta_privacy}
In mechanism non-adaptive TCT, with generalized $q$-target $\top_i$, i.e. the sequence $(\mathcal M_i, \top_i)$ is fixed in advance, let $N_\tau$ denote the number of private branch calls made before the algorithm halts after reaching $\tau$ target hits. We have
\begin{equation}
    N_\tau \preceq \mathrm{NegBinom}(\tau, q),
\end{equation}
consequently, let $n := \lceil (1+\eta)\tau/q \rceil$, we have
\begin{align}
\delta_{\mathrm{tail}}:= \Pr\bigl[\mathrm{Binom}(n-1,q) \le \tau - 1\bigr]
\le 
\exp\Bigl({-\tfrac{1}{2}\cdot\tfrac{(\eta\tau - q + 1)^2}{(1+\eta)\tau - q}}\Bigr)
\le
\exp\Bigl({-\tfrac{\tau\eta^2}{2(1+\eta)}}\Bigr).
\end{align}
\end{lemma}
\begin{proof}
\textbf{Step 1: Setup.}
Fix arbitrary neighboring datasets $D^0$ and $D^1$. Let $Q^b_i = \text{Law}(\mathcal{M}_i(D^b))$ for all rounds $i$ and $b\in\{0,1\}$. By the generalized $q$-target decomposition, the output of each mechanism admits the mixture representation
\begin{align*}
    Q_i^b = p_i C_i + (1-p_i) B_i^b,
\end{align*}
where $C_i$ is a shared (data-independent) distribution, $B_i^0,B_i^1$ are the private branches, and $p_i \in [0,1]$. Let $Y_i \sim \mathrm{Ber}(p_i)$ be a latent indicator of the public branch, and let $R_i^b \sim Q_i^b$ denote the mechanism output. In other words, conditional on $Y_i = 1$, the output $R_i^b$ is drawn from $C_i$, and conditional on $Y_i = 0$, $R_i^b$ is drawn from $B_i^b$. We define $Z_i^b = \mathbf{1} \{R_i^b \in \top_i\}$ as the target hit indicator. By the generalized $q$-target definition,
\begin{align*}
    r_i^b := \Pr[R_i^b \in \top_i | Y_i = 0] = B_i^b(\top_i) \ge q
\end{align*}
The algorithm halts at the stopping time $T_\tau^b = \min\{t: \sum_{i\in[t]} Z_i^b = \tau \}$, at which point
\begin{align}\label{eq:param_tau_app}
    \tau = \sum_{i\in[T_\tau^b]} Z_i^b = \underbrace{\sum_{i\in[T_\tau^b]} Z_i^b Y_i}_{\text{public hits: } G_\tau^b} + \underbrace{\sum_{i\in[T_\tau^b]} Z_i^b (1-Y_i)}_{\text{private hits: } H_\tau^b}.
\end{align}
The privacy cost depends on the number of private-branch calls before halting is exactly
\begin{align*}
    N_\tau^b = \sum_{i \in [T_\tau^b]} (1-Y_i).
\end{align*}

\textbf{Step 2: Stochastic domination ($N_\tau^b \preceq \mathrm{NegBinom}(\tau, q)$).}
Fix an arbitrary integer $n \ge 1$. We want to upperbound $\Pr[N_\tau^b \geq n]$, the probability that the process requires at least $n$ private calls. Let $i_k$ denote the index of the $k$-th private draw, i.e., $i_k = \inf\{t \ge 1 | \sum_{j=1}^t (1-Y_j) = k\}$, and define the private and public hit counts up to the $(n-1)$-th private draw as,
\begin{align*}
    H_{(n-1)}^b = \sum_{i \in [i_{n-1}]} Z_i^b (1-Y_i), \quad G_{(n-1)}^b = \sum_{i \in [i_{n-1}]} Z_i^b Y_i.
\end{align*}
If the process has not halted by the $(n-1)$-th private draw, the total hit count is at most $\tau-1$:
\begin{align*}
    \{N_\tau^b \geq n\} \;\Rightarrow\; \{H_{(n-1)}^b + G_{(n-1)}^b \leq \tau-1 \} \;\Rightarrow\;  \{H_{(n-1)}^b \leq \tau-1 \},
\end{align*}
where the second implication uses $G_{(n-1)}^b \geq 0$. Hence $\Pr[N_\tau^b \geq n] \leq \Pr[H_{(n-1)}^b \leq \tau-1]$.

Let $J_{(n-1)} = \{j \in [i_{n-1}]: Y_j = 0\}$ be the index set of the first $n-1$ private draws. Then
\begin{align*}
    H_{(n-1)}^b = \sum_{i \in J_{(n-1)}} Z_i^b.
\end{align*}
In the non-adaptive setting, $\{Z_i^b: i \in J_{(n-1)}\}$ is a collection of $n-1$ mutually independent Bernoulli random variables with parameters $\{r_i^b : i \in J_{(n-1)}\}$, with $r_i^b \ge q$ for all $i \in J_{(n-1)}$. Therefore,
\begin{align*}
    H_{(n-1)}^b \sim \text{PoissonBinom}(n-1, \{r_i^b  : i \in J_{(n-1)}\}) \succeq \text{Binom}(n-1, q).
\end{align*}
Combining yields the chain
\begin{align*}
    \Pr[N_\tau^b \geq n] \leq \Pr[H_{(n-1)}^b \leq \tau-1] \leq \Pr[\text{Binom}(n-1, q) \leq \tau-1] = \Pr[\text{NegBinom}(\tau, q) \geq n],
\end{align*}
where the last equality is the standard binomial--negative-binomial duality. Since this holds for all $n$, we conclude $N_\tau^b \preceq \text{NegBinom}(\tau, q)$, and in particular $\E[N_\tau^b] \leq \tau / q$.

Setting $n = \lceil (1+\eta)\tau/q \rceil$ and applying the multiplicative Chernoff bound gives the tighter, $q$-dependent bound:
\begin{align*}
    \Pr\Bigl[N_\tau^b > (1+\eta) \frac{\tau}{q}\Bigr]
    &\leq \Pr\Bigl[\text{Binom}\bigl( n -1,\, q\bigr) \leq \tau-1\Bigr] \\
    &\leq \exp \Bigl(-\frac{1}{2} \frac{(\eta \tau - q + 1)^2}{(1+\eta) \tau - q }\Bigr).
\end{align*}
A matching but slightly looser bound, recovering that of \citet{CL23}, follows from $\Pr[\text{Binom}(n-1, q) \leq \tau-1] \leq \Pr[\text{Binom}(n, q) \leq \tau]$:
\begin{align*}
    \Pr\Bigl[N_\tau^b > (1+\eta) \frac{\tau}{q}\Bigr]
    &\leq \Pr\Bigl[\text{Binom}\bigl(\lceil (1+\eta)\tau/q \rceil, q\bigr) \leq \tau\Bigr]
    \leq \exp\Bigl(-\frac{\tau \eta^2}{2(1+\eta)}\Bigr),
\end{align*}
which is $q$-free.

\end{proof}

\begin{remark}
We highlight two points. First, the proof only shows a high probability upper bound on the number of compositions we need to pay, regardless of the privacy representation of the mechanism and the privacy accountant. Second, the tail bounds presented here are not the sharpest possible, and one may apply tighter binomial tail inequalities (e.g., using the KL-divergence form) for improved constants.
\end{remark}

\subsubsection{Stochastic Dominance of Private counts $N_\tau$: Mechanism Adaptive Case (Theorem~\ref{thm:adaptive_private_count})}
\label{app:adaptive_private_count_proof}

The mechanism non-adaptive proof (Lemma~\ref{lemma:non_adaptive_meta_privacy}) uses independence of the hit indicators on private rounds to establish the Poisson-binomial domination. When $(\mathcal M_i, \top_i)$ are chosen adaptively based on the observed transcript, these indicators may become dependent. However, independence is in fact not needed: the same domination holds as long as $q$ lower-bounds the \emph{conditional} hit probability on each private round, uniformly over all transcripts. This is precisely what the generalized $q$-target definition guarantees.

\begin{lemma}[Stochastic domination under adaptivity]\label{lemma:adaptive_domination}
In mechanism adaptive TCT, i.e. $(\mathcal M_i, \top_i)$ are chosen adaptively, let $H_{(n-1)}$ denote the number of private hits among the first $n-1$ private draws.

Then there exists a sequence of i.i.d. Bernoulli random variables $(W_m)_{m\ge1}$ with $W_m^b\sim\operatorname{Ber}(q)$ such that $\widetilde Z_m\ge W_m$ for all $m\ge1$ almost surely. Consequently, for every $n\ge1$, $H_{(n-1)} \succeq \operatorname{Binom}(n-1,q)$.

Furthermore, the number of private-branch calls $N_k$ made before reaching $k$ total target hits satisfies $N_k \leq \inf\{n\ge1:\sum_{m=1}^n W_m\ge k\}$ simultaneously for all $k\ge1$ almost surely. Consequently, for every $k\ge1$, $N_k\preceq\operatorname{NegBinom}(k,q).$
\end{lemma}

\begin{proof}
Fix $b\in\{0,1\}$. Let $i_m$ denote the (random) index of the $m$-th private draw (i.e., the $m$-th round with $Y_{i_m} = 0$), and define the hit indicator $\tilde{Z}_m^b = Z_{i_m}^b$. The number of private hits among the first $n-1$ private draws is
\begin{align*}
    H_{(n-1)}^b = \sum_{i \in [i_{n-1}]} Z_i^b (1-Y_i)  = \sum_{m=1}^{n-1}\tilde{Z}_m^b.
\end{align*}
Let $\mathcal F_m^b$ denote the information available immediately before the hit indicator of the $m$-th private draw is revealed, including the preceding transcript and the selection of that round as a private draw. Define $\widetilde r_m^b=\Pr[\widetilde Z_m^b=1\mid \mathcal F_m^b].$
By the generalized $q$-target property, $\widetilde r_m^b\ge q$ a.s., even under this adaptive setting. 

We now construct an independent Bernoulli sequence that is dominated by the private hit indicators. Specifically, we introduce auxiliary i.i.d. random variables $(U_m^b)_{m\ge1}$, with $U_m^b\sim\operatorname{Uniform}[0,1]$, independent of the original execution, and for each $m\ge1$, define $W_m^b=\widetilde Z_m^b \mathbf 1\{U_m^b\le\frac{q}{\widetilde r_m^b}\}.$
Since $\widetilde r_m^b\ge q>0$ a.s., this is well-defined and $W_m^b\le\widetilde Z_m^b$ almost surely.

We claim that these $(W_m^b)_{m\ge1}$ are in fact i.i.d. $\operatorname{Ber}(q)$. Let $\mathcal H_m^b:=\mathcal F_m^b\vee\sigma(U_1^b,\ldots,U_{m-1}^b)$, and we have
\begin{align*}
\Pr[W_m^b=1\mid\mathcal H_m^b] =\Pr[\widetilde Z_m^b=1\mid\mathcal H_m^b] \frac{q}{\widetilde r_m^b}
=\widetilde r_m^b\frac{q}{\widetilde r_m^b}
=q,
\end{align*}
since these auxiliary uniforms are independent of the original execution. Moreover, all previous variables $W_1^b,\ldots,W_{m-1}^b$ are measurable w.r.t. $\mathcal H_m^b$. Thus, each $W_m^b$ is $\operatorname{Ber}(q)$ and independent of the preceding variables, i.e., $(W_m^b)_{m\ge 1}$ are indeed i.i.d.

Moreover, since $W_m^b\le\widetilde Z_m^b$ for all $m\ge1$ almost surely, we have $H_{(n-1)}^b =\sum_{m=1}^{n-1}\widetilde Z_m^b \ge\sum_{m=1}^{n-1}W_m^b$ almost surely, simultaneously for every $n\ge1$. Given that $\sum_{m=1}^{n-1}W_m^b \sim\operatorname{Binom}(n-1,q),$ we have $H_{(n-1)}^b \succeq \mathrm{Binom}(n-1,q)$.

Finally, to bound the number of private calls before reaching the stopping threshold, we define $L_k^b=\inf\{n\ge1:\sum_{m=1}^n\widetilde Z_m^b\ge k\}$ as the private draws needed to obtain $k$ private hits and $\widetilde N_k^b = \inf\{n\ge1:\sum_{m=1}^n W_m^b\ge k\}$ as the draws needed to obtain $k$ successes in the coupled Bernoulli sequence.

Since every private hit also counts toward the overall stopping threshold, the number of private calls $N_k^b$ needed to reach $k$ total hits satisfies $N_k^b\le L_k^b$. Moreover, since $\widetilde Z_m^b\ge W_m^b$ for every $m \ge 1$, we have $L_k^b\le\widetilde N_k^b$. Therefore, $N_k^b\le L_k^b\le\widetilde N_k^b$ simultaneously for all $k\ge1$ almost surely.

Note that $(W_m^b)_{m\ge1}$ are i.i.d. $\operatorname{Ber}(q)$, so the number of draws needed to obtain $k$ successes follows a negative-binomial distribution, i.e., $\widetilde N_k^b\sim\operatorname{NegBinom}(k,q)$, and thus, $N_k^b\preceq \operatorname{NegBinom}(k,q).$
\end{proof}

\subsection{Tightness of Stochastic Dominance in Theorem~\ref{thm:adaptive_private_count}}\label{app:tightness_proof}

\begin{proposition}[Tightness]
There exist neighboring datasets $D^0 \sim D^1$ and a sequence of mechanisms with generalized $q$-targets, $(\mathcal M_i,\top_i)$, such that $N_\tau^b \sim \mathrm{NegBinom}(\tau, q)$ for $b \in \{0,1\}$. Hence, the tail bound cannot be uniformly improved.
\end{proposition}
\begin{proof}
We construct a sequence $(\mathcal M_i, \top_i)$ such that, for all datasets $D$: 1. $p_i = 0$ (every call is private), and 2. $Q_i^b(\top_i) = B_i^b(\top_i) =q$. This is always feasible. Since $p_i = 0$, no output falls on a public branch, i.e., $Y_i=0$ a.s., so every round is a private call. Thus, $Z_i^b = \mathbf{1}\{R_i^b\in \top_i\}$ are i.i.d. $\mathrm{Ber}(q)$ random variables. Therefore, the private call count up to halting is given by
\begin{align*}
    N_\tau^b = \sum_{i \in [T_\tau^b]} (1 - Y_i) = T_\tau^b = \min\bigl\{t: \sum_{i\in[t]} \mathrm{Ber}(q) = \tau \bigr\} \sim \mathrm{NegBinom}(\tau,q).
\end{align*}
\end{proof}

\subsection{Dilation of Trade-off Functions}\label{app:dilation}
To apply a composition accountant without conditioning the execution on making at most $n$ private calls (which introduces post-selection bias across adaptive rounds), we introduce a proof-only interaction where the cutoff is enforced, then apply composition to its unconditional law, and transfer the resulting guarantee to the original interaction using the tail bound on the number of private calls.

Let $V^b \in \mathcal{T}$ denote the \emph{actual released} transcript of TCT on dataset $D^b$ for $b \in \{0,1\}$, and let $N_\tau^b$ denote the total number of private branch calls incurred under the latent public-private decomposition. The event $\mathcal{G}_n^b := \{N_\tau^b \le n\}$ is defined on the underlying probability space carrying the latent branch indicators, and satisfies $\Pr_b[(\mathcal{G}_n^b)^c] \le \delta_{\mathrm{tail}}$ by Theorem~\ref{thm:adaptive_private_count}.

We first construct a \emph{proof-only augmented} interaction, denoted by $\widetilde V^{b,n}$, using the sampling interpretation of the mixture decomposition, where we record the branch indicators together with the sampled outputs. Specifically, in each round, the interaction first samples the branch indicator $Y_i \sim \mathrm{Ber}(p_i)$, and if $Y_i=1$, we sample $X_i^{\mathrm{pub}}\sim C_i$ from the public branch and set
$W_i=(1,X_i^{\mathrm{pub}})$; otherwise we just set $W_i^b=w_\bot:=(0,\bot_W)$, where $\bot_W$ is a fixed dummy symbol.
The output microstep then sets $R_i^b=X_i^{b,\mathrm{pub}}$ on the public branch, pr samples $R_i^b\sim B_i^{b,v}$ on the private branch. Overall, the resulting augmented transcript is denoted by $\widetilde V^b$. We emphasize that, via the following deterministic post-processing, which drops the $W$-coordinates, i.e., removes only the branch-information coordinates
\begin{align*}
    \operatorname{dropW}\bigl((w_i,r_i)_i\bigr):=(r_i)_i,
\end{align*}
recovers the actual released transcript. Namely, $V^b=\operatorname{dropW}(\widetilde V^b)$.

Now define the proof-only \emph{stopped augmented} interaction $\widetilde V^{b,\star}$, with dependence on the fixed cutoff $n$ (which is suppressed.) 
This stopped augmented interaction follows the same procedure until a private branch is selected after $n$ private outputs have already been sampled.
At that point, it outputs $(w_\bot,\bot_{\mathrm{clip}})$ and stops without sampling any other private output. Otherwise, it follows the actual TCT stopping rule.

At a common augmented prefix, the branch-information microstep (sampling the branch indicator) has the same conditional law under both neighboring datasets. Conditional on $W_i=(1,x)$, the output microstep returns $x$ (sampled from the common public branch) deterministically in both worlds; conditional on $W_i=w_\bot$, it either samples from private branch $B_i^{b}$ or, if the cutoff has been reached, returns $\bot_{\mathrm{clip}}$ and stops. 
The clipping decision is the same function of the augmented prefix and the current branch indicator in both worlds, so clipping introduces no additional privacy cost.
Since the stopped interaction generates at most $n$ private outputs on every execution, the adaptive composition accountant applies to its unconditional laws, i.e., $T(\operatorname{Law}(\widetilde V^{0,\star}), \operatorname{Law}(\widetilde V^{1,\star}))\ge f_n$, where $f_n$ is a valid tradeoff-function lower bound for every adaptive composition of at most $n$ private-branch calls using the privacy guarantees inherited from the base mechanisms.

Finally, to transfer the stopped augmented transcript back to the original transcript space, we need to drop the $W$-coordinates (branch information) as well as the clipping symbol (introduced for stopping) $\bot_{\mathrm{clip}}$, so we introduce another deterministic post-processing $\operatorname{drop}\bot_{\mathrm{clip}}$,
\begin{align*}
    \operatorname{drop}\bot_{\mathrm{clip}}(v):=
    \begin{cases}
    \bot_{\mathrm{clip}},
      & \text{if the projected transcript $v$ contains the clipping symbol $\bot_{\mathrm{clip}}$},\\
    v, & \text{otherwise}.
    \end{cases},
\end{align*}
which yields our clipped witness transcript in Definition~\ref{def:stopped_witness}.
Hence, for each $b$, we can couple the original and stopped augmented interactions
using the same draws until clipping, and given that clipping occurs exactly when the original execution would generate more than $n$ private outputs, we have
\begin{align*}
    V^{b,\star} = \operatorname{drop}\bot_{\mathrm{clip}}(\operatorname{dropW}((\widetilde V^{b,\star})) = 
    \begin{cases}
    V^b, & \text{on }\mathcal G_n^b,\\
    \bot_{\mathrm{clip}}, & \text{on }(\mathcal G_n^b)^c,
    \end{cases} \quad\text{almost surely}.
\end{align*}
Therefore, given that $T(\operatorname{Law}(\widetilde V^{0,\star}), \operatorname{Law}(\widetilde V^{1,\star}))\ge f_n$, by DPI, we have $T(\operatorname{Law}( V^{0,\star}), \operatorname{Law}( V^{1,\star}))\ge f_n$ as well. Moreover, the witness law is dominated by the original law on ordinary transcripts, and the discarded mass is collected at the clipping
symbol, we have $Q^{b,\star}(A)=\Pr_b[V^b\in A,\mathcal G_n^b]\le Q^b(A)$ for every measurable $A\subseteq\mathcal T$ and $Q^{b,\star}(\{\bot_{\mathrm{clip}}\})=\Pr_b[(\mathcal G_n^b)^c]\le\delta_{\mathrm{tail}}.$

\begin{definition}[Clipped witness transcript]\label{def:stopped_witness}
Let $V^b \in \mathcal{T}$ denote the actual execution transcript on dataset $D^b$ and let $\mathcal{G}_n^b := \{N_\tau^b \le n\}$ be the good event that TCT reaches $\tau$ target hits using at most $n$ private branch calls, with $\Pr[(\mathcal{G}_n^b)^c] \le \delta_{\mathrm{tail}}$ for $b \in \{0,1\}$. Fixing a placeholder $\bot_{\mathrm{clip}} \notin \mathcal{T}$, the clipped witness transcript $V^{b,*} \in \mathcal{T} \cup \{\bot_{\mathrm{clip}}\}$ is defined by
\begin{align*}
V^{b,*} := 
\begin{cases}
V^b, & \text{on } \mathcal{G}_n^b, \\
\bot_{\mathrm{clip}}, & \text{on } (\mathcal{G}_n^b)^c.
\end{cases}
\end{align*}
\end{definition}

Operationally, $V^{b,*}$ corresponds to running the TCT interaction online and halting immediately with output $\bot_{\mathrm{clip}}$ if an $(n+1)$-th private branch call is requested. Since truncation occurs strictly at the online execution boundary, $V^{b,*}$ executes at most $n$ private branch calls on every trajectory. Consequently, any valid accountant for $n$-fold adaptive composition applies to $V^{b,*}$ \emph{unconditionally}, yielding $T(\mathrm{Law}(V^{0,*}), \mathrm{Law}(V^{1,*})) \ge f_n$. Moreover, on $\mathcal G_n^b$, $V^{b,*}$ never triggers truncation and coincides with $V^b$, and by Theorem~\ref{thm:adaptive_private_count}, $\Pr[(G_n^b)^c] = \Pr[N_\tau^b > n] \le \delta_{\mathrm{tail}}$ for $b \in \{0,1\}$.

We next show how to transfer this privacy guarantee for $V^{b,*}$ back to the actual released transcript $V^b$ using the clipping operator $\mathcal{S}_\delta(f)$.
For a tradeoff function $f$ and failure slack $\delta \in [0,1]$, we define the operator as
\begin{align*}
    \mathcal{S}_\delta(f)(\alpha) := \max\left\{ 
    f(\alpha) - \delta, 
    f\bigl(\min\{\alpha + \delta, 1\}\bigr) \right\}, 
    \qquad \alpha \in [0,1].
\end{align*}
Indeed, the function $\mathcal S_\delta(f)$ is itself a valid tradeoff function, whenever $f$ is a valid tradeoff function.

\begin{lemma}[Privacy Transfer under Truncation]\label{lem:privacy_transfer_truncation}
Let $Q^b=\mathrm{Law}(V^b)$ for $b\in\{0,1\}$ be the law of the full transcript on $\mathcal{T}$, and let $Q^{b,\star}=\mathrm{Law}(V^{b,*})$  the law of the stopped witness transcript on $\mathcal{T} \cup \{\bot_{\mathrm{clip}}\}$. 
Suppose $ Q^{b,\star}(\bot_{\mathrm{clip}})\le\delta$ and $Q^{b,\star}(A)\le Q^b(A),$ for every measurable $A\subseteq\mathcal T$. If $T(Q^{0,\star}, Q^{1,\star})\ge f$, where $f$ is a tradeoff function, then $T(Q^0,Q^1)\ge\mathcal S_\delta(f).$
\end{lemma}
\begin{proof}
Fix $\alpha \in [0,1]$ and consider an arbitrary $\phi: \mathcal{T} \to [0,1]$ on the actual transcript space with Type I error $\mathbb{E}_{Q^0}[\phi] \le \alpha$. Let $\beta = \mathbb{E}_{Q^1}[1-\phi]$ denote its Type II error. We extend $\phi$ to the truncated transcript space $\mathcal{T} \cup \{\bot_{\mathrm{clip}}\}$ under two boundary choices: 1. $\phi_0^*(\bot_{\mathrm{clip}}) = 0$ and 2. $\phi_1^*(\bot_{\mathrm{clip}}) = 1$.

Under $\phi_0^*(\bot_{\mathrm{clip}}) = 0$, the Type I and Type II errors under $\widetilde{Q}^b$ are given by
\begin{align*}
    \alpha_0 &= \mathbb{E}_{Q^{0,\star}}[\phi_0^*] = \int_{\mathcal{T}} \phi d Q^{0,\star} \le \int_{\mathcal{T}} \phi d Q^0 = \mathbb{E}_{Q^0}[\phi] \le \alpha, \\
    \beta_0 &= \mathbb{E}_{Q^{1,\star}}[1-\phi_0^*] = \int_{\mathcal{T}} (1-\phi) d Q^{1,\star} + Q^{1,\star}(\bot_{\mathrm{clip}}) \le \beta + \delta.
\end{align*}
Since $T(Q^{0,\star}, Q^{1,\star}) \ge f$ and $f$ is non-increasing, we have $\beta + \delta \ge \beta_0 \ge f(\alpha_0) \ge f(\alpha)$, and thus $\beta \ge f(\alpha) - \delta.$

Under $\phi_1^*(\bot_{\mathrm{clip}}) = 1$, the Type I and Type II errors under $\widetilde{Q}^b$ are given by
\begin{align*}
    \alpha_1 &= \mathbb{E}_{Q^{0,\star}}[\phi_1^*] = \int_{\mathcal T} \phi  d Q^{0,\star} + Q^{0,\star}(\bot_{\mathrm{clip}}) \le \alpha + \delta \\
    \beta_1 &= \mathbb{E}_{Q^{1,\star}}[1-\phi_1^*] = \int_{\mathcal T} (1-\phi)  d Q^{1,\star} \le \beta.
\end{align*}
Again since $T(Q^{0,\star}, Q^{1,\star}) \ge f$ and $f$ is non-increasing, we have $\beta \ge \beta_1 \ge f(\alpha_1) \ge f(\min\{\alpha + \delta, 1\})$.

Combining the two lower bounds and taking the inf over all tests with Type I error at most $\alpha$ yields $T(Q^0, Q^1)(\alpha) \ge \max\{ f(\alpha) - \delta,  f(\min\{\alpha + \delta, 1\}) \} = \mathcal{S}_\delta(f)(\alpha).$
\end{proof}

We now combine the private-call tail bound with Lemma~\ref{lem:privacy_transfer_truncation}. The two ingredients play separate roles: the composition accountant controls the full clipped interaction, while the tail bound controls the probability that its truncated output differs from the original transcript.

\begin{theorem}[Generalized Meta Privacy Theorem of Adaptive TCT]\label{thm:generalized_meta_privacy}
In adaptive TCT with generalized $q$-targets $\{\top_i\}$, let $n := \lceil (1+\eta)\tau/q \rceil$, and let $\delta_{\mathrm{tail}}$ be the upper bound on $\Pr[N_\tau > n]$ given by Theorem~\ref{thm:adaptive_private_count}. Let $f_n$ be any valid lower bound on the tradeoff function for $n$-fold adaptive composition of the base mechanisms. Then adaptive TCT satisfies $\mathcal{S}_{\delta_{\mathrm{tail}}}(f_n)$-DP, i.e., $T(Q^0, Q^1) \ge \mathcal{S}_{\delta_{\mathrm{tail}}}(f_n)$, where $Q^b=\mathrm{Law}(V^b)$ for $b\in\{0,1\}$ is the law of the full transcript $V^b$.
\end{theorem}

\begin{proof}
Let $V^{b,*}$ be the clipped witness transcript from Definition~\ref{def:stopped_witness}, and let $Q^b = \mathrm{Law}(V^b)$ be the law of the actual transcipt, $\widetilde{Q}^{b,\star} = \mathrm{Law}(\widetilde V^{b,*})$ be the law of the stopped augmented transcript, and $Q^{b,\star} = \mathrm{Law}(V^{b,*})$ be the law of the clipped witness transcript, for $b \in \{0,1\}$. 

By construction, the stopped augmented interaction $\widetilde V^{b,\star}$ executes at most $n$ private branch calls on all trajectories because of the truncation, any valid composition accountant for $n$ private calls applies unconditionally, which yields $T(\widetilde Q^{0,\star}, \widetilde Q^{1,\star}) \ge f_n$, where $f_n$ denotes a valid lower bound on the tradeoff function for $n$-fold adaptive composition of the base mechanisms. Since the clipped witness $V^{b,\star}$ is a deterministic post-processing of the stopped augmented transcript $\widetilde V^{b,\star}$, DPI yields
$T(Q^{0,\star},Q^{1,\star})\ge f_n.$

For each $b\in{0,1}$, we couple $V^b$ and $V^{b,*}$ using the same randomness until the clipping. Let $\mathcal G_n^b=\{N_\tau^b\le n\}$ denote the event that the original interaction uses at most $n$ private calls. By construction, the two transcripts agree on $\mathcal G_n^b$, while the clipped interaction outputs $\bot_{\mathrm{clip}}$ on $(\mathcal G_n^b)^c$ only. Thus, for every measurable $A\subseteq\mathcal T$, $Q^{b,\star}(A) =\Pr_b[V^b\in A,\mathcal G_n^b] \le Q^b(A).$

By Theorem~\ref{thm:adaptive_private_count}, the probability of clipping is bounded by $Q^{b,\star}b(\bot_{\mathrm{clip}}) =\Pr_b[N_\tau^b>n] \le\delta_{\mathrm{tail}}.$ Thus, by Lemma~\ref{lem:privacy_transfer_truncation}, we have 
\begin{align*}
T(Q^0,Q^1) \ge\mathcal S_{\delta_{\mathrm{tail}}}(f_n).
\end{align*}
\end{proof}

In the homogeneous $f$-DP setting, if every witnessing private-branch pair has tradeoff function at least $f$, one may take $f_n=f^{\otimes n}.$ More generally, any valid composition accountant for the private branches may be used.
In particular, if the $n$-fold composition accountant yields an $(\epsilon, \delta_{\mathrm{comp}})$-DP guarantee, e.g., via advanced composition, with tradeoff function $f_n = f_{\epsilon, \delta_{\mathrm{comp}}}$, then the final privacy guarantee of Adaptive TCT is $\mathcal{S}_{\delta_{\mathrm{tail}}}(f_{\epsilon, \delta_{\mathrm{comp}}}) = f_{\epsilon, \delta_{\mathrm{comp}} + \delta_{\mathrm{tail}}}$, or simply, $(\epsilon, \min\{\delta_{\mathrm{comp}} + \delta_{\mathrm{tail}}, 1\})$-DP. This recovers the $(\epsilon, \delta)$-DP failure event analysis of \citet[Lemma~A.6]{CL23} as a scalar special case.

\begin{remark}\label{rem:conditioning_failure}
One might attempt to derive the privacy guarantee by conditioning on the good event $\mathcal G_n^b:=\{N_\tau^b\le n\}$, under which the original interaction makes at most $n$ private calls, and then applying $n$-fold composition, e.g., invoking \citet[Lemma~A.6]{CL23} in their argument of Theorem~B. However, such an argument requires the conditional transcript distributions to satisfy the composed privacy guarantee, which does not follow merely from bounding the number of private calls.

To see why, let $Q^b=\operatorname{Law}(V^b)$ and $P^b=\operatorname{Law}(V^b\mid\mathcal G_n^b)$ for $b\in\{0,1\}$. Applying a privacy-with-failure lemma in this way would require $T(P^0,P^1)\ge f_n$. For simplicity, suppose each base mechanism is $\varepsilon$-DP and we use basic composition, which gives $\varepsilon_n=n\varepsilon$ after $n$ calls. Then the conditional distributions would need to satisfy
\begin{align*}
\frac{\Pr_0[V^0\in A,\mathcal G_n^0]}{\Pr_0[\mathcal G_n^0]}
\le e^{\varepsilon_n}
\frac{\Pr_1[V^1\in A,\mathcal G_n^1]}{\Pr_1[\mathcal G_n^1]},
\end{align*}
for every measurable $A\subseteq\mathcal T$, However, even if the unnormalized probabilities satisfy $\Pr_0[V^0\in A,\mathcal G_n^0] \le e^{\varepsilon_n}\Pr_1[V^1\in A,\mathcal G_n^1],$ the desired conditional inequality need not hold, since the probabilities of the good event, $\Pr_0[\mathcal G_n^0]$ and $\Pr_1[\mathcal G_n^1]$, may differ across neighboring datasets.

We illustrate this with a concrete example. Consider a pure $\varepsilon=\log 2$-DP mechanism with output space $\Omega=\{a,b,c\}$ and neighboring output distributions:
\begin{align*}
\begin{array}{c|ccc}
&a&b&c\\ \hline
Q^0&0.60&0.38&0.02\\
Q^1&0.30&0.69&0.01
\end{array}
\end{align*}
Let $\top=\{b,c\}$, which is a valid (generalized) $q$-target with $q=0.4$ under the trivial decomposition with $p=0$. Consider TCT that independently repeats this mechanism until the first target hit, i.e., $\tau=1$, and let $n=3$. The probability of reaching the target within three calls is
\begin{align*}
\Pr_0[\mathcal G_3^0]&=1-0.6^3=0.784,\\
\Pr_1[\mathcal G_3^1]&=1-0.3^3=0.973.
\end{align*}
Now consider the transcript $v=(a,a,c)$, which belongs to the good event under both datasets. Its conditional likelihood ratio is
\begin{align*}
\frac{\Pr_0[V^0=v\mid\mathcal G_3^0]} {\Pr_1[V^1=v\mid\mathcal G_3^1]}
= \frac{0.6^2\cdot0.02}{0.3^2\cdot0.01} \cdot\frac{0.973}{0.784} 
\approx9.93 >8=e^{3\varepsilon}.
\end{align*}
Thus, even though the interaction makes at most three $\varepsilon$-DP calls on the good event, the conditional transcript distributions do not satisfy $3\varepsilon$-DP.

Our clipped-witness construction avoids this issue by enforcing the cutoff during execution, rather than conditioning on it afterward. Specifically, the stopped augmented interaction $\widetilde V^{b,\star}$ stops before making its $(n+1)$-th private call, so $n$-fold adaptive composition applies unconditionally. Since the clipped witness $V^{b,\star}$ is a deterministic post-processing of this interaction, we have $T(Q^{0,\star},Q^{1,\star})\ge T(\widetilde Q^{0,\star},\widetilde Q^{1,\star}) \ge f_n.$
Moreover, by our construction, the witness laws $Q^{b,\star}$ are dominated by $Q^b$ on $\mathcal T$ and assign at most $\delta_{\mathrm{tail}}$ mass to $\bot_{\mathrm{clip}}$, as shown in Theorem~\ref{thm:generalized_meta_privacy}. 
Lemma~\ref{lem:privacy_transfer_truncation} allows us to transfer the unconditional composition guarantee $T(Q^{0,\star},Q^{1,\star})\ge f_n$ to the original interaction, yielding the desired $T(Q^0,Q^1) \ge\mathcal S_{\delta_{\mathrm{tail}}}(f_n).$
\end{remark}

\section{Optimizing the Slack Parameter \texorpdfstring{$\eta$}{eta}}
\label{app:eta_optimization}

As discussed in Section~\ref{subsec:tradeoff_eta}, the slack parameter $\eta$ controls a tradeoff between the number of private calls $n$ and the probability of exceeding that number, $\delta_{\text{tail}}(n) = \Pr[N_\tau > n]$. Specifically, by Theorem~\ref{thm:adaptive_private_count}, for a cutoff $n=\lceil(1+\eta)\tau/q\rceil$, the probability of requiring more than $n$ private calls is $\delta_{\mathrm{tail}}(n) = \Pr[\operatorname{Binom}(n-1,q)\le \tau-1].$
A smaller cutoff gives a tighter composition bound but a larger tail probability, while a larger cutoff reduces the tail probability at the cost of accounting for more private calls. Choosing $\eta$ is therefore equivalent to choosing an integer cutoff $n\ge n_0$, where $n_0=\lceil\tau/q\rceil$.

For each cutoff $n$, Theorem~\ref{thm:meta_privacy} gives a valid tradeoff-function lower bound $\mathcal S_{\delta_n}(f_n)$, where $\delta_n$ is an upper bound on $\Pr[N_\tau>n]$, e.g., the exact tail probability $\delta_{\mathrm{tail}}(n) = \Pr[\operatorname{Binom}(n-1,q)\le \tau-1]$. Since different cutoffs may be preferable at different values of $\alpha$, we consider the pointwise envelope,
\begin{align*}
f^\star_{\mathrm{TCT}}(\alpha) = \sup_{n\ge n_0}\mathcal S_{\delta_n}(f_n)(\alpha).
\end{align*}
Indeed, $f^\star_{\mathrm{TCT}}$ is a valid tradeoff function whenever each $f_n$ is, since $\mathcal S_{\delta_n}(f_n)$ preserves validity and the pointwise supremum of valid tradeoff functions remains valid.
The following proposition shows that this envelope can be approximated by searching over finitely many cutoffs, with a simple bound on the error from stopping the search early.

\begin{proposition}[Direct envelope optimization]
\label{prop:direct_envelope_optimization_appendix}
Let $n_0=\lceil\tau/q\rceil$. For each integer $n\ge n_0$, let $\delta_n\in[0,1]$ be a valid upper bound on $\Pr[N_\tau>n]$, and let $f_n$ be a valid tradeoff-function lower bound for adaptive composition of at most $n$ private calls. Assume that $f_n$ is nonincreasing in $n$, meaning that $f_{n+1}\le f_n$ pointwise. Define the full envelope and the partial envelope up to cutoff $N\ge n_0$ as
\begin{align*}
f_{\mathrm{TCT}}^\star = \sup_{n\ge n_0}\mathcal S_{\delta_n}(f_n) \text{ and }
f_{\mathrm{TCT}}^{\le N}= \max_{n_0\le n\le N}\mathcal S_{\delta_n}(f_n).
\end{align*}
Then the following statements hold:
\begin{enumerate}
\item Validity: $f_{\mathrm{TCT}}^{\le N}$ and $f_{\mathrm{TCT}}^\star$ are valid lower bounds on the tradeoff function of adaptive TCT.
\item Uniform bound: for every $N\ge n_0$, $f_{\mathrm{TCT}}^{\le N} \le f_{\mathrm{TCT}}^\star \le \max\{f_{\mathrm{TCT}}^{\le N},f_N\}$, where the maximum is taken pointwise.
\item Exact stopping rule: if $f_{\mathrm{TCT}}^{\le N}\ge f_N$ pointwise, then $f_{\mathrm{TCT}}^{\le N}=f_{\mathrm{TCT}}^\star.$
\item Approximation error bound: for all $\alpha\in[0,1]$, $0\le f_{\mathrm{TCT}}^\star(\alpha) -f_{\mathrm{TCT}}^{\le N}(\alpha) \le (f_N(\alpha)-f^{(\le N)}_{\mathrm{TCT}}(\alpha))_+ \le \delta_N.$
\end{enumerate}
\end{proposition}

\begin{proof}
We observe that 
\begin{align*}
\mathcal S_{\delta_n}(f_n)(\alpha)
= \max\{f_n(\alpha)-\delta_n, f_n(\min\{\alpha+\delta_n,1\}) \}
\le f_n(\alpha),
\end{align*}
since each tradeoff function $f_n$ is nonincreasing in $\alpha$, and also, $\mathcal S_{\delta_n}(f_n)(\alpha)\ge f_n(\alpha)-\delta_n$. Thus, it follows that $f_n-\delta_n \le \mathcal S_{\delta_n}(f_n) \le f_n,$ which is the property of $ \mathcal S_{\delta_n}(f_n)$ used in the later proof.

\textbf{1. Validity:}
By Theorem~\ref{thm:meta_privacy}, each $\mathcal S_{\delta_n}(f_n)$ is a valid lower bound on the tradeoff function of adaptive TCT. Taking the pointwise maximum or supremum of these lower bounds preserves validity. Hence both the partial and full envelopes are valid.

\textbf{2. Uniform bound:}
By definition, $f_{\mathrm{TCT}}^\star \geq f_{\mathrm{TCT}}^{\le N}$ pointwise, and we observe that, for every $n>N$,
\begin{align*}
\mathcal S_{\delta_n}(f_n) \le f_n \le f_N,
\end{align*}
where the first inequality follows from the property above and the second from the monotonicity of $f_n$ in $n$. Therefore, it follows that
\begin{align*}
f_{\mathrm{TCT}}^\star
&= \max\left\{ f_{\mathrm{TCT}}^{\le N}, \sup_{n>N}\mathcal S_{\delta_n}(f_n) \right\}\\
&\le \max\left\{ f_{\mathrm{TCT}}^{\le N},f_N \right\}.
\end{align*}
Together with $f_{\mathrm{TCT}}^{\le N}\le f_{\mathrm{TCT}}^\star$, this proves the claim.

\textbf{3. Exact stopping rule:}
If $f_{\mathrm{TCT}}^{\le N}\ge f_N$ pointwise, part 2 yields $_{\mathrm{TCT}}^\star \le f_{\mathrm{TCT}}^{\le N}$. Since $f_{\mathrm{TCT}}^\star \geq f_{\mathrm{TCT}}^{\le N}$ by definition, it follows that $f_{\mathrm{TCT}}^\star = f_{\mathrm{TCT}}^{\le N}$. 

\textbf{4. Approximation error bound:}
Part 2 implies that for every $\alpha\in[0,1]$,
\begin{align*}
0\le f_{\mathrm{TCT}}^\star(\alpha)-f_{\mathrm{TCT}}^{\le N}(\alpha)\le \left(f_N(\alpha)-f_{\mathrm{TCT}}^{\le N}(\alpha)\right)_+,
\end{align*}
where $(x)_+=\max\{x,0\}$. By definition of $f_{\mathrm{TCT}}^{\le N}$ and the property above, we have 
\begin{align*}
f_{\mathrm{TCT}}^{\le N} \ge \mathcal S_{\delta_N}(f_N) \ge f_N-\delta_N.
\end{align*}
Therefore, it follows that $0\le f_{\mathrm{TCT}}^\star(\alpha) -f_{\mathrm{TCT}}^{\le N}(\alpha) \le (f_N(\alpha)-f^{(\le N)}_{\mathrm{TCT}}(\alpha))_+ \le \delta_N$ for all $\alpha\in[0,1].$
\end{proof}

Indeed, Proposition~\ref{prop:direct_envelope_optimization_appendix} leads to a simple search algorithm for optimizing the cutoff $n$, (or equivalently, the slack parameter $\eta$). As formalized in Algorithm~\ref{alg:direct_envelope_search}, we start from $N=n_0$ and incrementally increase the cutoff, maintaining the best pointwise bound $g$ among all cutoffs considered so far. At each step, we check whether any further improvement can exceed a prescribed tolerance $\xi$, and halts when the condition fails.

\begin{algorithm}[t]
\caption{Direct envelope search for optimizing $\eta$}
\label{alg:direct_envelope_search}
\begin{algorithmic}[1]
\Require Hit budget $\tau$, target parameter $q$, tail bounds $\{\delta_n\}$, accountant outputs $\{f_n\}$, and tolerance $\xi\ge 0$.
\Ensure Upon termination, a valid lower bound $g$ with pointwise approximation error at most $\xi$.
\State $n_0\gets\lceil\tau/q\rceil$
\State $N\gets n_0$
\State $g\gets\mathcal S_{\delta_{n_0}}(f_{n_0})$
\While{true}
    \If{$f_N(\alpha)\le g(\alpha)+\xi$ for all $\alpha\in[0,1]$}
        \State \Return $g$
    \EndIf
    \State $N\gets N+1$
    \State $g\gets\max\{g,\mathcal S_{\delta_N}(f_N)\}$
\EndWhile
\end{algorithmic}
\end{algorithm}

An important feature of this procedure is that every intermediate envelope is already a valid privacy guarantee as shown in Proposition~\ref{prop:direct_envelope_optimization_appendix}. Thus, the search can be stopped at any point, even before the desired accuracy is reached.

The stopping rule follows directly from Proposition~\ref{prop:direct_envelope_optimization_appendix}. At any cutoff $N$, the current curve is $g=f_{\mathrm{TCT}}^{\le N}$. If the stopping condition is satisfied, then for every $\alpha\in[0,1]$,
\begin{align*}
0\le f_{\mathrm{TCT}}^\star(\alpha)-g(\alpha)\le \left(f_N(\alpha)-g(\alpha)\right)_+ \le \xi,
\end{align*}
and thus, the returned curve is guaranteed to be within $\xi$ of the full envelope.

Furthermore, the search is guaranteed to terminate for every $\xi>0$ as long as $\delta_N\to0$, as is the case for the negative-binomial tail bounds in Theorem~\ref{thm:meta_privacy}.
Indeed, since $g\ge \mathcal S_{\delta_N}(f_N)\ge f_N-\delta_N,$ the stopping condition must hold whenever $\delta_N\le\xi$ for some sufficiently large $N\in\N$. Thus, as the tail probability decreases to zero, any positive tolerance will eventually be met.

For $\xi=0$, the same stopping rule certifies the exact envelope, but finite termination is not always guaranteed. For example, consider $f_n(0)=1$ and $\delta_n>0$ for every finite $n$. Since a valid tradeoff-function lower bound satisfies $f_n(\alpha)\le 1-\alpha$, it follows that  $\mathcal S_{\delta_n}(f_n)(0)=1-\delta_n.$
Consequently, at every finite cutoff $N$,
\begin{align*}
f_{\mathrm{TCT}}^{\le N}(0) =1-\min_{n_0\le n\le N}\delta_n <1=f_N(0).
\end{align*}
Thus, the exact stopping condition therefore fails at $\alpha=0$, no matter how large the finite cutoff is.

\begin{remark}[Pointwise optimization]
If only a particular value of $\alpha$ is of interest, there is in fact no need to compare the entire tradeoff curves. Instead, we can perform the same search at that pre-specified $\alpha$ and stop once $f_N(\alpha)\le f_{\mathrm{TCT}}^{\le N}(\alpha)+\xi.$
The resulting value then approximates $f_{\mathrm{TCT}}^\star(\alpha)$ with error at most $\xi$. As before, the search is guaranteed to terminate for every $\xi>0$ whenever $\delta_N\to0$.
\end{remark}

\section{Anytime-valid control of private-call count (for Adaptive TCT) (Section~\ref{subsec:adaptive_stopping})}
\label{app:adaptive_stopping_proofs}

This section proves the two anytime bounds stated in Section~\ref{subsec:adaptive_stopping}. We begin by showing why a naive union bound over fixed-hit guarantees is unsatisfactory.

\subsection{Naive Union Bound Approach}
\label{app:naive_union_bound}

Fix $\eta > 0$, from Theorem~\ref{thm:adaptive_private_count}, for any fixed number of hits, let $F_k = \{N_k > (1+\eta) k / q\}$, and we have
\[
\Pr[F_k] \;\le\; \exp\!\bigl(-\tfrac{\eta^2}{2(1+\eta)}\,k\bigr) = \gamma_k
\]
By a union bound, we then get \begin{align*}
    \Pr\Bigl[\, \exists\, k \ge 1 : F_k \,\Bigr] &\leq \Pr \bigg(\bigcup_k F_k \bigg)\\
    &\leq \sum_k \Pr[F_k]\\
    &\leq \sum_{k = 1}^\infty \exp\!\bigl(-\tfrac{\eta^2}{2(1+\eta)}\,k\bigr)\\
    &\leq \frac{e^{-\frac{\eta^2}{2(1+\eta)}}}{1 - e^{-\frac{\eta^2}{2(1+\eta)}}}.
\end{align*}

Note that if we want $\delta_{\text{tail}}\leq \frac{e^{-\frac{\eta^2}{2(1+\eta)}}}{1 - e^{-\frac{\eta^2}{2(1+\eta)}}} \leq \delta$ for some $\delta\in(0,1)$, then we must have $\tfrac{\eta^2}{2(1+\eta)} \gtrsim \log(1/\delta)$, which forces $\eta = \Omega(\log(1/\delta))$. That means, the number of composition needed is roughly $(1+\eta) k / q = \Omega( k/q + k\log(1/\delta)  /q )$, which is a huge constant factor blowup for large $k.$ This is intuitive since uniform $\eta$ cannot capture the dynamics of tail decaying. In other words, we shouldn't pay the same conservative slack for large $k.$ 

\subsection{Nonuniform-budget anytime bound: Proof of Proposition~\ref{thm:dynamic_adaptive_tct} }
\label{app:dynamic_adaptive_proof}

\begin{proposition}[Nonuniform-budget anytime bound]\label{thm:dynamic_adaptive_tct}
Given $\delta \in (0,1)$ and $q \in (0,1]$. Define $\beta_k = \ln(1/\delta_k)$, $\delta_k = \frac{6}{\pi^2 k^2}\delta$, and $\eta_k = \frac{\beta_k + \sqrt{\beta_k^2 + 2\beta_k k}}{k}.$ Then, we have $\Pr[\exists k \ge 1 : N_k > T_k] \le \delta$, where $T_k = \frac{(1+\eta_k)k}{q}$.
\end{proposition}
\begin{proof}
Let $F_k = \{N_k > (1+\eta_k)k/q\}$, by Theorem~\ref{thm:adaptive_private_count}, for any fixed hit count $k$ and slack $\eta_k$, $\Pr[F_k] \le \exp(-\tfrac{\eta_k^2}{2(1+\eta_k)} k).$
We choose $\eta_k$ as the positive root of $k\eta^2 - 2\beta_k \eta - 2\beta_k = 0$, i.e., $\eta_k = (\beta_k + \sqrt{\beta_k^2 + 2\beta_k k})/k$ with $\beta_k = \ln(1/\delta_k)$. Substituting into the exponent yields,
\begin{align*}
    \frac{\eta_k^2}{2(1+\eta_k)} k = \frac{\eta_k^2 k}{2(1+\eta_k)} = \beta_k,
\end{align*}
so $\Pr[F_k] \le \exp(-\beta_k) = \delta_k$. Finally, with union bound, we have
\begin{align*}
    \Pr\Bigl[\exists k \ge 1 : F_k\Bigr]
    \le \sum_{k=1}^\infty \Pr[F_k]
    \le \sum_{k=1}^\infty \delta_k
    = \sum_{k=1}^\infty \frac{6}{\pi^2 k^2}\delta = \delta.
\end{align*}
\end{proof}

Hence, for large $k$, $\beta_k = \ln(\pi^2 k^2 / 6\delta) = \Theta(\log(k/\delta))$, so $\beta_k \ll k$ and $\eta_k = \sqrt{2\beta_k / k} + O(\frac{\beta_k}{k}) \to 0$. The number of compositions needed for $k$ hits is therefore
\begin{align*}
    T_k = (1+\eta_k)\frac{k}{q} = \frac{k}{q} + \frac{\eta_k k}{q} = \frac{k}{q} + \Theta(\frac{\sqrt{k\log(k/\delta)}}{q}).
\end{align*}
Thus, the overhead over the $k/q$ baseline is $O(\frac{\sqrt{k \log(k/\delta)}}{q})$, a substantial improvement over $O(\frac{k \log(1/\delta)}{q})$ obtained from a uniform slack $\eta$ in Appendix~\ref{app:naive_union_bound}.

\subsection{Stitched anytime concentration bound: Proof of Proposition~\ref{thm:martingale_adaptive_tct} }
\label{app:martingale_proof}

Combining Lemma~\ref{lemma:adaptive_domination} with the time-uniform concentration techniques of \cite{rogers2016privacy,whitehouse2023fullyadaptivecompositiondifferential,whitehouse2025timeuniformselfnormalizedconcentrationvectorvalued}, we obtain the following anytime-valid bound on the number of private calls.

\begin{proposition}[Stitched anytime-valid concentration bound]
\label{thm:martingale_adaptive_tct}
Fix $\delta \in (0,1)$ and $q\in(0,1]$. For $j\ge 1$, define $\delta_j = \frac{6}{\pi^2 j^2}\delta$ and $\beta_j = \log\frac{1}{\delta_j}
= \log\frac{\pi^2 j^2}{6\delta},$ and let $j(k) := \lceil \log_2(k\vee 2)\rceil.$ Then, it follows that
\begin{align*}
\Pr[\exists k \ge 1 : N_k > T_k] \le \delta,
\end{align*}
where $T_k= \frac{k}{q} + \left( \frac{8\beta_{j(k)}}{q}  \vee  \frac{\sqrt{ c' (1-q)k \beta_{j(k)}}}{q} \right)$, where $c' = \frac{(73\sqrt{73} - 379)(1+\sqrt{2})^2}{216}$. In particular, $T_k= \frac{k}{q} + \Theta(\frac{\sqrt{(1-q) k \log\log k}}{q})$
\end{proposition}

\begin{proof}
When $q=1$, every private call hits its target almost surely. Hence $N_k\le k<T_k$ for all $k\ge1$, and the result follows immediately. Hence, it suffices to show for $q\in(0,1)$.

\textbf{Step 1: Reduction to geometric random variables.}
By Lemma~\ref{lemma:adaptive_domination}, we can construct a sequence of i.i.d. Bernoulli random variables $(W_m)_{m\ge1}$ with $W_m\sim\operatorname{Ber}(q)$ such that
$N_k\le\widetilde N_k =\inf\{n\ge1:\sum_{m=1}^n W_m\ge k\}$ simultaneously for all $k\ge1$ almost surely. Thus, it suffices to show $\Pr[\exists k\ge 1 : \widetilde N_k > T_k] \leq \delta$.

Now let's set $\widetilde N_0$ and define the number of trials between $r$-th and $r-1$-th target hits, $G_r = \widetilde N_r - \widetilde N_{r-1}.$ Note that $W_m$'s are i.i.d. $\mathrm{Ber}(q)$, so the increment $G_r$'s are i.i.d. $\mathrm{Geom}(q)$. Let $F_r = G_r - \frac{1}{q}$ for all $r\geq 1$, which has mean $\E[F_r]=1/q-1/q=0$. We observe that $\widetilde N_k = \sum_{r=1}^k G_r$, so $\sum_{r=1}^k F_r = \widetilde N_k  - k/q$. Hence, our next step is to obtain a time-uniform upper bound on $\sum F_r = \widetilde N_k-\frac{k}{q}$.
  
\textbf{Step 2: Constructing a supermartingale.}
We first bound the cumulant-generating function of $F_r$, then construct a nonnegative supermartingale, and finally apply Ville's inequality to get a time-uniform bound on $\sum F_r$. For $\lambda\in[0,q/4]$, the geometric moment-generating function gives
Note that the CGF of $F_r$ is given by $\log \mathbb E[e^{\lambda F_r}]= -\frac{1-q}{q}\lambda - \log(1-\frac{1-q}{q}(e^\lambda-1))$, so for all $\lambda \in [0, q/4]$, let $u_\lambda = \frac{1-q}{q}(e^\lambda-1)$,
we observe that $u_\lambda =  \frac{1-q}{q}(e^\lambda-1) \leq  \frac{1-q}{q}(\lambda + \lambda^2)$ given $\lambda \leq q/4 \leq 1/4$ and that  $\frac{1-q}{q}(\lambda + \lambda^2) \leq (1-q)(1/4 + 1/16)) \leq 5/16(1-q) <1/2$. Hence, using the inequality $-\log(1-u) \leq u+u^2$ for $u\in[0,1/2)$, we have
\begin{align*}
    \log \mathbb E[e^{\lambda F_r}]&=-\frac{1-q}{q}\lambda - \log(1-u_\lambda)\\
    &\leq -\frac{1-q}{q}\lambda +u_\lambda+u_\lambda^2 \\
    &= \frac{1-q}{q}(e^\lambda-1 - \lambda) +u_\lambda^2\\
    &\leq \frac{1-q}{q}\lambda^2 +u_\lambda^2\\
    &= \frac{1-q}{q}\lambda^2 +(\frac{1-q}{q} (e^\lambda - 1))^2\\
    &\leq \frac{1-q}{q}\lambda^2 +(\frac{1-q}{q} (\lambda +\lambda^2))^2\\
    &= \frac{1-q}{q^2}\lambda^2 (q + (1-q)(1+\lambda)^2)
\end{align*}
Note that $q + (1-q)(1+\lambda)^2 \leq q + (1-q)(1+\frac{q}{4})^2$, and $g(q)=q + (1-q)(1+\frac{q}{4})^2 \leq g(\frac{\sqrt{73}-7}{3})$ for all $q\in(0,1]$, so let $c= \frac{73\sqrt{73} - 379}{216}$, we have $\log \mathbb E[e^{\lambda F_r}] \leq c \frac{1-q}{q^2}\lambda^2.$

Now we fix an arbitrary $\lambda\in[0,q/4]$ and define 
$L_k(\lambda)=\exp(\lambda\sum_{r=1}^k F_r-\frac{c(1-q)}{q^2}k\lambda^2)$ for all $k\geq 0$ and by the CGF upper bound and the independence of $F_r$'s, it follows that $(L_k(\lambda))_{k\ge 0}$ is a nonnegative supermartingale with $L_0(\lambda)=1$.
Therefore, by Ville's inequality, for every $\beta>0$,
\begin{align}
\Pr[\exists k\ge 1: \sum_{r=1}^k F_r \ge \frac{c(1-q)}{q^2}k\lambda+\frac{\beta}{\lambda}] \le e^{-\beta}.
\label{eq:ville_geom_sharp}
\end{align}

\textbf{Step 3: Stitching across dyadic epochs.}
To obtain a bound that adapts to $k$ while remaining valid uniformly over time, we divide the positive integers into dyadic epochs,
\begin{align*}
I_1:=\{1,2\} \text{ and } I_j:=\{k\in\mathbb N:2^{j-1}<k\le2^j\}, \qquad j\ge2.
\end{align*}
Hence, we can optimize a $\lambda_j$ for each epoch $I_j$. Specifically, by AM-GM, the optimal $\lambda$ for each $k$ is given by $q \sqrt{\frac{\beta}{c (1-q)k}}$, and considering the fact that $\lambda \leq q/4$, we set $\lambda_j=\min\{q/4, q \sqrt{\frac{\beta}{c (1-q)2^j}}\}$. Applying Ville's inequality with $(\lambda,\beta)=(\lambda_j,\beta_j)$ yields
\begin{align*}
\Pr[\exists k\in I_j: \sum_{r=1}^k F_r\ge \frac{c(1-q)}{q^2}k\lambda_j+\frac{\beta_j}{\lambda_j}] \le \delta_j,
\end{align*}
and since $\sum_{j\ge 1}\delta_j=\delta$, a union bound over the epochs implies that with probability at least $1-\delta$, simultaneously for every $j\ge 1$ and every $k\in I_j$, $\sum_{r=1}^k F_r < \frac{c(1-q)}{q^2}k\lambda_j+\frac{\beta_j}{\lambda_j}$.

\textbf{Step 4: Simplifications.}
It remains to simplify the RHS. \textbf{Case (i):} when $\lambda_j = q\sqrt{\beta_j/(c(1-q)2^j)}$, then for all $k\in I_j$, we have
\begin{align*}
    \frac{c(1-q)}{q^2}k\lambda_j+\frac{\beta_j}{\lambda_j} &=\frac{1}{q}
    (\frac{k}{\sqrt{2^j}}+\sqrt{2^j})\sqrt{c(1-q)\beta_j}\\
    &\leq \frac{\sqrt{c(1-q)\beta_j}}{q} (\sqrt{k}+\sqrt{2k}),
\end{align*}
since $k\le 2^j\le 2k$. \textbf{Case (ii):} when $\lambda_j = q/4$, i.e. $q\sqrt{\beta_j/(c(1-q)2^j)} \geq q/4$, then for all $k\in I_j$,
\begin{align*}
     \frac{c(1-q)}{q^2}k\lambda_j+\frac{\beta_j}{\lambda_j} &=\frac{c(1-q)}{4q}k+\frac{4\beta_j}{q}\\
     &\leq \frac{c(1-q)}{4q}2^j+\frac{4\beta_j}{q}\\
     &\leq \frac{c(1-q)}{4q} \frac{16}{c (1-q)} \beta_j +\frac{4 \beta_j}{q} = 8\beta_j /q,
\end{align*}
since $q\sqrt{\beta_j/(c(1-q)2^j)} \geq q/4$ implies $\beta_j \frac{16}{c (1-q)} \geq 2^j$.

Therefore, combining the two cases, for all $j\geq 1$ and for all  $k\in I_j$, we have 
\begin{align*}
    \frac{c(1-q)}{q^2}k\lambda_j+\frac{\beta_j}{\lambda_j} \leq \frac{8\beta_j}{q} \vee \frac{\sqrt{c(1-q)\beta_j}}{q} (\sqrt{k}+\sqrt{2k}),
\end{align*}
and thus with probability at least $1-\delta$,
\begin{align*}
    \widetilde N_k - \frac{k}{q} = \sum_{r=1}^k F_r \leq \frac{8\beta_j}{q} \vee \frac{\sqrt{c(1-q)k \beta_j}}{q} (1+\sqrt{2}).
\end{align*}

Let $T_k= \frac{k}{q} + \left( \frac{8\beta_j}{q}  \vee  \frac{\sqrt{ c' (1-q)k \beta_j}}{q} \right)$, where $c' = \frac{(73\sqrt{73} - 379)(1+\sqrt{2})^2}{216}$ and $j=j(k)=\lceil \log_2(k \vee 2) \rceil$, then we have
\begin{align*}
    \widetilde N_k \leq T_k \quad \text{for all }k\geq 1, 
\end{align*}
with probability at least $1-\delta.$ Finally, the coupling from Step 1 gives $N_k\le\widetilde N_k$ simultaneously for all $k\ge1$ almost surely. Therefore, $\Pr[\exists k\geq 1: N_k \geq T_k] \leq \delta.$
\end{proof}

\subsection{Tightness of Stitched bound in Proposition\ref{thm:martingale_adaptive_tct}}\label{app:anytime_tightness}
\begin{proposition}[LIL lower bound for anytime-valid private-call bounds]
\label{prop:anytime_tct_lower_bound}

Fix $q\in(0,1)$. Let $u:\mathbb N\to[0,\infty)$ be any deterministic boundary such that, for some $\delta<1$, every TCT process with target-hit probability at least $q$ equipped with an anytime-valid bound, $\Pr[\forall k\ge k_0: N_k \le \frac{k}{q}+u(k)] \geq 1-\delta$ for some $k_0\in\mathbb N$. Then necessarily,
\begin{align*}
    \limsup_{k\to\infty} \frac{u(k)}{\sqrt{k\log\log k}} \geq \frac{\sqrt{2(1-q)}}{q}.
\end{align*}
In particular, no anytime-valid overhead can have $u(k)=o\left(\frac{\sqrt{k\log\log k}}{q}\right).$
\end{proposition}
\begin{proof}
Consider the simple process $X_1,X_2,\dots \sim\mathrm{Ber}(q)$. Let $S_n = \sum_{t=1}^n X_t$ and $N_k= \inf\{n\ge 1: S_n \ge k\}$. Setting $N_0=0$, define $G_k = N_k - N_{k-1}$ for $k\ge 1$, so that $N_k = \sum_{j=1}^k G_j$. The increments $G_1,G_2,\dots$ are i.i.d.\ $\mathrm{Geom}(q)$ on $\{1,2,\dots\}$ since, for any $l \ge 1$ and $m_1,\dots,m_l \in \mathbb N$,
\begin{align*}
\Pr[G_1=m_1,\dots,G_l=m_l] &= \Pr\left[X_1=0,\dots,X_{m_1-1}=0, X_{m_1}=1, \dots, X_{m_1+\dots+m_l}=1\right] \\
&= \prod_{j=1}^l q(1-q)^{m_j-1}.
\end{align*}
Therefore, $\mathbb E[G_j]=1/q$ and $\operatorname{Var}[G_j]=\frac{1-q}{q^2}$.

Then, by law of the iterated logarithm, we have $\limsup_{k\to\infty} \frac{\sum_{j=1}^k (G_j - 1/q)}{A_k} = 1$ a.s., where $A_k=\sqrt{2\frac{1-q}{q^2}k\log\log k}$. Since $N_k = \sum_{j=1}^kG_j$, it follows that $\limsup_{k\to\infty} \frac{N_k - k/q}{A_k} = 1$ a.s.

Now suppose for contradiction that $\limsup_{k\to\infty} \frac{u(k)}{A_k} < 1$, then there exists a constant $c <1$ such that, for all $k\geq K$ for some $K \in \N$, $u(k) \leq c A_k$. On the other hand, we have $N_k > k/q + c A_k$ for infinitely many $k$ almost surely, by the LIL argument above. Therefore, $N_k > u(k) + k/q$ almost surely for inifinitely many $k$. Consequently, for any fixed $k_0 \in \mathbb{N}$, we have $\Pr[\forall k \ge k_0 : N_k \le u(k) + k/q] = 0$, which yields a contradiction. Therefore, $\limsup_{k\to\infty} \frac{u(k) }{A_k} \geq 1$, and thus $\limsup_{k\to\infty} \frac{u(k) }{\sqrt{k \log\log k}} \geq \frac{\sqrt{2(1-q)}}{q}$.
\end{proof}
\section{RDP Filter for Adaptive TCT (\S\ref{subsec:rdp_filter})}
\label{app:rdp_filter_proof}
In this section, we focus on RDP as the privacy representation. Specifically, we assume that each base mechanism in TCT satisfies $(\alpha,\rho)$-RDP. Hence, under the generalized $q$-target decomposition, the private branches also satisfy the same RDP guarantee, i.e., for a mixture decomposition $Q^b=pC+(1-p)B^b$, we have $D_\alpha(B^0\|B^1)\le\rho$ and $D_\alpha(B^1\|B^0)\le\rho$. 

To make it more practical, we consider a more general setting, where TCT queries may be interleaved with other queries, which we refer as non-TCT queries. These queries are not analyzed using target charging and are instead
accounted for directly through their RDP guarantees. We assume that each non-TCT mechanism $\mathcal M_i$ satisfies $(\alpha,\varepsilon_i')$-RDP, where $\varepsilon_i'$ may depend on the previous transcript.

\subsection{High-level strategy}
Our analysis adapts the conditional Renyi-moment argument of \citet[Theorem~1]{lecuyer2021practical}, to the public/private mixture structure of TCT. In a standard RDP filter, the privacy cost of each query, $\varepsilon_i$, is known before execution, although it may depend on the previous transcript. The filter ensures that the cumulative cost of executed queries never exceeds a prescribed budget $\varepsilon_{\mathrm{RDP}}$, and the Renyi-moment argument translates this bound into an RDP guarantee. Specifically, before executing query $i$, the filter checks whether the accumulated privacy cost, including the upcoming cost $\varepsilon_i$, would exceed the budget, as formalized below.
\begin{definition}[Standard RDP filter]
Before executing query $i$, given the privacy costs $\varepsilon_1,\ldots,\varepsilon_i$ of the previous queries and the upcoming query, the filter $\mathrm{FILT}^{\mathrm{standard}}_{\alpha,\varepsilon_{\mathrm{RDP}}}(\varepsilon_1,\ldots,\varepsilon_i,0,\ldots,0)$ returns $\texttt{PASS}$ if $\sum_{j=1}^i\varepsilon_j>\varepsilon_{\mathrm{RDP}}$, and $\texttt{CONTINUE}$ otherwise.
Here and throughout, $\texttt{PASS}$ means that the proposed query is not executed and the interaction halts.
\end{definition}

For TCT, one can naively charge $\rho$ for every round, since each mechanism is $(\alpha,\rho)$-RDP (i.e., with cost $\rho$), but it would be overly conservative, since only private-branch calls incur privacy costs. To capture the savings from the public branches, we introduce a \emph{proof-only augmented interaction}, $\widetilde V^b$, that reveals the latent branch indicators and the outputs, allowing us to assign zero privacy cost to public TCT branches and cost $\rho$ to private branches.

However, these indicators are stochastic and cannot be observed by the actual filter. To address this, we use the anytime-valid bound from \S\ref{subsec:adaptive_stopping}, which guarantees that,  $N_k\le T_k$ simultaneously for all $k\ge1$, with probability at least $1-\delta_\infty$. Here, $N_k$ denotes the cumulative number of TCT private-branch calls needed to reach $k$ observed target hits, while $(T_k)_{k\ge1}$ is a deterministic sequence that can be computed in advance. This allows the filter to reserve privacy budget \emph{based on the observable number of target hits}, without knowing which branches were taken. Specifically, after observing $h$ target hits, the filter reserves $T_{h+1}\rho$ for the cumulative TCT privacy cost through the next target hit. Before executing the next query, the filter checks whether this reservation, together with the accumulated non-TCT cost and the proposed non-TCT charge of that query, remains within the total budget $\varepsilon_{\mathrm{RDP}}$. If so, the interaction can continue toward the $(h+1)$-th hit. On the event that the anytime bound holds, which is of high probability, the number of private calls upon reaching that hit is at most $T_{h+1}$, so their cumulative privacy cost is at most $T_{h+1}\rho$.

To formalize this argument, we construct a \emph{stopped} augmented witness, $\widetilde V^{b,\star}$, whose cumulative privacy cost never exceeds $\varepsilon_{\mathrm{RDP}}$ on any execution, allowing the standard RDP filter argument to apply unconditionally. This follows the same general strategy as the stopped-witness construction used in Lemma~\ref{lem:privacy_transfer_truncation}. We then show that $D_\alpha(\operatorname{Law}(\widetilde V^{0,\star})\|\operatorname{Law}(\widetilde V^{1,\star})) \le\varepsilon_{\mathrm{RDP}}$ and  $D_\alpha(\operatorname{Law}(\widetilde V^{1,\star})\|\operatorname{Law}(\widetilde V^{0,\star})) \le\varepsilon_{\mathrm{RDP}}$, using the same nested-integral peel as in \citet{lecuyer2021practical}, but applied to two microsteps. Specifically, each round is decomposed into a zero-cost branch-indicator microstep followed by an output microstep. The latter incurs zero cost on public TCT branches and stopped rounds, cost $\rho$ on private TCT branches, and cost $\varepsilon_i'$ on non-TCT rounds. Since the stopped witness enforces the privacy budget on every execution, the RDP filter argument applies unconditionally.
 a zero-cost

Next, we show that the stopped and actual augmented transcripts agree with high probability. Specifically, denote the good event as $\mathcal{G}_\infty =\{\forall k\ge1:\, N_k\le T_k\}$. By the anytime-valid bound from \S\ref{subsec:adaptive_stopping}, we have  $\Pr[\mathcal G_\infty^c]\le\delta_\infty$ under either dataset, with the appropriate choice of deterministic sequence $(T_k)_k$.
On the good event $\mathcal G_\infty$, the cumulative private-call count stays within the budget reserved by the filter, so the proof-only clipping rule is never triggered. Consequently, the stopped and original augmented transcripts coincide on this event, and the probability that they differ is at most $\delta_\infty$ under either dataset.  Finally, removing the augmentation yields the desired $\delta_\infty$-approximate $(\alpha,\varepsilon_{\mathrm{RDP}})$-RDP guarantee.

\subsection{Setup and filter construction}
Fix neighboring datasets $D^0\sim D^1$, an RDP order $\alpha>1$, a privacy budget $\varepsilon_{\mathrm{RDP}}>0$, a common TCT private-branch cost $\rho>0$, a target parameter $q\in(0,1]$, a failure probability $\delta_\infty\in(0,1)$, and a finite horizon $H\ge1$. Let $(T_k)_{k\ge1}$ be a deterministic, nonnegative, and nondecreasing anytime schedule from \S\ref{subsec:adaptive_stopping}, satisfying
$\Pr_b[(\mathcal G_\infty^b)^c]\le \delta_\infty$ for $b\in\{0,1\}$. We assume all relevant measurability conditions throughout. 

Let $R_i^b$ denote the released output at round $i$ under dataset $D^b$, and we define $V_{\le i}^b=(R_1^b,\ldots,R_i^b)$ and $V^b=V_{\le H}^b$ as the partial and full transcripts respectively. Lowercase symbols such as $r_i$ denote fixed realizations. We denote $Q^b=\operatorname{Law}(V^b)$ as the transcript distribution, and use $\Pr_b$ for probability under the augmented execution on $D^b$, including the coupling and auxiliary randomness introduced in the proof. We omit the superscript $b$ when the underlying execution is clear.

At the beginning of each round $i$, the adversary $\mathcal A$ chooses a query type $t_i\in\{\mathrm{TCT},\mathrm{non\text{-}TCT}\}$ and a mechanism based on the released transcript $V_{<i}^b$. For a fixed prefix $v=v_{<i}$, let $Q_i^{b,v}:=\operatorname{Law}(\mathcal M_i^v(D^b))$ denote the output distribution of the selected mechanism.

For a TCT round, the mechanism $\mathcal M_i^v$ satisfies $(\alpha,\rho)$-RDP and is paired with a generalized $q$-target $\top_i^v$. By the definition of generalized $q$-target, there exist a decomposition such that $Q_i^{b,v} =p_i^v C_i^v+(1-p_i^v)B_i^{b,v},$ where $\min_{b\in\{0,1\}}B_i^{b,v}(\top_i^v)\ge q$ and $D_\alpha(B_i^{0,v}\| B_i^{1,v}),D_\alpha(B_i^{1,v}\| B_i^{0,v})\le\rho.$

For a non-TCT round, the adversary instead chooses a nonnegative privacy charge $\varepsilon_i'(v)$ and a conditionally $(\alpha,\varepsilon_i'(v))$-RDP mechanism, i.e., $D_\alpha(Q_i^{0,v}\Vert Q_i^{1,v}),D_\alpha(Q_i^{1,v}\Vert Q_i^{0,v})\le\varepsilon_i'(v).$
For consistency, we set $\varepsilon_i'=0$ on TCT rounds and $\top_i=\emptyset$ on non-TCT rounds.

We now define the information available to the filter. For each executed round, let $Z_i^b =\mathbf 1\{t_i=\mathrm{TCT},R_i^b\in\top_i\}$ indicate whether the round produces a TCT target hit, and set $Z_i^b=0$ on the halted rounds. The filter maintains two observable state variables: 1. the cumulative hit count $h_i=\sum_{s=1}^i Z_s^b$ and 2. the cumulative non-TCT privacy cost $S_i$,  both of which are initialized to zero. The cost $S_i$ increases by $\varepsilon_i'$ only when a non-TCT query is executed, while both states remain unchanged after the interaction halts. In particular, a rejected query incurs no privacy cost. We now define the filter in Definition~\ref{def:tct_rdp_filter_formal} below.

\begin{definition}[TCT RDP filter]
\label{def:tct_rdp_filter_formal}
Given the current state $(h,S)$, where $h$ is the number of observed TCT target hits and $S$ is the accumulated non-TCT privacy cost, together with a proposed non-TCT charge $\varepsilon'\ge0$, we define
\begin{align*}
\mathrm{FILT}_{\alpha,\varepsilon_{\mathrm{RDP}}}^{\mathrm{TCT}}
(h,S,\varepsilon')
\begin{cases}
\texttt{PASS},& T_{h+1}\rho+S+\varepsilon' >\varepsilon_{\mathrm{RDP}},\\
\texttt{CONTINUE}, & \text{otherwise}.
\end{cases}
\end{align*}
Here, $\texttt{PASS}$ means that the proposed query is rejected and the interaction halts without executing it.
\end{definition}
The filter accounts for privacy through two components: the TCT reservation $T_{h+1}\rho$ and the non-TCT cost $S+\varepsilon'$. For a non-TCT query, the proposed charge $\varepsilon'$ is included before execution. For a TCT query, we have $\varepsilon'=0$, since its potential private-branch cost is already covered by the reservation. A TCT round without a target hit leaves the reservation unchanged, while a target hit increases $h$ and therefore the reservation required for the next round. The updated reservation is checked before that next query is executed. 

For example, before round $i$, the filter is invoked with $(h_{i-1},S_{i-1},\varepsilon_i')$, where $h_{i-1}=\sum_{s<i}Z_s^b$ is the number of observed target hits and $S_{i-1}=\sum_{s<i:\,t_s=\mathrm{non\text{-}TCT}}\varepsilon_s'$ is the accumulated cost of previously executed non-TCT queries. The filter halts before executing round $i$ (i.e., returns $\texttt{PASS}$) if 
$T_{h_{i-1}+1}\rho+S_{i-1}+\varepsilon_i' >\varepsilon_{\mathrm{RDP}}.$ Note that rather than accounting only for the private calls made so far, the filter reserves enough budget to reach the next target hit. This allows multiple TCT rounds to be executed without additional budget checks based on their unobserved private-branch indicators, until the next hit updates the reservation.

Given the filter predicate above, we now spell out the actual interaction in Algorithm~\ref{alg:tct_rdp_filter_full}, which is the protocol we will analyze later.
We introduce a halt symbol $\bot_{\mathrm{halt}}$, outside the ordinary output space, to pad the transcript after termination.

\begin{algorithm}
\caption{$\mathrm{FilterComp}^{\mathrm{TCT}}$: Finite-horizon RDP filter for adaptive TCT}
\label{alg:tct_rdp_filter_full}
\begin{algorithmic}[1]
\Require Dataset $D^b$, adversary $\mathcal A$, horizon $H\ge1$, RDP order $\alpha>1$, budget $\varepsilon_{\mathrm{RDP}}>0$, TCT cost $\rho>0$, target rate $q\in(0,1]$, and anytime schedule $(T_k)_{k\ge1}$.
\State $V_{\le0}^b\gets()$, $h_0\gets0$, $S_0\gets0$.
\For{$i=1,\ldots,H$}
    \State $\mathcal A(V_{<i}^b)$ chooses $t_i\in\{\mathrm{TCT},\mathrm{non\text{-}TCT}\}$.
    \If{$t_i=\mathrm{TCT}$}
        \State $\mathcal A$ supplies an $(\alpha,\rho)$-RDP mechanism $\mathcal M_i$ and a generalized $q$-target $\top_i$.
        \State $\varepsilon_i'\gets0$.
    \Else
        \State $\mathcal A$ supplies a charge $\varepsilon_i'\ge0$ and a conditionally $(\alpha,\varepsilon_i')$-RDP mechanism $\mathcal M_i$.
        \State $\top_i\gets\emptyset$.
    \EndIf
    \If{$\mathrm{FILT}_{\alpha,\varepsilon_{\mathrm{RDP}}}^{\mathrm{TCT}}(h_{i-1},S_{i-1},\varepsilon_i')=\texttt{PASS}$}
        \State Set $R_j^b\gets\bot_{\mathrm{halt}}$, $Z_j^b\gets0$, $h_j\gets h_{i-1}$, and $S_j\gets S_{i-1}$ for $j=i,\ldots,H$.
        \State \Return $V^b=(V_{<i}^b,\bot_{\mathrm{halt}},\ldots,\bot_{\mathrm{halt}})$.
    \EndIf
    \State Sample $R_i^b\sim Q_i^{b,V_{<i}^b}$ and release it to $\mathcal A$.
    \State $Z_i^b\gets\mathbf 1\{t_i=\mathrm{TCT},R_i^b\in\top_i\}$.
    \State $h_i\gets h_{i-1}+Z_i^b$.
    \State $S_i\gets S_{i-1}+\varepsilon_i'$.
    \State $V_{\le i}^b\gets(V_{<i}^b,R_i^b)$.
\EndFor
\State \Return $V^b=V_{\le H}^b$.
\end{algorithmic}
\end{algorithm}

Let $\sigma$ denote the first reached round $i\in\{1,\ldots,H\}$ at which the filter rejects the proposed query, i.e., $\sigma = \inf\{i\in [H]: T_{h_{i-1}+1}\rho+S_{i-1}+\varepsilon_i'>\varepsilon_{\mathrm{RDP}}\},$
with the convention of $\sigma=H+1$ if no query is rejected. By construction, $R_i^b=\bot_{\mathrm{halt}}$ for every $i\ge\sigma$ within the horizon.

For every admitted round $i<\sigma$, the filter condition and the update rule $S_i=S_{i-1}+\varepsilon_i'$ imply
\begin{align*}
T_{h_{i-1}+1}\rho+S_i
\le\varepsilon_{\mathrm{RDP}}.
\end{align*}
This is the key observable accounting invariant used in the proof. Importantly, it uses the \emph{pre-round} hit count $h_{i-1}$. If round $i$ produces a target hit, the reservation for the next hit may exceed the budget, in which case the next proposed query is rejected.

\begin{remark}[Relation to Definition~\ref{def:rdp_instantiation}]
The reservation-based filter above is equivalent to the incremental implementation in the main text. Define
\begin{align*}
\phi_\alpha(0)=T_1\rho \text{ and }\phi_\alpha(k)&:=(T_{k+1}-T_k)\rho, \qquad k\ge1.
\end{align*}
Then, after observing $h_i$ target hits, the total bookkeeping cost is
\begin{align*}
\text{COST}_i:=S_i+\phi_\alpha(0)+\sum_{k=1}^{h_i}\phi_\alpha(k)=S_i+T_{h_i+1}\rho.
\end{align*}
Thus, the bookkeeping state denoted by $S$ in the main text corresponds to $\text{COST}_i$, whereas $S_i$ in this appendix tracks only non-TCT charges. Each new target hit increases the TCT reservation by $\phi_\alpha(h+1)$ when the hit count changes from $h$ to $h+1$. The next-query stopping condition can therefore be written as
\begin{align*}
\text{COST}_{i-1}+\varepsilon_i'
>\varepsilon_{\mathrm{RDP}}.
\end{align*}
Hence, both implementations give the same filter and support arbitrary interleaving of TCT rounds with common parameters $q,\rho$ and non-TCT rounds with adaptively chosen charges $\varepsilon_i'$.
\end{remark}

\subsection{Augmented and stopped augmented interactions}
We next introduce the proof-only augmentation used to analyze the released interaction. Their purpose is to build a stopped augmented witness transcript that has exact RDP and agrees with the actual transcript except on the anytime failure event $\mathcal G_\infty^c$.

\paragraph{Augmented interactions construction}

We construct the augmented interaction sequentially using the sampling interpretation of the mixture decomposition, rather than directly revealing the mechanism's internal randomness. Specifically, on each admitted TCT round with released prefix $v$, we first sample a branch indicator $Y_i^b\sim\operatorname{Ber}(p_i^v)$ using fresh randomness. If $Y_i^b=1$, we sample a public output $X_i^{b,\mathrm{pub}}\sim C_i^v$, and if $Y_i^b=0$, we defer sampling the private output until the second microstep. Thus, $Y_i^b=1$ indicates the public branch, while $Y_i^b=0$ indicates the private branch.

Let $\bot_W$ be a fixed dummy symbol and define $w_\bot:=(0,\bot_W)$. On TCT rounds, the (proof-only) branch-indicator microstep yields
\begin{align*}
W_i^b=
\begin{cases}
(1,X_i^{b,\mathrm{pub}}),&Y_i^b=1,\\
w_\bot,&Y_i^b=0.
\end{cases}
\end{align*}
The second microstep then releases $R_i^b=X_i^{b,\mathrm{pub}}$ on the public branch, or samples and releases $R_i^b\sim B_i^{b,v}$ on the private branch. In particular, private outputs are sampled only during the second microstep.

On admitted non-TCT rounds, we set $W_i^b=w_\bot$ and sample $R_i^b\sim Q_i^{b,v}$ in the second microstep. On padded halted rounds, we set $W_i^b=w_\bot$ and $R_i^b=\bot_{\mathrm{halt}}$. For completeness, we also set $Y_i^b=0$ on non-TCT and halted rounds, but these rounds are not counted as private TCT calls.

Now we define the round-$i$ augmented output as $\widetilde V_i^b=(W_i^b,R_i^b)$, and define the entire augmented transcript as $\widetilde V^b=(\widetilde V_1^b,\ldots,\widetilde V_H^b)$.  By the mixture decomposition, we have $Q_i^{b,v}=p_i^vC_i^v+(1-p_i^v)B_i^{b,v}$, where $\widetilde Q^b=\operatorname{Law}(\widetilde V^b)$, and thus each released output $R_i^b$ has the same conditional distribution as in the original interaction. Thus, by induction over rounds, dropping the $W$-coordinates recovers the actual transcript distribution of Algorithm~\ref{alg:tct_rdp_filter_full}.

For the augmented execution, define the filtrations $\mathcal F_{i-1}:=\sigma(\widetilde V_{<i}^b),$ $\mathcal F_i^W:=\mathcal F_{i-1}\vee\sigma(W_i^b),$ and $\mathcal F_i:=\mathcal F_i^W\vee\sigma(R_i^b).$ In other words, $\mathcal F_{i-1}$ represents the augmented history through round $i-1$, $\mathcal F_i^W$ additionally includes the branch-information microstep of round $i$, and $\mathcal F_i$ includes the round-$i$ output as well.
We emphasize that query choice (TCT or non-TCT) and pre-round filter state are measurable with respect to $\mathcal F_{i-1}$. Since the simulation uses fresh conditional randomness, the current output distribution, given the augmented history and branch information, depends on the past only through the released prefix $v$ and the current branch. In particular, on an admitted private TCT branch, $\Pr_b[R_i^b\in\top_i\mid\mathcal F_i^W]=B_i^{b,V_{<i}^b}(\top_i) \ge q.$
Thus, even with adaptively chosen mechanisms and interleaved non-TCT queries, each private TCT draw has conditional hit probability at least $q$.

\paragraph{Anytime-valid good event $\mathcal{G}_\infty$}
For each round $0\le i\le H$, we define the cumulative number of private TCT calls in the augmented interaction as $P_i =\sum_{s=1}^i \mathbf 1\{s<\sigma, t_s=\mathrm{TCT}, Y_s^b=0\}$ with the convention of $P_0=0.$
In particular, $P_i$ includes the call at round $i$ whenever that round is an admitted private TCT call.

Since the interaction has a finite horizon and may halt before reaching every target-hit count, we introduce an artificial continuation solely for the analysis purpose. Specifically, after the actual execution and its padding through round $H$, we append an infinite sequence of independent private TCT draws with i.i.d. $\operatorname{Ber}(q)$ hit indicators. These artificial draws do not release any outputs and do not contribute to the privacy cost of the actual interaction. From now on, we let $N_k$ denote the number of private TCT draws needed to reach the $k$-th target hit in this extended process, including the hit-producing draw if it is private. Hits from public branches during the actual execution also count toward the target-hit total. We suppress the dependence of $N_k$ on the dataset $b$ and horizon $H$ for simplicity.

By construction, every private draw in the extended process is well-defined, and its selection is determined before its output is generated. Moreover, its conditional hit probability is at least $q$ for actual private TCT draws and exactly $q$ for artificial  draws in the extended process. Therefore, the adaptive domination and anytime-valid results from \S\ref{subsec:adaptive_stopping} apply.

In particular, Lemma~\ref{lemma:adaptive_domination} provides a pathwise coupling with an i.i.d. $\operatorname{Ber}(q)$ sequence, under which $N_k$ is bounded by the number of Bernoulli trials needed to obtain $k$ successes, simultaneously for all $k\ge1$. The anytime schedule $(T_k)_{k\ge1}$ is therefore chosen such that $\Pr_b[\mathcal G_\infty^c]\le\delta_\infty$, where $\mathcal G_\infty=\{\forall k\ge1:N_k\le T_k\}$, for $b\in\{0,1\}$.
We emphasize that this is the same deterministic schedule used by the observable filter. The artificial continuation is used only to define the counting process and establish the high-probability event $\mathcal G_\infty$.

\paragraph{Stopped augmented interaction construction.}
Note that the actual filter cannot observe the private-branch count $P_i$, since the branch indicators are hidden. For the proof, however, we can use these indicators to construct a stopped interaction that enforces the TCT reservation on every execution, following the same strategy as in Lemma~\ref{lem:privacy_transfer_truncation}. 

Specifically, we define the \emph{proof-only clipping time}
\begin{align*}
\kappa:=\inf\{i\in\{1,\ldots,H\}:  i<\sigma,\ t_i=\mathrm{TCT},\ Y_i^b=0,\ P_i>T_{h_{i-1}+1} \},
\end{align*}
with the convention $\inf\emptyset:=\infty$. In other words, $\kappa$ is the first admitted private TCT round at which the cumulative number of private calls would exceed the reservation $T_{h_{i-1}+1}$. Equivalently, the clipping condition on such a round is $P_{i-1}+1>T_{h_{i-1}+1}$. We emphasize that $\kappa$ is not a stopping rule used by the actual algorithm, but rather a proof-only rule that detects when the hidden private-call count exceeds the reservation.

We emphasize that this condition can be checked immediately after the branch-information microstep, before the private output is sampled. Hence, $\kappa$ is a stopping time with respect to the filtration $(\mathcal F_i^W)_{i=1}^H$, although it is used only in the proof and is not observable to the actual filter.

Let $\theta=\min\{\kappa,\sigma,H+1\}$ and $\bot_{\mathrm{aug}}=(w_\bot,\bot_{\mathrm{halt}}),$ and define the stopped augmented transcript by
\begin{align*}
\widetilde V_i^{b,\star}=
\begin{cases}
\widetilde V_i^b,&i<\theta,\\
\bot_{\mathrm{aug}},&i\ge\theta,
\end{cases}
\qquad 1\le i\le H.
\end{align*}
Similarly, we write $\widetilde V_i^{b,\star}=(W_i^{b,\star},R_i^{b,\star})$, and define
we further define $\widetilde V^{b,\star}=(\widetilde V_1^{b,\star},\ldots,\widetilde V_H^{b,\star})$, whose law is denoted as $\widetilde Q^{b,\star}=\operatorname{Law}(\widetilde V^{b,\star}).$
By construction, the original augmented transcript and the stopped witness agree before round-$\theta$. If $\theta=\sigma$, both interactions use the same halt padding, while if $\theta=H+1$, the entire transcript is retained.

Equivalently, the stopped witness can be generated online as follows. At each round, it first applies the observable filter. If the query is admitted, it generates the branch-information microstep. If the round takes the private TCT branch and executing that branch would exceed the reservation, this stopped augmented interaction halts immediately, outputting $\bot_{\mathrm{aug}}$ without sampling the private output. Otherwise, it proceeds with the output microstep and updates its state. After halting, both transcript coordinates are padded with their dummy values.

This sequential construction has the same law as the coupled stopped transcript defined above. Indeed, clipping can occur only on a private TCT round, where $W_i^b=w_\bot$. Thus, replacing that round's output with $\bot_{\mathrm{aug}}$ leaves the branch-information coordinate unchanged. As in the stopped-witness argument of Lemma~\ref{lem:privacy_transfer_truncation}, this construction allows us to compare the stopped and original interactions through a coupling. In particular, the anytime-valid counting bound ensures that clipping occurs only when the good event $\mathcal G_\infty$ fails, so the two augmented transcripts agree with probability at least $1-\delta_\infty$ under either neighboring dataset, as formalized in the following lemma.

\begin{lemma}[Agreement with the stopped transcript]
\label{lem:tct_rdp_filter_agreement}
For each $b\in\{0,1\}$, the original augmented transcript and the stopped augmented transcript satisfy
\begin{align*}
\Pr_b[\widetilde V^b\ne\widetilde V^{b,\star}] \le\Pr_b[\kappa\le H] \le\delta_\infty.
\end{align*}
\end{lemma}

\begin{proof}
Fix an arbitrary admitted private TCT round $i<\sigma$. Since the interaction has observed $h_{i-1}$ target hits before this round, the current private call occurs before or at the $(h_{i-1}+1)$-th target hit. By the construction of the extended process, this remains true even if the next target hit occurs only during the artificial continuation. Therefore, $P_i\le N_{h_{i-1}+1}.$

Note that, on the good event $\mathcal G_\infty$, we have $P_i \le N_{h_{i-1}+1} \le T_{h_{i-1}+1}$, so no admitted private TCT round can exceed its reservation on $\mathcal G_\infty$, so the proof-only clipping time cannot occur within the horizon, i.e., $\{\kappa\le H\}\subseteq\mathcal G_\infty^c.$ Therefore, we have $\Pr_b[\kappa\le H]\le\delta_\infty$.

Finally, if $\kappa>H$, the stopped witness either halts together with the original interaction at $\sigma$, using identical padding, or retains all outputs through round $H$. In either case, the two augmented transcripts agree. Hence, $\{\widetilde V^b\ne\widetilde V^{b,\star}\}\subseteq\{\kappa\le H\} \subseteq G_\infty^c$, which concludes the proof.
\end{proof}

\paragraph{Pure RDP analysis of the stopped augmented interactions.}
The agreement lemma above controls the probability that the stopped witness differs from the actual transcript. We now show the privacy guarantee (in pure RDP) for the stopped augmented interactions. 

Similar to the (non-stopped) augmented case, we define the filtrations $\mathcal F_{i-1}^{\star}=\sigma(\widetilde V_{<i}^{b,\star}),$ $\mathcal F_i^{W,\star}=\mathcal F_{i-1}^{\star}\vee\sigma(W_i^{b,\star}),$ and $\mathcal F_i^{\star}=\mathcal F_i^{W,\star}\vee\sigma(R_i^{b,\star}).$ As before, these represent the information available before round $i$, after its branch-information microstep, and after its output microstep, respectively.

For a fixed stopped prefix $\widetilde v_{<i}^{\star}$ and branch information $w_i^\star$, we define the privacy charge of the output microstep as
\begin{align*}
\rho_i(\widetilde v_{<i}^{\star},w_i^\star)=
\begin{cases}
0,&\text{if the output is suppressed or the branch is public},\\
\rho,&\text{for an admitted private TCT output},\\
\varepsilon_i'(v),&\text{for an admitted non-TCT output},
\end{cases}
\end{align*}
where $v$ is  obtained by dropping the $W$-coordinates from $\widetilde v_{<i}^{\star}$,  i.e., the actual released transcript.

The key observation is that this charge is determined before the output is sampled. Indeed, the query choice and whether the witness is still active are determined by the stopped prefix, while any clipping decision is determined after the branch-indicator microstep. Thus, $\rho_i^\star=\rho_i(\widetilde V_{<i}^{b,\star},W_i^{b,\star})$ is measurable with respect to $\mathcal F_i^{W,\star}$, and the branch-information microstep itself incurs zero privacy cost.

Let $K_i^{W,b,\star}(\cdot\mid\widetilde v)$ and $K_i^{R,b,\star}(\cdot\mid\widetilde v,w)$ denote the conditional kernels at the same fixed augmented prefix under both neighboring datasets, of the two microsteps in the stopped augmented transcript,  respectively. The following bounds hold for every admissible prefix and therefore almost surely under either stopped execution.

\begin{lemma}[Per-microstep RDP bounds]
\label{lem:per_microstep_renyi_moment}
For every round $i$ and every admissible stopped prefix $\widetilde v$, the branch-indicator kernels are identical under the two neighboring datasets, i.e., $K_i^{W,0,\star}(\cdot\mid\widetilde v)=K_i^{W,1,\star}(\cdot\mid\widetilde v).$
Consequently, the branch-indicator microstep incurs zero RDP cost.

Moreover, for every admissible pair $(\widetilde v,w)$, the output-microstep kernels satisfy 
\begin{align*}
    D_\alpha\left(K_i^{R,0,\star}(\cdot\mid\widetilde v,w) \| K_i^{R,1,\star}(\cdot\mid\widetilde v,w)\right) \le\rho_i(\widetilde v,w) \\
    D_\alpha\left(K_i^{R,1,\star}(\cdot\mid\widetilde v,w) \| K_i^{R,0,\star}(\cdot\mid\widetilde v,w)\right) \le\rho_i(\widetilde v,w)
\end{align*}
\end{lemma}
\begin{proof}
For the branch-indicator microstep, we consider the following cases. If the witness has already halted, the observable filter rejects the query, or the round is non-TCT, the branch-indicator kernel is the point mass $\delta_{w_\bot}$ under both datasets.
Otherwise, on an admitted TCT round with released prefix $v$, the branch-indicator kernel is $p_i^v(\delta_1\otimes C_i^v) +(1-p_i^v)\delta_{w_\bot},$ where $\delta_1\otimes C_i^v$ denotes the distribution of $(1,X)$ for $X\sim C_i^v$. Since $p_i^v$ and $C_i^v$ are shared across the two datasets, this kernel is identical under $D^0$ and $D^1$ as well. Moreover, a reservation overrun can only occur on a private TCT branch, where $W_i^b=w_\bot$, so clipping does not change the branch-information kernel. Thus, the two kernels coincide in all cases, giving zero RDP cost.

For the output microstep, we consider the following cases. If the output is suppressed, both output kernels are $\delta_{\bot_{\mathrm{halt}}}$. Similarly, on a public TCT branch with $w=(1,c)$, both kernels are $\delta_c$. In either case, the output distributions are identical and the RDP cost is zero.

On an admitted private TCT branch, the output kernels are $B_i^{0,v}$ and $B_i^{1,v}$. By the generalized $q$-target decomposition, they satisfy $D_\alpha(B_i^{0,v}\| B_i^{1,v})\le\rho$ and $D_\alpha(B_i^{1,v}\| B_i^{0,v})\le\rho$.

Finally, on an admitted non-TCT round, the output kernels are $Q_i^{0,v}$ and $Q_i^{1,v}$, which satisfy $D_\alpha(Q_i^{0,v}\| Q_i^{1,v}) \le\varepsilon_i'(v)$ and $D_\alpha(Q_i^{1,v}\| Q_i^{0,v}) \le\varepsilon_i'(v)$ by the RDP guarantee of the non-TCT queries.

Above all, the RDP cost of the output microstep is bounded by $\rho_i(\widetilde v,w)$, by the definition of $\rho_i$, which concludes the proof.
\end{proof}

The preceding lemma shows that each microstep incurs a privacy charge determined before its output is generated, so the privacy cost of round $i$ is bounded by $\rho_i^\star=\rho_i(\widetilde V_{<i}^{b,\star},W_i^{b,\star})$. We now show that their cumulative charge never exceeds $\varepsilon_{\mathrm{RDP}}$ in the stopped
augmented interaction. The proof-only clipping rule prevents the stopped transcript from releasing a private TCT output that would exceed the current reservation. Additionally, the observable filter ensures that, at every admitted round, the pre-round reservation together with the non-TCT charges incurred through that round is at most $\varepsilon_{\mathrm{RDP}}$.

the proof-only clipping time $\kappa$ prevents the actual number of private TCT calls from exceeding the reserved count $T_{h+1}$, while the observable halt time $\sigma$ ensures that this reservation, together with the accumulated non-TCT charges, stays within $\varepsilon_{\mathrm{RDP}}$. Together, these rules guarantee that the total privacy charge of the stopped witness never exceeds the budget.

\begin{lemma}[Pathwise accounting bound]
\label{lem:tct_rdp_filter_pathwise_accounting}
For every execution of the stopped augmented interaction, the cumulative privacy charge satisfies $\sum_{i=1}^H\rho_i^\star \le\varepsilon_{\mathrm{RDP}}.$
\end{lemma}

\begin{proof}
If $\theta=1$, the stopped interaction halts before releasing any output, so the total charge is zero. Hence, it suffices to show the claim for $\theta\ge2$.

Let $m_\star=\#\{i<\theta:t_i=\mathrm{TCT},Y_i^b=0\}$ denote the number of private TCT outputs released by the stopped transcript. Since the transcript agrees with the original augmented interaction before $\theta$, its cumulative privacy charge is precisely
\begin{align*}
\sum_{i=1}^H\rho_i^\star =m_\star\rho+S_{\theta-1},
\end{align*}
where $S_{\theta-1}$ is the accumulated non-TCT charge.

We first show that the number of released private outputs is bounded by the reservation at the last admitted round, i.e., $m_\star\le T_{h_{\theta-2}+1}.$
Note that this is trivial when $m_\star=0$. Otherwise, let $j<\theta$ be the last round in which the transcript releases a private TCT output. Since $j<\theta\le\kappa$, the clipping condition has not been triggered at round $j$, and thus, we have
\begin{align*}
m_\star=P_j \le T_{h_{j-1}+1} \le T_{h_{\theta-2}+1},
\end{align*}
where the last inequality follows from $j\le\theta-1$, the nondecreasing hit count, and the monotonicity of schedule $(T_k)_{k\ge1}$.

Since round $\theta-1$ was admitted by the observable filter, by the filter invariant, we have $T_{h_{\theta-2}+1}\rho+S_{\theta-1} \le\varepsilon_{\mathrm{RDP}}.$ Hence, combining it with the bound on $m_\star$ yields
\begin{align*}
\sum_{i=1}^H\rho_i^\star
&=m_\star\rho+S_{\theta-1}\\
&\le T_{h_{\theta-2}+1}\rho+S_{\theta-1}\\
&\le\varepsilon_{\mathrm{RDP}}.
\end{align*}
\end{proof}

Finally, we can combine the per-microstep Renyi-moment bounds with the pathwise accounting bound to establish a pure RDP guarantee for the stopped augmented interaction.

\begin{proposition}[Pure RDP guarantee for the stopped augmented interactions]
\label{prop:stopped_augmented_exact_rdp}
Under the setup above, the stopped augmented transcript satisfies
\begin{align*}
D_\alpha(\widetilde Q^{0,\star}\Vert\widetilde Q^{1,\star}) \le\varepsilon_{\mathrm{RDP}} \text{ and }
D_\alpha(\widetilde Q^{1,\star}\Vert\widetilde Q^{0,\star}) \le\varepsilon_{\mathrm{RDP}}
\end{align*}
\end{proposition}
\begin{proof}
By Lemma~\ref{lem:per_microstep_renyi_moment}, the branch-information microstep incurs zero RDP cost, while the output microstep of round $i$ incurs at most $\rho_i^\star$, which is determined before its output is generated.

Applying the nested-integral peel argument of \citet[Theorem~1]{lecuyer2021practical} to these microsteps, we have $\E_1^\star[f^\alpha\exp(-(\alpha-1)\sum_{i=1}^H\rho_i^\star)]\le1,$ where $f=d\widetilde Q^{0,\star}/d\widetilde Q^{1,\star}$ is the likelihood ratio of the stopped augmented transcripts.
By Lemma~\ref{lem:tct_rdp_filter_pathwise_accounting}, the cumulative charge satisfies $\sum_{i=1}^H\rho_i^\star\le\varepsilon_{\mathrm{RDP}}$ on every execution. Therefore,
\begin{align*}
e^{(\alpha-1)D_\alpha(\widetilde Q^{0,\star}\|\widetilde Q^{1,\star})}=\E_1^\star[f^\alpha]
\le e^{(\alpha-1)\varepsilon_{\mathrm{RDP}}}
\E_1^\star[ f^\alpha e^{-(\alpha-1)\sum_{i=1}^H\rho_i^\star}]
\le e^{(\alpha-1)\varepsilon_{\mathrm{RDP}}}.
\end{align*}
The converse follows by a completely symmetric argument.
\end{proof}

Having established the RDP guarantee for the stopped witness, we now transfer it to the original interaction. The key ingredients are the RDP bound above and the high-probability agreement between the stopped and original augmented transcripts, along with a simple post-processing.

\subsection{Proof of Theorem~\ref{thm:tct_rdp_filter}}
\begin{theorem}[Formal version of Theorem~\ref{thm:tct_rdp_filter}]
\label{thm:formal_tct_rdp_filter}
Under the setup above, for every adaptive adversary and every finite horizon $H$, Algorithm~\ref{alg:tct_rdp_filter_full} satisfies $\delta_\infty$-approximate $(\alpha,\varepsilon_{\mathrm{RDP}})$-RDP.
\end{theorem}
\begin{proof}
Fix an arbitrary neighboring dataset $(D^0,D^1)$. By Proposition~\ref{prop:stopped_augmented_exact_rdp}, the stopped augmented transcripts satisfy $D_\alpha(\widetilde Q^{0,\star}\Vert\widetilde Q^{1,\star})\le\varepsilon_{\mathrm{RDP}}$ and $D_\alpha(\widetilde Q^{1,\star}\Vert\widetilde Q^{0,\star})\le\varepsilon_{\mathrm{RDP}}.$
Moreover, Lemma~\ref{lem:tct_rdp_filter_agreement} shows that, $\Pr_b[\widetilde V^b\ne\widetilde V^{b,\star}]\le\delta_\infty,$ for $b\in\{0,1\}$.

Next, it suffices to relate the above to the original released transcripts. We define the following deterministic post-proecessing, which drops the $W$-coordinates,
\begin{align*}
\operatorname{dropW}((w_1,r_1),\ldots,(w_H,r_H))=(r_1,\ldots,r_H),
\end{align*}
and let $V^{b,\star}=\operatorname{dropW}(\widetilde V^{b,\star})$ with law $Q^{b,\star}
=\operatorname{Law}(V^{b,\star})$. Thus, the original transcript is realized as $V^b=\operatorname{dropW}(\widetilde V^b)$.

By DPI, we have $D_\alpha(Q^{0,\star}\| Q^{1,\star}) \le D_\alpha( \widetilde Q^{0,\star}\|\widetilde Q^{1,\star})\le\varepsilon_{\mathrm{RDP}}.$
Furthermore, since the post-processing is a deterministic projection, we have $\Pr_b[V^b\ne V^{b,\star}]\le\Pr_b[\widetilde V^b\ne\widetilde V^{b,\star}]\le\delta_\infty,$ for $b\in\{0,1\}.$ 

Since the choice of datasets are arbitrary, Algorithm~\ref{alg:tct_rdp_filter_full} satisfies $\delta_\infty$-approximate $(\alpha,\varepsilon_{\mathrm{RDP}})$-RDP guarantee.
\end{proof}

\section{Individual RDP Filter for Adaptive TCT (\S\ref{sec:individual-rdp-filter})}
\label{app:individual_rdp_tct_proof}

We now lift the global RDP filter of \S\ref{subsec:rdp_filter} to an individual RDP filter \citep{feldman2021individual}. The key idea is to track privacy separately for each individual record, accounting only for rounds in which that individual can affect the output. We first formalize this notion of activity and extend the earlier TCT  framework to active rounds, then use these results to establish individual privacy guarantees.

Throughout this section, datasets are finite sets of distinct records $U \in \mathcal{X}^*$. For a record $x \in \mathcal{X}$, the deletion pairs \emph{pinned to $x$} are
\begin{align*}
\mathcal{S}(x) := \{(U, U^{-x}) : U \in \mathcal{X}^*, x \in U\},
\text{ where }
U^{-x} := U \setminus \{x\},
\end{align*}
and $\mathcal{S}(x, n)$ denotes the restriction of $\mathcal{S}(x)$ to $|U| \le n$, i.e., $\mathcal{S}(x, n) := \{(U, U^{-x}):x \in U, |U| \leq n\}.$

Since record removal is an asymmetric relation, individual guarantees are stated in the symmetrized Renyi divergence: for probability measures $\mu,\nu$, we define
\begin{equation}
D_\alpha^{\leftrightarrow}(\mu\Vert\nu) :=\max\{D_\alpha(\mu\Vert\nu),D_\alpha(\nu\Vert\mu)\}.
\label{eq:renyi-set-up}
\end{equation}
We assume standard Borel spaces and the same measurability conditions as in \S\ref{app:rdp_filter_proof}.
With this notation in place, we lift the approximate RDP definition to the individual level. Here, we use the following individual analog of Definition~\ref{def:failure_form_rdp}.
\begin{definition}[$\delta_x$-approximate individual RDP]
\label{def:individual_failure_rdp}
Fix $x\in\mathcal X$, $\alpha>1$, $\varepsilon_x\ge0$, and $\delta_x\in[0,1]$. A randomized algorithm $\mathcal M$ satisfies \emph{$\delta_x$-approximate $(\alpha,\varepsilon_x)$-individual RDP for $x$} if, for every $(U,U^{-x})\in\mathcal S(x)$, there exist $Q^{0,\star},Q^{1,\star}$ on a common transcript space such that $D_\alpha^{\leftrightarrow}(Q^{0,\star}\Vert Q^{1,\star})\le\varepsilon_x$ and that $\Pr_b[V^b\ne V^{b,\star}]\le\delta_x,$ 
where $\operatorname{Law}(V^b)=\operatorname{Law}(\mathcal M(D^b))$, $\operatorname{Law}(V^{b,\star})=Q^{b,\star}$,  $D^0=U$ and $D^1=U^{-x}$, for each $b\in\{0,1\}$.
\end{definition}

\paragraph{Active set and individual accounting.}
As mentioned above, individual privacy accounting attributes each round's privacy cost to records whose removal may affect its output distribution. This allows us to restrict TCT counting and privacy charges to rounds in which a given record participates.

We now formalize this notion of activity. At a fixed released prefix $v_{<i}$, let $\mathcal M_i^{v_{<i}}$ denote the mechanism selected by the adversary, and write $Q_i^{v_{<i}}(U):=\operatorname{Law}(\mathcal M_i^{v_{<i}}(U))$ for its output distribution on dataset $U$. A record $x$ is \emph{active} if removing it can change the selected mechanism's output law for some dataset containing $x$. We emphasize that the comparisons are made at the same fixed prefix under both neighboring datasets.

\begin{definition}[Active indicator and active set]
\label{def:at-risk-users}
For each round $i$, prefix $v_{<i}$, and record $x\in\mathcal X$, define
\begin{align*}
\gamma_i^{v_{<i}}(x):=\mathbf 1\{ \exists (U,U^{-x})\in\mathcal S(x): Q_i^{v_{<i}}(U)\ne Q_i^{v_{<i}}(U^{-x})\}.
\end{align*}
For a dataset $D$, the active set in round $i$ is $\mathcal A_i^{v_{<i}}(D):=\{x\in D:\gamma_i^{v_{<i}}(x)=1\}.$
\end{definition}

Thus, if $\gamma_i^{v_{<i}}(x)=0$, the selected mechanism has identical output laws for every pair in $\mathcal S(x)$, so its individual privacy cost for $x$ is zero at this prefix. On the other hand, $\gamma_i^{v_{<i}}(x)=1$ means that removing $x$ changes the output distribution for at least one neighboring pair, but not necessarily for every pair. Thus, activity provides a conservative criterion for individual privacy accounting. We emphasize that the active set is used internally by the filter and is not released.

\begin{remark}[Deletion stability of activity]
\label{remark:deletion-stability}
Fix $i$ and a common prefix $v_{<i}$, and write
$\mathcal A_i^{v_{<i}}:=\{z\in\mathcal X:\gamma_i^{v_{<i}}(z)=1\}$. Since $\mathcal A_i^{v_{<i}}(D)=D\cap\mathcal A_i^{v_{<i}}$, for every $x\in D$,
\begin{align*}
\mathcal A_i^{v_{<i}}(D^{-x})=(D\setminus\{x\})\cap\mathcal A_i^{v_{<i}}=\mathcal A_i^{v_{<i}}(D)\setminus\{x\}.
\end{align*}
Thus, deleting $x$ does not change the activity of any other record at the same prefix.
This stability is important for the individual filter later, which removes records that have exhausted their privacy budgets while continuing to process the remaining records. If deleting $x$ could change whether another record $y$ is active, then $y$ might be removed in one execution but retained in the other, causing the resulting datasets to differ by more than $x$, i.e. not neighbors anymore. Our definition of activity prevents this issue: at a common prefix, deleting $x$ does not change any other record's activity status. Together with the consistency of accounting states and admission decisions established later, this ensures that the retained execution datasets are either identical or differ only by $x$.
\end{remark}

Similar to \S\ref{app:rdp_filter_proof}, for a interleaving non-TCT round, the filter uses a predictable individual RDP bound $\varepsilon_i^{(x)}(v_{<i})\ge0$ such that, for every $(U,U^{-x})\in\mathcal S(x)$, $D_\alpha^{\leftrightarrow}(Q_i^{v_{<i}}(U)\|Q_i^{v_{<i}}(U^{-x})) \le\varepsilon_i^{(x)}(v_{<i}).$
For TCT rounds, the private-branch RDP cost is bounded in advance, but the realized branch is not observable to the filter. The corresponding charge becomes predictable in the proof-only augmented simulation, after the branch is revealed but before the output is sampled. The actual filter instead uses observable target hits and an anytime bound to reserve for private calls, while separately tracking non-TCT charges and per-record admission decisions, exactly the same as in \S\ref{app:rdp_filter_proof}.

\subsection{Individual TCT}
\label{subsec:individual-tct}
As in the global analysis, the argument keeps track of the relevant private calls and lower-bounds their conditional target-hit probabilities by $q$. The new ingredient is a predictable activity mask mentioned above. 

\paragraph{Individual mixture decompositions.}
Fix $x\in\mathcal X$, $(D^0,D^1)=(U,U^{-x})\in\mathcal S(x)$, and $q\in(0,1]$. At each common released prefix $v_{<i}$, let $Q_i^{b,v_{<i},(x)}=\operatorname{Law}(\mathcal M_i^{v_{<i}}(D^b))$ for $\qquad b\in\{0,1\}$, where $D^0=U$ and $D^1=U^{-x}$.
On an $x$-active TCT round, given a generalized $q$-target target $\top_i^{v_{<i}}$ with the individual RDP bound, we have
\begin{align*}
Q_i^{b,v_{<i},(x)}=p_i^{v_{<i},(x)}C_i^{v_{<i},(x)} +(1-p_i^{v_{<i},(x)})B_i^{b,v_{<i},(x)},
\end{align*}
with $\min_{b\in\{0,1\}}B_i^{b,v_{<i},(x)}(\top_i^{v_{<i}})\ge q$ and $D_\alpha^{\leftrightarrow}(B_i^{0,v_{<i},(x)}\| B_i^{1,v_{<i},(x)})\le\varepsilon_i^{(x)}(v_{<i}).$

We can similarly define a proof-only augmented transcript as before using these decompositions. Specifically, on each active round, conditional on the released prefix, first sample the branch indicator $Y_i^{(x),b}\sim\operatorname{Ber}(p_i^{V_{<i}^b,(x)})$, and then sample $R_i^b$ from the public branch if $Y_i^{(x),b}=1$, or from the corresponding private branch otherwise. On inactive rounds, we just sample from the common branch and set $Y_i^{(x),b}=1$. Dropping the branch indicators recovers the original released transcript law. Similarly, we write $\Pr_b$ for probability under this augmented execution on $D^b$, including any auxiliary randomness introduced below.

\paragraph{Private-call count and anytime-valid bound for individual TCT.}

Fix a finite horizon $H\ge1$ and pad any earlier halt with inactive rounds as in \S\ref{app:rdp_filter_proof}. For each actual, non-padded round $i\le H$, define
\begin{align*}
A_i^{(x),b}:=\gamma_i^{V_{<i}^b}(x) \text{ and } Z_i^b:=\mathbf1\{R_i^b\in\top_i^{V_{<i}^b}\}.
\end{align*}
We emphasize that $A_i^{(x),b}$ indicates whether $x$ is active, while $Z_i^b$ indicates whether the released output hits the target. Unlike the latent branch indicator $Y_i^{(x),b}$, the target-hit indicator $Z_i^b$ is observable. 

For padded rounds (i.e., early halts) within the horizon, we set $A_i^{(x),b}=Z_i^b=0$ and $Y_i^{(x),b}=1$. To ensure that all hitting times are well-defined, we append artificial trials after round $H$, as in \S\ref{app:rdp_filter_proof}, where each artificial trial has $A_i^{(x),b}=1$, $Y_i^{(x),b}=0$, and an independent $Z_i^b\sim\operatorname{Ber}(q)$, which releases no outputs and incurs no privacy cost.

For $t\ge0$, we define the cumulative active-hit and private-call counts as $h_t^{(x),b}:=\sum_{i=1}^t A_i^{(x),b}Z_i^b$ and $P_t^{(x),b}:=\sum_{i=1}^t A_i^{(x),b}(1-Y_i^{(x),b}),$ respectively. For $k\ge1$, let $\tau_k^{(x),b}:=\inf\{t\ge1:h_t^{(x),b}\ge k\}$ and $N_k^{(x),b}:=P_{\tau_k^{(x),b}}^{(x),b}$ denote the round of the $k$-th active target hit and the number of active private calls through that hit, respectively. Since $q>0$, the artificial extended process ensures that $\tau_k^{(x),b}<\infty$ almost surely for every $k$. We suppress the dependence of these counts on $H$.
If the $k$-th active hit occurs by round $H$, then $N_k^{(x),b}$ counts only actual active private calls; otherwise, it also includes the artificial calls needed to reach that hit. In particular, for every actual round $i\le H$, we have $P_i^{(x),b}\le N_{h_{i-1}^{(x),b}+1}^{(x),b}.$
As in \S\ref{app:rdp_filter_proof}, this inequality relates the realized private-call count to the filter's look-ahead reservation. 
The following results extend the arguments in \S\ref{app:tct_proofs} and~\ref{app:rdp_filter_proof} to the $x$-active subsequence.

\begin{lemma}[Pathwise domination on the $x$-active subsequence]
\label{lem:individual-pathwise-domination}
Under the setup above, fix $b\in\{0,1\}$. Let $i_0^{(x),b}=0$ and define
\begin{align*}
i_\ell^{(x),b}:=\inf\{i>i_{\ell-1}^{(x),b}:A_i^{(x),b}=1,\ Y_i^{(x),b}=0\} \text{ and }
\widetilde Z_\ell^{(x),b}:=Z_{i_\ell^{(x),b}}^b.
\end{align*}
The augmented probability space can be extended to carry a sequence of i.i.d. variables $W_\ell^{(x),b}\sim\operatorname{Ber}(q)$ such that, almost surely, simultaneously for all $m\ge1$,
\begin{align*}
\sum_{\ell=1}^m\widetilde Z_\ell^{(x),b}
\ge\sum_{\ell=1}^m W_\ell^{(x),b}.
\end{align*}
Consequently, under the same coupling, simultaneously for all $k\ge1$,
\begin{align*}
N_k^{(x),b}\le\widetilde N_k^{(x),b} \text{ and } \widetilde N_k^{(x),b}:=\inf\{m\ge1: \sum_{\ell=1}^m W_\ell^{(x),b}\ge k\}.
\end{align*}
In particular, $N_k^{(x),b}\preceq \operatorname{NegBinom}(k,q)$.
\end{lemma}

\begin{proof}
Fix $b$ and suppress the superscripts $(x),b$. We apply the Bernoulli coupling argument of Lemma~\ref{lemma:adaptive_domination} to the selected active private calls.

Let $\mathcal H_\ell$ denote the augmented history immediately before sampling the output of the $\ell$-th selected private call, which includes the selected round $i_\ell$, its mechanism and target, and the branch information $A_{i_\ell}=1$ and $Y_{i_\ell}=0$, but not the current output. On an actual selected round, the conditional target-hit probability satisfies $r_\ell:=\Pr[\widetilde Z_\ell=1\mid\mathcal H_\ell]=B_{i_\ell}(\top_{i_\ell})\ge q,$ where we drop the pair and prefix superscripts. On artificial trials, $r_\ell=q$ by construction. Since the activity mask is determined before the output is sampled, selecting these rounds does not impose any additional condition on the current output.

Similar to Lemma~\ref{lemma:adaptive_domination}, to construct the coupling without changing the augmented interaction, we introduce independent $U_\ell\sim\operatorname{Uniform}[0,1]$ and define $W_\ell:=\widetilde Z_\ell\mathbf1\{U_\ell\le q/r_\ell\}.$ Then $W_\ell\le\widetilde Z_\ell$ and $\Pr[W_\ell=1|\mathcal H_\ell\vee\sigma(U_1,\ldots,U_{\ell-1})]=q.$
Since this conditioning history contains the preceding $W$-variables, the sequence $(W_\ell)_{\ell\ge1}$ is i.i.d. $\operatorname{Ber}(q)$. Thus, the claimed domination holds simultaneously for all $m$.

For any $k\ge1$, let $m=\widetilde N_k$. By round $i_m$, the selected private calls have produced at least $k$ active target hits, while public-branch hits can only increase this count. Therefore, $\tau_k\le i_m$, and thus, $N_k=P_{\tau_k}\le P_{i_m}=m=\widetilde N_k.$ The same coupling establishes this inequality simultaneously for all $k$, using the exact same argument as in Lemma~\ref{lemma:adaptive_domination}.
\end{proof}

We now combine this with the stopped-interaction RDP argument of \S\ref{app:tct_proofs}. As before, the stopped interaction satisfies RDP unconditionally, while its disagreement probability with the actual interaction is controlled by the private-call count tail.

\begin{lemma}[Meta privacy lemma for individual TCT]
\label{lem:individual-tct-meta-privacy}
Fix $x\in\mathcal X$, $\alpha>1$, $q\in(0,1]$, $\varepsilon^{(x)}\ge0$, and $\tau\ge1$. Suppose that, for every pair in $\mathcal S(x)$ and every common prefix, each $x$-active TCT round admits the generalized $q$-target decomposition above, with cost at most $\varepsilon^{(x)}$.

For all $n\in \mathbb{Z}^+$, TCT that stops upon its $\tau$-th $x$-active target hit satisfies $\delta_n$-approximate $(\alpha,n\varepsilon^{(x)})$-individual RDP for $x$, where $\delta_n=\Pr[\operatorname{Binom}(n,q)\le\tau-1],$
\end{lemma}
\begin{proof}
Fix a neighboring pair. As in \S\ref{app:rdp_filter_proof}, we construct a stopped augmented interaction that halts before the $(n+1)$-th $x$-active private output. Inactive rounds and public branches incur zero cost, while each retained active private call incurs at most $\varepsilon^{(x)}$. Thus, the stopped interaction has cumulative privacy charge at most $n\varepsilon^{(x)}$ on every execution. The adaptive RDP composition argument then gives an unconditional $(\alpha,n\varepsilon^{(x)})$-RDP guarantee in both directions.

Coupling the stopped and actual interactions using the same randomness until clipping, disagreement can occur only if more than $n$ active private calls are made. Hence, by Lemma~\ref{lem:individual-pathwise-domination}, for each $b\in\{0,1\}$, we have
\begin{align*}
\Pr_b[V^b\ne V^{b,\star}] \le\Pr_b[N_\tau^{(x),b}>n] \le\Pr_b[\widetilde N_\tau^{(x),b}>n]
=\Pr[\operatorname{Binom}(n,q)\le\tau-1]
=\delta_n.
\end{align*}
Dropping the augmentation concludes the proof.
\end{proof}

The simultaneous coupling also transfers the anytime schedules of \S\ref{app:adaptive_stopping_proofs}, without repeating the concentration argument.

\begin{lemma}[Anytime-bound transfer to individual TCT]
\label{lem:individual-boundary-transfer}
Under the setup of Lemma~\ref{lem:individual-pathwise-domination}, fix $x$, a neighboring pair, a world $b$, and a deterministic schedule $(T_k)_{k\ge1}$. Then
\begin{align*}
\Pr_b[\exists k\ge1:N_k^{(x),b}>T_k]
\le
\Pr_b[\exists k\ge1:\widetilde N_k^{(x),b}>T_k].
\end{align*}
Consequently, any anytime-valid schedule $(T_k)_{k\ge1}$ from Appendix~\ref{app:adaptive_stopping_proofs} with failure probability at most $\delta_\infty$ satisfies $\Pr_b[\mathcal G_\infty^{(x),b}] \ge1-\delta_\infty,$
where $\mathcal G_\infty^{(x),b}=\{N_k^{(x),b}\le T_k\text{ for all }k\ge1\}.$
\end{lemma}
\begin{proof}
By Lemma~\ref{lem:individual-pathwise-domination}, the same coupling satisfies $N_k^{(x),b}\le\widetilde N_k^{(x),b}$ simultaneously for all $k$. The claimed probability bounds follow immediately.
\end{proof}

We emphasize that Lemma~\ref{lem:individual-pathwise-domination} extends to any predictable selection of TCT rounds whose private outputs have conditional target-hit probability at least $q$. For the individual filter later, if we let $\chi_i^{(x),b}$ indicate that $x$ is live, active, and admitted, and let $t_i^b$ denote the round type, then we have 
\begin{align*}
A_i^{(x),b}:=\mathbf1\{t_i^b=\mathrm{TCT}\}\chi_i^{(x),b}.
\end{align*}
Importantly, participation is evaluated at the same fixed prefix under both neighboring datasets, using a counterfactual accounting state for $x$ in the execution on $U^{-x}$, where $x$ is absent. As shown below, the common-prefix argument also ensures that excluded TCT rounds have identical conditional output laws and therefore incur zero individual privacy cost.

\subsection{Individual filter setup and construction}
In this section, we lift the global RDP filter to individual RDP filter, via extending the look-ahead reservation of \S\ref{app:rdp_filter_proof} to individual accounting. Rather than halting the entire interaction, the filter maintains a separate budget for each individual and permanently removes individuals that can no longer be admitted. The main additional requirement is that these decisions preserve the deletion-neighbor relation at a common released prefix.

\paragraph{Setup.}
Fix $\alpha>1$, $q\in(0,1]$, $\delta_\infty\in(0,1)$, and a finite horizon $H\ge1$. Each record $z$ has a fixed individual RDP budget $\varepsilon_{\mathrm{RDP}}^{(z)}>0$ and private-branch charge $\rho^{(z)}>0$. Let $(T_k)_{k\ge0}$ be a deterministic, nonnegative, nondecreasing anytime-valid schedule from Lemma~\ref{lem:individual-boundary-transfer}, with $T_0=0$ and failure probability at most $\delta_\infty$.

As before, $V_{<i}=(R_1,\ldots,R_{i-1})$ denotes the released prefix. At each fixed prefix $v=v_{<i}$, the adversary selects a round type $t_i(v)\in\{\mathrm{TCT},\mathrm{non\text{-}TCT}\}$ and a mechanism $\mathcal M_i^v$. We write $Q_i^v(D):=\operatorname{Law}(\mathcal M_i^v(D))$, and we assume the followings, for every admissible prefix:
\begin{itemize}
    \item On a TCT round, the adversary supplies a target $\top_i^v$. For each active record $z$, the selected adversary admits the generalized $q$-target decomposition of \S\ref{subsec:individual-tct} on every deletion pair in $\mathcal S(z)$, with private-branch RDP cost at most $\rho^{(z)}$, which also applies to the filtered execution datasets defined below.
    \item On a non-TCT round, the adversary supplies a predictable nonnegative individual charge $\varepsilon_i^{\prime(z)}(v)$ satisfying $D_\alpha^{\leftrightarrow}(Q_i^v(D)\Vert Q_i^v(D^{-z}))\le\varepsilon_i^{\prime(z)}(v)$,
    for every $z$ and $(D,D^{-z})\in\mathcal S(z)$. Note that the charge may depend on the released prefix, but not on unreleased dataset information.
\end{itemize}
For consistency, we set $\varepsilon_i^{\prime(z)}=0$ on TCT rounds and $\top_i=\emptyset$ on non-TCT rounds as before. We suppress prefix dependence when clear and adopt the measurability and analyst-randomness conventions of \S\ref{app:rdp_filter_proof}.

\paragraph{Retained and execution datasets.}
For an input dataset $U$, we initialize the retained set as $L_0=U$. Before round $i$, the filter identifies the active records
\begin{align*}
\mathcal A_i:=\mathcal A_i^{V_{<i}}(L_{i-1}) =\{z\in L_{i-1}:\gamma_i^{V_{<i}}(z)=1\}.
\end{align*}
We emphasize that activity is evaluated for the selected mechanism before filtering, and only active records undergo the pre-round budget check. Let $\mathcal C_i\subseteq\mathcal A_i$ be those admitted, and define the retained execution dataset
\begin{align*}
\bar L_i:=(L_{i-1}\setminus\mathcal A_i)\cup\mathcal C_i.
\end{align*}
Thus, active records that fail admission are excluded before the query execution, while inactive retained records remain without charge.

On a TCT target hit, every admitted record attempts to reserve the next hit boundary. Any record that fails this post-hit check is retired after the current output is released. In other words, if we denote $\mathcal D_i^{\mathrm{post}}$ as these records, then $L_i=\bar L_i\setminus\mathcal D_i^{\mathrm{post}}$. We emphasize that retirement is permanent, even if the next query would be non-TCT. The retained sets, accounting states, and admission decisions remain internal. 

\paragraph{Per-record accounting state.}
For each $z\in U$, the filter maintains $F^{(z)}=(S^{(z)},h^{(z)},J^{(z)})$, initialize as $F_0^{(z)}=(0,0,0)$, where $S^{(z)}$ accumulates admitted non-TCT charges, $h^{(z)}$ counts attributed TCT hits, and $J^{(z)}$ indexes the last reserved hit boundary. Specifically, The reservation index $J^{(z)}\in\{h^{(z)},h^{(z)}+1\}$ distinguishes two different cases: $J^{(z)} =  h^{(z)}+1$ means that the interval through the next attributed hit is reserved, whereas $J^{(z)} =  h^{(z)}$ means that all private branches through the most recent attributed hit are covered but no further TCT interval has been reserved.

Unlike the global filter, which reserves $T_1\rho$ initially, the individual filter uses \emph{lazy registration}: it checks $T_1\rho^{(z)}$ can be reserved when $z$ is active on a proposed TCT round, before the query is executed. The index $J^{(z)}$ retains the last admitted reservation even after retirement. The accounting invariant, that we will show later, is
\begin{equation}
S_i^{(z)}+T_{J_i^{(z)}}\rho^{(z)} \le\varepsilon_{\mathrm{RDP}}^{(z)}.
\label{eq:idp_invariant}
\end{equation}

The following subroutines update their state $F=(s,h,j)$ in place and return a  \textbf{true} or \textbf{false}. A failed pre-round check leaves the state unchanged, and a failed post-hit check records the hit but retains the previously admitted reservation.

\begin{algorithm}[t]
\caption{\textsc{RegisterForTCT}: reserve the next target-hit boundary}
\label{alg:register_tct_rdp}
\begin{algorithmic}[1]
\Function{RegisterForTCT}{$z,F$}
    \If{$j=h+1$}
        \State \Return \textbf{true}
    \EndIf
    \If{$s+T_{h+1}\rho^{(z)}\le\varepsilon_{\mathrm{RDP}}^{(z)}$}
        \State $j\gets h+1$
        \State \Return \textbf{true}
    \EndIf
    \State \Return \textbf{false}
\EndFunction
\end{algorithmic}
\end{algorithm}

\begin{algorithm}[t]
\caption{\textsc{ChargeNonTCT}: admit a non-TCT charge}
\label{alg:charge_nontct_rdp}
\begin{algorithmic}[1]
\Function{ChargeNonTCT}{$z,F,\varepsilon'$}
    \If{$s+\varepsilon'+T_j\rho^{(z)}\le\varepsilon_{\mathrm{RDP}}^{(z)}$}
        \State $s\gets s+\varepsilon'$
        \State \Return \textbf{true}
    \EndIf
    \State \Return \textbf{false}
\EndFunction
\end{algorithmic}
\end{algorithm}

\begin{algorithm}[t]
\caption{\textsc{ChargeTargetHit}: record a hit and reserve the next boundary}
\label{alg:charge_hit_rdp}
\begin{algorithmic}[1]
\Require The incoming state satisfies $j=h+1$.
\Function{ChargeTargetHit}{$z,F$}
    \State $h\gets h+1$; $j\gets h$ \Comment{Keep the existing reservation}
    \If{$s+T_{h+1}\rho^{(z)}\le\varepsilon_{\mathrm{RDP}}^{(z)}$}
        \State $j\gets h+1$
        \State \Return \textbf{true}
    \EndIf
    \State \Return \textbf{false} \Comment{Retire $z$ after this release}
\EndFunction
\end{algorithmic}
\end{algorithm}

Algorithm~\ref{alg:filter_comp_individual_tct} combines these routines. For each record $z$, let $F_{i-1}^{(z)}$ denote its state before round $i$, $\bar F_i^{(z)}$ its state after admission but before output sampling, and $F_i^{(z)}$ its state after the round. The states that are not explicitly updated, including those of retired records, remain unchanged.

\begin{algorithm}[t]
\caption{\textsc{FilterCompIndividualTCT}: finite-horizon individual RDP filter for adaptive TCT}
\label{alg:filter_comp_individual_tct}
\begin{algorithmic}[1]
\Require Finite dataset $U$, adaptive analyst $\mathcal A$, horizon $H$, and the configuration and schedule specified above.
\State $V_{\le0}\gets()$; $L_0\gets U$; $F_0^{(z)}\gets(0,0,0)$ for every $z\in U$.
\For{$i=1,\ldots,H$}
    \State $\mathcal A(V_{<i})$ supplies $t_i,\mathcal M_i^{V_{<i}}$, and the required target or charge function.
    \State $\mathcal A_i\gets\{z\in L_{i-1}:\gamma_i^{V_{<i}}(z)=1\}$; $\mathcal C_i\gets\emptyset$.
    \State $\bar F_i^{(z)}\gets F_{i-1}^{(z)}$ for every $z\in U$.
    \For{each $z\in\mathcal A_i$}
        \If{$t_i=\mathrm{TCT}$}
            \State $a_i^{(z)}\gets\textsc{RegisterForTCT}(z,\bar F_i^{(z)})$.
        \Else
            \State $a_i^{(z)}\gets\textsc{ChargeNonTCT}(z,\bar F_i^{(z)},\varepsilon_i^{\prime(z)}(V_{<i}))$.
        \EndIf
        \If{$a_i^{(z)}=\textbf{true}$}
            \State $\mathcal C_i\gets\mathcal C_i\cup\{z\}$.
        \EndIf
    \EndFor
    \State $\bar L_i\gets(L_{i-1}\setminus\mathcal A_i)\cup\mathcal C_i$.
    \State Sample $R_i\leftarrow\mathcal M_i^{V_{<i}}(\bar L_i)$ and release it to $\mathcal A$.
    \State $F_i^{(z)}\gets\bar F_i^{(z)}$ for every $z\in U$; $\mathcal D_i^{\mathrm{post}}\gets\emptyset$.
    \If{$t_i=\mathrm{TCT}$ and $R_i\in\top_i^{V_{<i}}$}
        \For{each $z\in\mathcal C_i$}
            \State $c_i^{(z)}\gets\textsc{ChargeTargetHit}(z,F_i^{(z)})$.
            \If{$c_i^{(z)}=\textbf{false}$}
                \State $\mathcal D_i^{\mathrm{post}}\gets\mathcal D_i^{\mathrm{post}}\cup\{z\}$.
            \EndIf
        \EndFor
    \EndIf
    \State $L_i\gets\bar L_i\setminus\mathcal D_i^{\mathrm{post}}$; $V_{\le i}\gets(V_{<i},R_i)$.
\EndFor
\State \Return $V=V_{\le H}$.
\end{algorithmic}
\end{algorithm}

\subsection{Proof of the individual RDP filter theorem}
\label{subsec:individual_filter_proof}

We now prove the privacy guarantee of the individual filter constructed above. 
The proof follows the same template as the global RDP filter proof in \S\ref{app:rdp_filter_proof}, with a few additional ingredients needed for individual accounting: filtering must preserve the deletion-neighbor relation at a common prefix, and the per-record reservation must bound the stopped interaction's cumulative charge, including after retirement.

\paragraph{Filter invariant.} Here we formally prove the filter invariant in \eqref{eq:idp_invariant}.
\begin{lemma}[Per-record filter invariant]
\label{lem:individual-filter-invariant}
For every input record $z$ and round $i$, both the post-admission and post-round states satisfy
\begin{align*}
\bar S_i^{(z)}+T_{\bar J_i^{(z)}}\rho^{(z)}
\le\varepsilon_{\mathrm{RDP}}^{(z)},
\qquad
S_i^{(z)}+T_{J_i^{(z)}}\rho^{(z)}
\le\varepsilon_{\mathrm{RDP}}^{(z)}.
\end{align*}
Moreover,
\begin{align*}
\bar h_i^{(z)}=h_{i-1}^{(z)},\qquad
\bar J_i^{(z)}\in\{\bar h_i^{(z)},\bar h_i^{(z)}+1\},\qquad
J_i^{(z)}\in\{h_i^{(z)},h_i^{(z)}+1\},
\end{align*}
and
\begin{align*}
J_{i-1}^{(z)}\le\bar J_i^{(z)}\le J_i^{(z)}.
\end{align*}
If $z\in\mathcal C_i$ on a TCT round, then
$\bar J_i^{(z)}=h_{i-1}^{(z)}+1$.
\end{lemma}

\begin{proof}
At initialization, all coordinates vanish and $T_0=0$. Each successful pre-round check verifies the budget inequality before increasing $S$ or $J$; a failed check leaves the state unchanged. Neither pre-round routine changes the hit count, and successful TCT registration ensures $J=h+1$.

Note that only an attributed TCT hit changes the state after the release. The update $h\gets h+1$, $j\gets h$ preserves the numerical value of $j$ and hence the existing reservation. The index increases again only if the next boundary passes the budget check; otherwise the record retires with its last reservation intact. All other states remain unchanged. Induction gives the stated bounds and monotonicity.
\end{proof}

\paragraph{Common-prefix bookkeeping.}
Now fix an individual $x$ and a neighboring pair $(D^0,D^1)=(U,U^{-x})\in\mathcal S(x)$. We compare the filter's accounting states and decisions at the same fixed released prefix $v_{<i}$ under both datasets.

Since $x$ is not in $D^1$, the filter does not maintain an actual state for it in that execution. For the proof, we introduce a \emph{counterfactual state} for $x$ under $D^1$, initialized as $F_0^{(x),1}=(0,0,0)$. This state follows the same admission, accounting, and retirement rules as the state of $x$ under $D^0$, evaluated at the same released prefix. Once retired, its state remains unchanged. Importantly, this additional bookkeeping does not affect the actual execution on $D^1$.
Note that the filter invariant \eqref{eq:idp_invariant}, shown in Lemma~\ref{lem:individual-filter-invariant}, also applies to this counterfactual state.

\begin{lemma}[Common-prefix identity]
\label{lem:individual-common-prefix-id}
At every fixed admissible released prefix $v_{<i}$, all shared records $z\in U\setminus\{x\}$ have identical retained status, pre-round states, admission decisions, and post-admission states under both datasets. The actual state and live status of $x$ in world $0$ agree with its counterfactual counterparts in world $1$. The corresponding post-round identities hold at every fixed extended prefix $v_{\le i}$.
\end{lemma}
\begin{proof}
We proceed via induction on the round index.
The base case hold trivially at initialization. Suppose the identities hold after all rounds before round $i$. In particular, since the adversary observes the same prefix $v_{<i}$, for any $v_{<i}$, both worlds select the same round type, mechanism, target, and charge function. By deletion stability, each shared record has the same activity indicator. 
Moreover, its accounting state and retained status also agree by the induction hypothesis, so it faces the same budget check and receives the same admission decision and pre-round update. Similarly, the actual and counterfactual states of $x$ receive identical updates, since they have the same activity indicator, accounting state, and budget parameters, even though $x$ is actually not in world 1.

Similarly, at any common extended prefix $(v_{<i},r_i)$, both worlds observe the same target-hit indicator and therefore make identical post-round updates and retirement decisions for shared records, as well as the actual and counterfactual states of $x$. This completes the induction.
\end{proof}

\begin{corollary}[Filtered execution datasets preserve the deletion-neighbor pair (pinned to $x$) relation]
\label{cor:filtered-x-neighbors}
At every fixed admissible prefix $v_{<i}$, the execution datasets satisfy
\begin{align*}
\bar L_i^1(v_{<i})=\bar L_i^0(v_{<i})\setminus\{x\}.
\end{align*}
The same relation holds for the retained datasets after round $i$. Hence, the filtered inputs are either identical or is a deletion pair pinned to $x$.
\end{corollary}
\begin{proof}
By Lemma~\ref{lem:individual-common-prefix-id}, the two executions retain and admit exactly the same shared records, and only $x$ can differ, which concludes the proof.
\end{proof}

Now let $\chi_i^{(x),b}$ indicate that $x$ is live, active, and admitted at round $i$. As before, this indicator in world $1$, where $x$ is absent, is computed using its counterfactual accounting state. By the common-prefix lemma \ref{lem:individual-common-prefix-id}, both worlds make the same participation decision at any common released prefix. Thus, we can write $\chi_i^{(x),b}=\chi_i^{(x)}(V_{<i}^b)$, using a common function $\chi_i^{(x)}$. For a fixed prefix, let $Q_i^{b,v,(x)}:=\operatorname{Law}(\mathcal M_i^v(\bar L_i^b(v)))$ denote the output law on the filtered dataset in world $b$. By construction, if $\chi_i^{(x)}(v)=0$, the two output laws coincide, since either $x$ was excluded, making the inputs identical, or it remains but is inactive, so removing it does not change the output law. If $\chi_i^{(x)}(v)=1$, the filtered inputs differ by $x$ only, and thus the individual privacy guarantees apply.

\paragraph{Augmented and stopped augmented interactions.}
As in \S\ref{app:rdp_filter_proof}, we augment each participating TCT round with a branch-information microstep, for proof purposes. On a TCT round in which $x$ participates, the output law at a fixed prefix $v$ admits the mixture decomposition,
\begin{align*}
Q_i^{b,v,(x)}=p_i^{v,(x)}C_i^{v,(x)} +(1-p_i^{v,(x)})B_i^{b,v,(x)},
\end{align*}
where $\min_{b\in\{0,1\}}B_i^{b,v,(x)}(\top_i^v)\ge q$, $D_\alpha^{\leftrightarrow}(B_i^{0,v,(x)}\Vert B_i^{1,v,(x)})\le\rho^{(x)}.$

As in the global filter proof \S\ref{app:rdp_filter_proof}, we augment each output $R_i^b$ with a proof-only variable $W_i^{(x),b}$ that reveals the public branch when it occurs. Specifically, draw the latent branch indicator $Y_i^{(x),b}$, with $\Pr[Y_i^{(x),b}=1]=p_i^{v,(x)}$. If the public branch is selected, draw $X_i^{(x),b,\mathrm{pub}}\sim C_i^{v,(x)}$, set $W_i^{(x),b}=(1,X_i^{(x),b,\mathrm{pub}})$, and release $R_i^b=X_i^{(x),b,\mathrm{pub}}$. Otherwise, set $W_i^{(x),b}=w_\bot:=(0,\bot_W)$ and draw $R_i^b\sim B_i^{b,v,(x)}$. On all other rounds, set $W_i^{(x),b}=w_\bot$ and draw $R_i^b$ directly from $Q_i^{b,v,(x)}$, with $Y_i^{(x),b}=1$ by convention. Thus, the augmented transcript is $\widetilde V^{(x),b}=(\widetilde V_1^{(x),b},\ldots,\widetilde V_H^{(x),b})$, where $\widetilde V_i^{(x),b}=(W_i^{(x),b},R_i^b)$ 
Dropping the $W$-coordinates, via $V^b:=\operatorname{dropW}(\widetilde V^{(x),b})$, recovers the released transcript law.

Since the filter already tracks individual $x$'s non-TCT spending $S_t^{(x),b}$ and attributed hits $h_t^{(x),b}$, using the counterfactual state in world $1$, for the proof purposes, we only need to additionally count its participating private TCT calls. 
For actual rounds, let $Z_i^b=\mathbf1\{t_i^b=\mathrm{TCT},R_i^b\in\top_i^{V_{<i}^b}\}$ denote the observable target-hit indicator. The non-TCT spending, attributed hit count, and latent private-call count are defined as,
\begin{align*}
P_t^{(x),b}&:=\sum_{i=1}^t \chi_i^{(x),b}\mathbf1\{t_i^b=\mathrm{TCT}\}(1-Y_i^{(x),b}),
\qquad 0\le t\le H.
\end{align*}
In other words, $A_i^{(x),b}:=\mathbf1\{t_i^b=\mathrm{TCT}\}\chi_i^{(x),b}$ selects the TCT rounds in which $x$ participates, and $P_t^{(x),b}$ counts their private branches, starting from $P_0^{(x),b}=0$.
Hence, by individual TCT results from \S\ref{subsec:individual-tct} with the predictable mask $A_i^{(x),b}$, we have $\Pr_b[(\mathcal G_\infty^{(x),b})^c]\le\delta_\infty,$ where $\mathcal G_\infty^{(x),b}:=\{N_k^{(x),b}\le T_k\text{ for all }k\ge1\}.$

The stopped interaction clips the first participating private call that would exceed the current reservation. Specifically, after revealing the branch information but before sampling a private output, it checks whether $P_{i-1}^{(x),b}+1>T_{\bar J_i^{(x),b}}$. This yields a proof-only clipping time
\begin{align*}
\kappa_x^b:=\inf\bigl\{i\in\{1,\ldots,H\}:\ &\chi_i^{(x),b}=1,\ t_i^b=\mathrm{TCT},\ Y_i^{(x),b}=0, P_{i-1}^{(x),b}+1>T_{\bar J_i^{(x),b}}\bigr\},
\end{align*}
with $\inf\emptyset=\infty$, similar to the global filter. On an admitted private TCT round, $\bar J_i^{(x),b}=h_{i-1}^{(x),b}+1$, so clipping occurs precisely when the next private call would exceed the current reservation. Note that the decision is made after the branch-information microstep but before sampling the private output, exactly as in the global construction.

The proof-only stopped interaction follows the original augmented interaction until clipping. If clipping occurs, it suppresses the private output in that round and emits
the halt symbol $\bot_{\mathrm{aug}}=(w_\bot,\bot_{\mathrm{halt}})$ in that and every subsequent round. If clipping never occurs, the transcript is unchanged.
Formally, we define the stopping interaction as
\begin{align*}
\widetilde V_i^{(x),b,\star}
:=\begin{cases}
\widetilde V_i^{(x),b},&i<\theta_x^b,\\
\bot_{\mathrm{aug}},&i\ge\theta_x^b,
\end{cases}
\qquad 1\le i\le H,
\end{align*}
where $\theta_x^b = \min\{\kappa_x^b,H+1\}$
and write $\widetilde Q^{(x),b,\star}:=\operatorname{Law}(\widetilde V^{(x),b,\star})$. 
Note that clipping occurs only on a private branch, where the current branch-information value is already $w_\bot$.
Thus, it leaves that microstep unchanged and suppresses only the private output (before padding subsequent rounds).
Again, this stopping rule is used only to construct the stopped interaction for the proof purposes, while the actual individual filter continues operating on the retained dataset.

\begin{lemma}[Agreement with the individual stopped witness]
\label{lem:individual-stopped-agreement}
For each $b\in\{0,1\}$,
\begin{align*}
\Pr_b[\widetilde V^{(x),b}\ne\widetilde V^{(x),b,\star}]
\le\Pr_b[\kappa_x^b\le H]\le\delta_\infty.
\end{align*}
\end{lemma}
\begin{proof}
As in Lemma~\ref{lem:tct_rdp_filter_agreement}, the two interactions agree until clipping. If $\kappa_x^b=i\le H$, let $h=h_{i-1}^{(x),b}$. The current private call occurs no later than the next attributed hit, including in the artificial continuation. Hence, $N_{h+1}^{(x),b}
\ge P_i^{(x),b}
>T_{\bar J_i^{(x),b}}=T_{h+1}.$
Thus, $\{\kappa_x^b\le H\}\subseteq(\mathcal G_\infty^{(x),b})^c$, which has probability at most $\delta_\infty$.
\end{proof}

\paragraph{RDP analysis of the stopped augmented interaction.}
As in \S\ref{app:rdp_filter_proof}, we analyze each round in two microsteps: first revealing the branch information, then sampling the output.
We use the similar stopped filtrations of \S\ref{app:rdp_filter_proof} with the $x$-specific augmentation and we write, under either fixed world $b$, 
\begin{align*}
\mathcal F_{i-1}^{(x),\star}:=\mathcal F_0\vee\sigma(\widetilde V_{<i}^{(x),b,\star}) \text{ and }
\mathcal F_i^{W,(x),\star}:=\mathcal F_{i-1}^{(x),\star}\vee\sigma(W_i^{(x),b,\star}).
\end{align*}
These describe the information available before round $i$ and after its branch-information microstep, respectively.

In the output-microstep, we charge an output only when $x$ participates and the output is not suppressed by clipping, where a private TCT output incurs charge $\rho^{(x)}$, a non-TCT output incurs charge $\varepsilon_i^{\prime(x)}(v)$, and a public TCT output incurs zero charge. Formally, for a fixed stopped augmented prefix $\widetilde v$ and branch-information value $w$, we define the output-microstep charge
\begin{align*}
\rho_i^{(x)}(\widetilde v,w):=
\begin{cases}
0,&\text{if the output is suppressed or }\chi_i^{(x)}(v)=0,\\
0,&\text{on a (unsuppressed) participating public TCT branch},\\
\rho^{(x)},&\text{on a (unsuppressed) participating private TCT branch},\\
\varepsilon_i^{\prime(x)}(v),&\text{on a (unsuppressed) participating non-TCT round},
\end{cases}
\end{align*}
where $v=\operatorname{dropW}(\widetilde v)$, Once stopped, the first case applies without selecting another query. 

Since everything (including participation, branch type, clipping, etc.) are all determined by the history available after the branch-information microstep, $(\widetilde v,w)$, before the output is sampled, the realized charge
\begin{align*}
\rho_i^{(x),\star} :=\rho_i^{(x)}(\widetilde V_{<i}^{(x),b,\star},W_i^{(x),b,\star})
\end{align*}
is $\mathcal F_i^{W,(x),\star}$-measurable. As in the global analysis, the charge is predictable from the augmented history.

\begin{lemma}[Individual per-microstep RDP bounds]
\label{lem:individual-microstep-moment}
Let $K_i^{W,(x),b,\star}(\cdot\mid\widetilde v)$ and $K_i^{R,(x),b,\star}(\cdot\mid\widetilde v,w)$ be the conditional kernels of the two stopped microsteps. At every admissible fixed augmented prefix, the branch-information kernels coincide:
\begin{align*}
K_i^{W,(x),0,\star}(\cdot\mid\widetilde v)
=K_i^{W,(x),1,\star}(\cdot\mid\widetilde v).
\end{align*}
Moreover, for every admissible $(\widetilde v,w)$, the output kernels satisfy
\begin{align*}
D_\alpha^{\leftrightarrow}\left(
K_i^{R,(x),0,\star}(\cdot\mid\widetilde v,w)
\Vert
K_i^{R,(x),1,\star}(\cdot\mid\widetilde v,w)
\right)
\le\rho_i^{(x)}(\widetilde v,w).
\end{align*}
\end{lemma}
\begin{proof}
Fix a common stopped augmented prefix. If the interaction has not yet already stopped, a participating TCT round uses the same mixture parameter $p$ and public law $C$ in both worlds, so its branch-information kernels coincide.
On all other rounds (non-TCT or nonparticipating rounds), and after stopping, both kernels are just point mass $\delta_{w_\bot}$, since clipping occurs only on a private branch, where $W_i^{(x),b}=w_\bot$ already.

For the output microstep, fixing the current branch indicator, nonparticipating rounds have identical laws by Corollary~\ref{cor:filtered-x-neighbors} and the activity definition.
A private TCT output has RDP cost at most $\rho^{(x)}$, and a non-TCT output has RDP cost at most $\varepsilon_i^{\prime(x)}(v)$, by the assumed individual privacy bounds.
Thus, the same case analysis as in Lemma~\ref{lem:per_microstep_renyi_moment} gives the claimed bound with the $x$-specific charges.
\end{proof}

\begin{lemma}[Individual pathwise accounting bound]
\label{lem:individual-pathwise-accounting}
For every stopped augmented execution under either dataset, $ b\in\{0,1\}$,
\begin{align*}
\sum_{i=1}^H\rho_i^{(x),\star}
\le\varepsilon_{\mathrm{RDP}}^{(x)}.
\end{align*}
\end{lemma}
\begin{proof}
Fix $b\in\{0,1\}$ and drop its superscript. Let $t^\star=\theta_x-1$. The stopped interaction agrees with the augmented interaction through round $t^\star$ and incurs zero charge thereafter. Therefore, we have
\begin{align*}
\sum_{i=1}^H\rho_i^{(x),\star}
=S_{t^\star}^{(x)}+\rho^{(x)}P_{t^\star}^{(x)}.
\end{align*}
If $P_{t^\star}^{(x)}>0$, let $j\le t^\star$ be the last participating private TCT round. Since it was not clipped and reservation indices are nondecreasing, it follows that
\begin{align*}
P_{t^\star}^{(x)}=P_j^{(x)}
\le T_{\bar J_j^{(x)}}\le T_{J_{t^\star}^{(x)}}.
\end{align*}
When $P_{t^\star}^{(x)}=0$, this is trivial, since $T_k\ge0$. Finally, applying Lemma~\ref{lem:individual-filter-invariant} yields
\begin{align*}
\sum_{i=1}^H\rho_i^{(x),\star}
&\le S_{t^\star}^{(x)}+T_{J_{t^\star}^{(x)}}\rho^{(x)}\le\varepsilon_{\mathrm{RDP}}^{(x)}.
\end{align*}
\end{proof}

\begin{proposition}[RDP guarantee for the individual stopped augmented interaction]
\label{prop:individual-stopped-rdp}
For the fixed record and deletion pair,
\begin{align*}
D_\alpha^{\leftrightarrow}(\widetilde Q^{(x),0,\star}\Vert\widetilde Q^{(x),1,\star})
\le\varepsilon_{\mathrm{RDP}}^{(x)}.
\end{align*}
\end{proposition}
\begin{proof}
Lemma~\ref{lem:individual-microstep-moment} gives zero-cost branch-information microsteps and predictable output charges, and Lemma~\ref{lem:individual-pathwise-accounting} bounds their cumulative sum by $\varepsilon_{\mathrm{RDP}}^{(x)}$ on every execution. Then, we can apply the same conditional Renyi-moment argument of Proposition~\ref{prop:stopped_augmented_exact_rdp}, which concludes the proof.
\end{proof}

\begin{theorem}[Formal version of Theorem~\ref{thm:tct_individual_rdp}]
\label{thm:tct_individual_rdp-restatement}
Under the setup above, Algorithm~\ref{alg:filter_comp_individual_tct} satisfies $\delta_\infty$-approximate $(\alpha,\varepsilon_{\mathrm{RDP}}^{(x)})$-individual RDP for every record $x$.
\end{theorem}
\begin{proof}
Fix $x$ and $(D^0,D^1)\in\mathcal S(x)$. As in Theorem~\ref{thm:formal_tct_rdp_filter}, drop the $W$-coordinates of the stopped augmented transcripts, via $V^{(x),b,\star}:=\operatorname{dropW}(\widetilde V^{(x),b,\star})$ and $Q^{(x),b,\star}:=\operatorname{Law}(V^{(x),b,\star})$ for each $b\in\{0,1\}$. We suppress the $b$ dependence, as the arguments are the same.

By DPI and Proposition~\ref{prop:individual-stopped-rdp}, we have
\begin{align*}
D_\alpha^{\leftrightarrow}(Q^{(x),0,\star}\Vert Q^{(x),1,\star})
\le\varepsilon_{\mathrm{RDP}}^{(x)}.
\end{align*}
Moreover, Lemma~\ref{lem:individual-stopped-agreement} gives, for each $b\in\{0,1\}$,
\begin{align*}
\Pr_b[V^b\ne V^{(x),b,\star}]
&\le\Pr_b[\widetilde V^{(x),b}\ne\widetilde V^{(x),b,\star}]\le\delta_\infty.
\end{align*}
Since $x$ and the deletion pair were arbitrary, the claim follows.
\end{proof}

\section{Evaluations}
\subsection{Q4: Bound validity and tightness}
We validate Theorem \ref{thm:tct_individual_rdp}'s claim that Algorithm~\ref{alg:tct_individual_rdp} is $\delta_\infty$-approximate $(\alpha, B_x)$-individual RDP in two parts: \textit{correctness} (does the stated bound hold?) and \textit{tightness} (is the overhead structural or vacuous?). We draw $N  = 1 000 000$ independent sample paths. The waiting time between hits is sampled from a geometric distribution with success probability $q$ and $T_k$ (the total rounds to the $k$-th hit) is recorded for $k = 1,\ldots,50$. 

\begin{figure}
    \centering
    \includegraphics[width=1\linewidth]{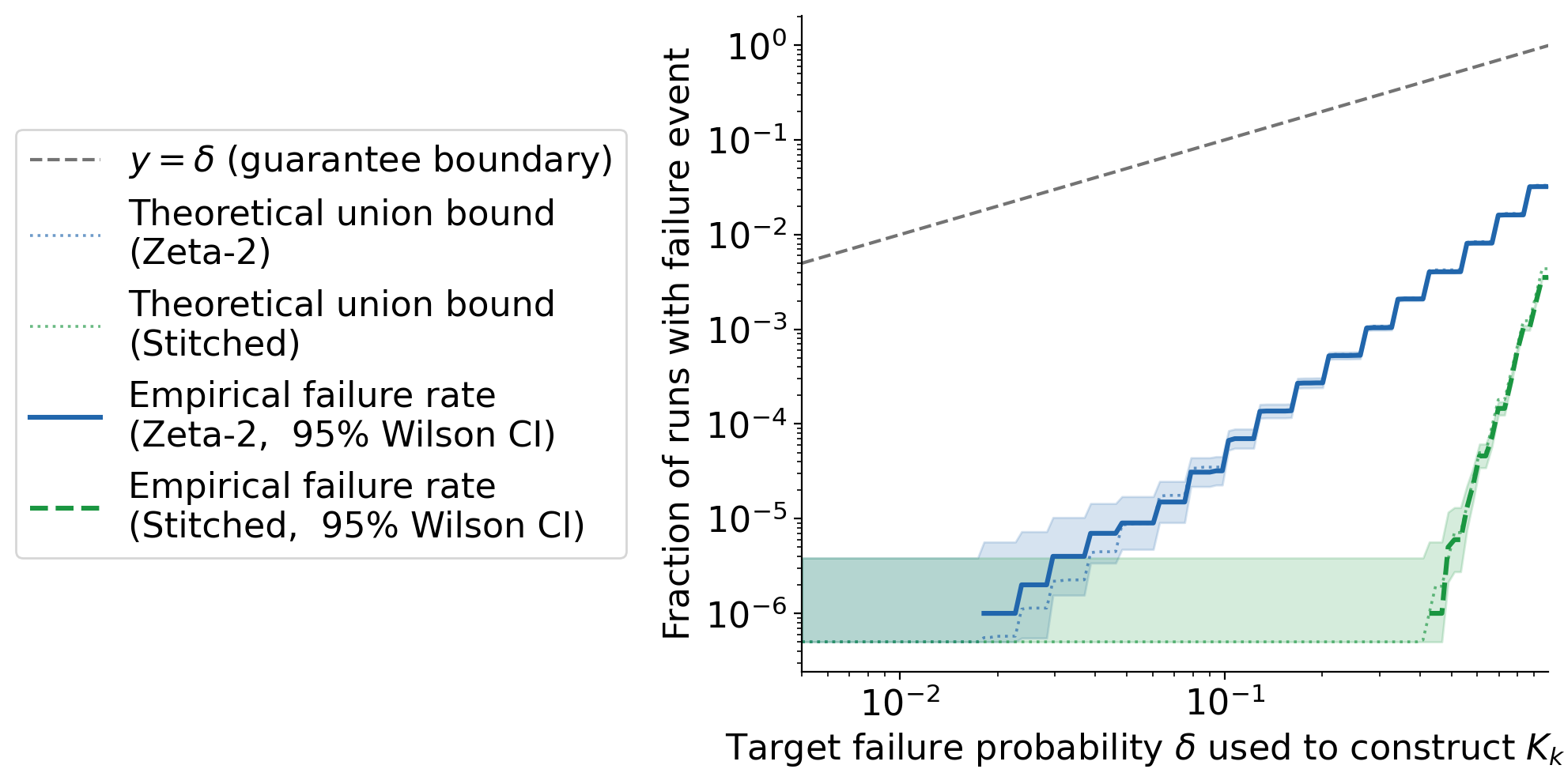}
    \caption{\textbf{Q4: Empirical failure rate vs. target $\delta$} ($\varepsilon=0.01$, $\alpha=75$, $N=1{,}000{,}000$ runs, $k\in[1,50]$). For each $\delta$, the bounds $K_k$ are recomputed and the fraction of runs where $K_k > N_k$ for any $k$ (the anytime failure event) is measured.}
    \label{fig:h2_failure}
\end{figure}

\textit{Correctness.}  Figure~\ref{fig:h2_failure} plots, for each $\delta \in [0.005,\,0.995]$, the fraction of runs in which $N_k > K_k$ for any $k \in [1,50]$ (the anytime failure event), together with the exact theoretical union bound $\sum_k P(N_k > K_k)$ computed via the NegBinom survival function and the $95\%$ Wilson confidence interval on each empirical estimate.

All empirical failure rates lie below the guarantee line $y=\delta$ across the tested range. We observe no statistically significant violation for either schedule: the Wilson intervals remain below the diagonal. In the small-$\delta$ regime, which is the most relevant for privacy accounting, the Stitched schedule has much lower empirical failure probability because its bound is more conservative at small $k$, while Zeta-2 remains safely below the target failure level.

\begin{figure}
    \centering
    \includegraphics[width=1\linewidth]{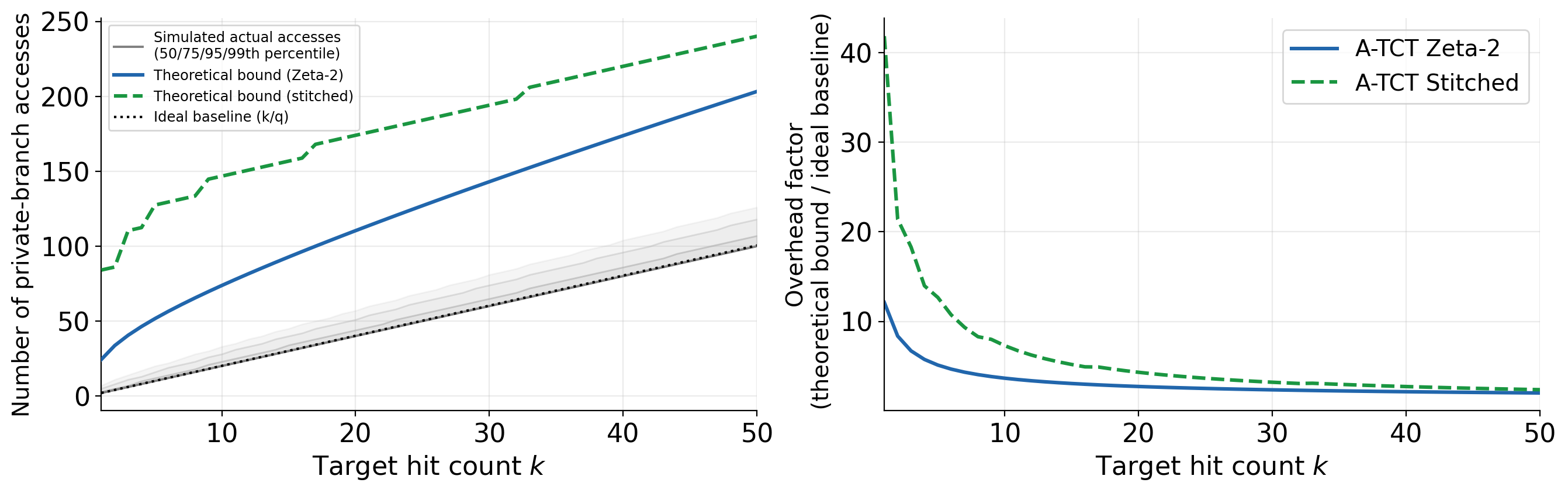}
    \caption{\textbf{Q4: Empirical private-branch accesses vs. theoretical anytime bounds.} \emph{Left}: number of private-branch accesses $N_k$ to realize $k$ target hits, estimated over $10^6$ independent runs ($\varepsilon{=}0.01$, $\alpha{=}75$, $\delta_\infty{=}10^{-2}$).  \emph{Right}: overhead factor $K_k / (k/q)$ for each schedule.}
    \label{fig:h2_bounds}
\end{figure}

\textit{Tightness.}
Figure~\ref{fig:h2_bounds} compares $K_k$ with empirical percentile bands of the $N_k$ distribution. The left panel plots the Zeta-2 and Stitched bounds against the empirical 50th, 75th, 95th, and 99th percentiles, together with the oracle cost $k/q$, which represents the idealized composition length one would pay if the realized hit count were known in advance and no anytime guarantee were required. The bounds lie above the high-percentile empirical trajectories for all $k \in [1,50]$, confirming that the guarantee is conservative but not vacuous. The right panel plots the overhead factor $K_k/(k/q)$. Both schedules approach $1$ as $k$ grows, while Stitched eventually becomes tighter than Zeta-2, reflecting its asymptotically smaller stitched overhead.

\subsection{Ablation Studies}
\label{sec:ablations}
We present three sensitivity sweeps to validate that the Q1 results are robust to the choices of RDP order $\alpha$, population distribution, and failure tolerance $\delta_\infty$.  All experiments use Scenario S1 (full participation, all-TCT rounds, $N=10{,}000$, $\varepsilon=0.01$, $\varepsilon_\mathrm{RDP}$ budget $= 1.0$) so that the baseline and adaptive methods differ only in the dimension being swept. Each sweep produces a \emph{user-retention} figure (fraction of users with remaining budget $>0$) and a \emph{mean remaining budget} figure.

\begin{figure}[h]
  \centering
  \includegraphics[width=\linewidth]{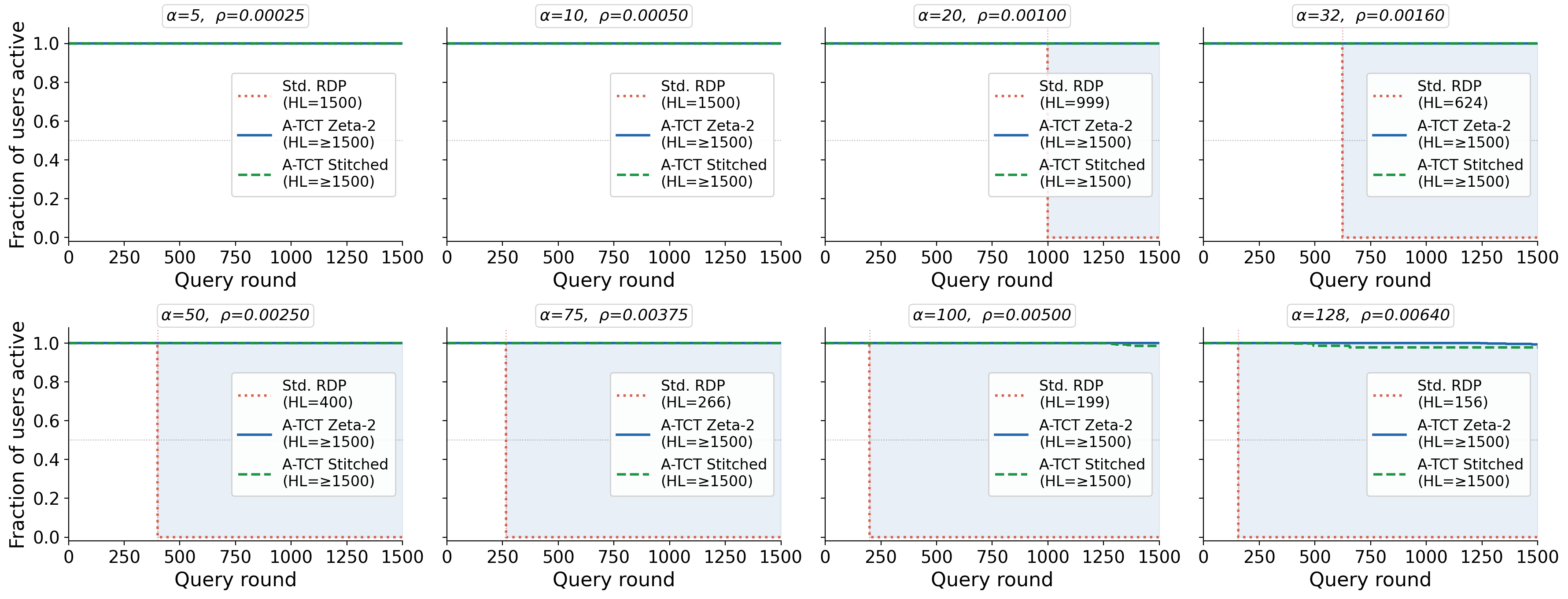}
  \caption{%
    \textbf{Alpha sweep --- user retention.}
    Fraction of users with remaining $\varepsilon_\mathrm{RDP}$ budget vs.\ query
    round for $\alpha \in \{5,10,20,32,50,75,100,128\}$. ($\varepsilon = 0.01$, $\delta = 10^{-2}$, S1)
  }
  \label{fig:abl-alpha-retention}
\end{figure}

\begin{figure}[h]
  \centering
  \includegraphics[width=\linewidth]{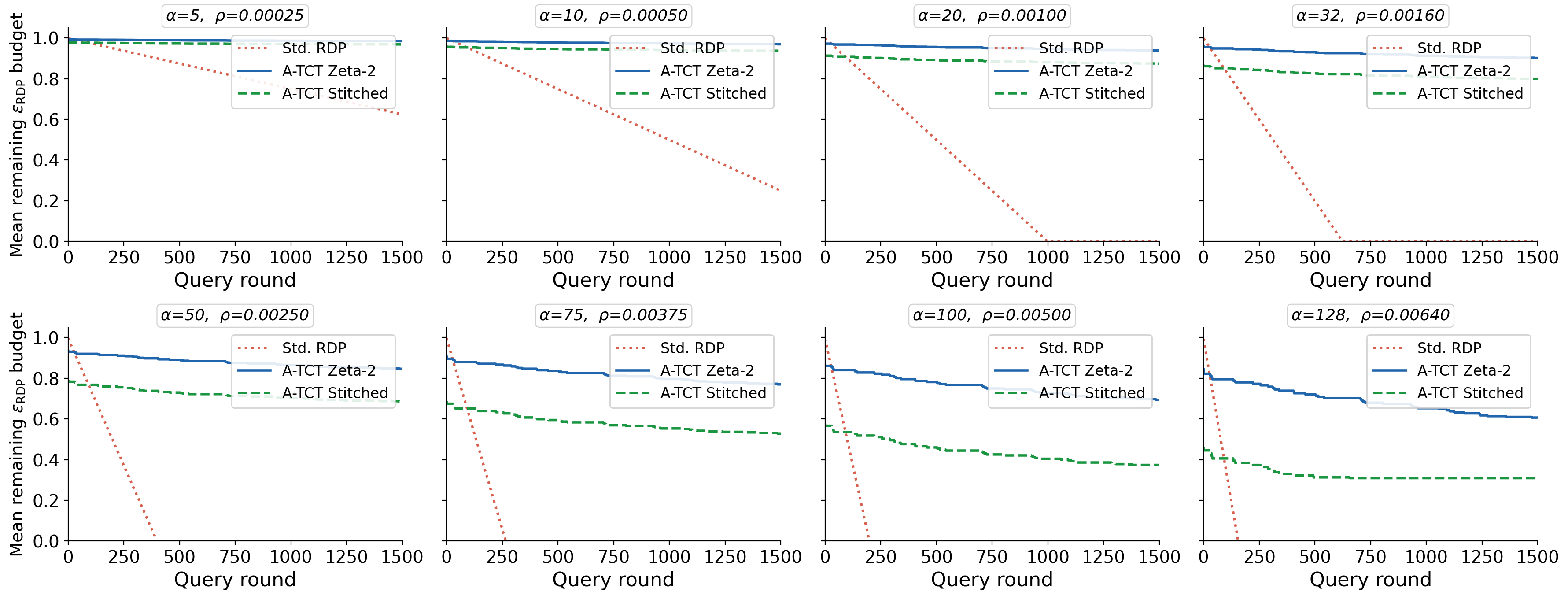}
  \caption{%
    \textbf{Alpha sweep --- mean remaining budget.}
    Mean per-user $\varepsilon_\mathrm{RDP}$ budget remaining vs.\ query round. ($\varepsilon = 0.01$, $\delta = 10^{-2}$, S1)
  }
  \label{fig:abl-alpha-budget}
\end{figure}

\textbf{RDP Order (Figures \ref{fig:abl-alpha-retention} and \ref{fig:abl-alpha-budget}).} We sweep $\alpha \in \{5, 10, 20, 32, 50, 75, 100, 128\}$ and observe the results in Figure \ref{fig:abl-alpha-retention} and Figure \ref{fig:abl-alpha-budget}. For $\alpha \le 10$, $\rho$ is so small that even standard IDP does not exhaust in 1{,}500 rounds (half-life $\ge 2{,}000$), making the comparison uninformative. For $\alpha \ge 20$, IDP half-lives fall to 999, 624, 400, 266, 199, and 156 rounds respectively, while A-TCT Zeta-2 and Stitched survive the full 1{,}500 rounds in every case.  The registration cost $K_1 \cdot \rho$ ranges from 0.6\% of budget at $\alpha=5$ to 15.6\% at $\alpha=128$ for Zeta-2 (53.8\% for Stitched at $\alpha=128$).  Even at $\alpha=128$, where Stitched pays more than half the budget up front, both adaptive methods outlast IDP by a wide margin because hits are rare ($q \approx 0.02$) and per-hit increments are sublinear.

We chose $\alpha=75$ as the main evaluation parameter: it places the IDP half-life at round 266---clearly visible inside the 1{,}500-round window---while keeping registration costs modest (9.1\% for Zeta-2, 31.5\% for Stitched).

\begin{figure}[h]
  \centering
  \includegraphics[width=\linewidth]{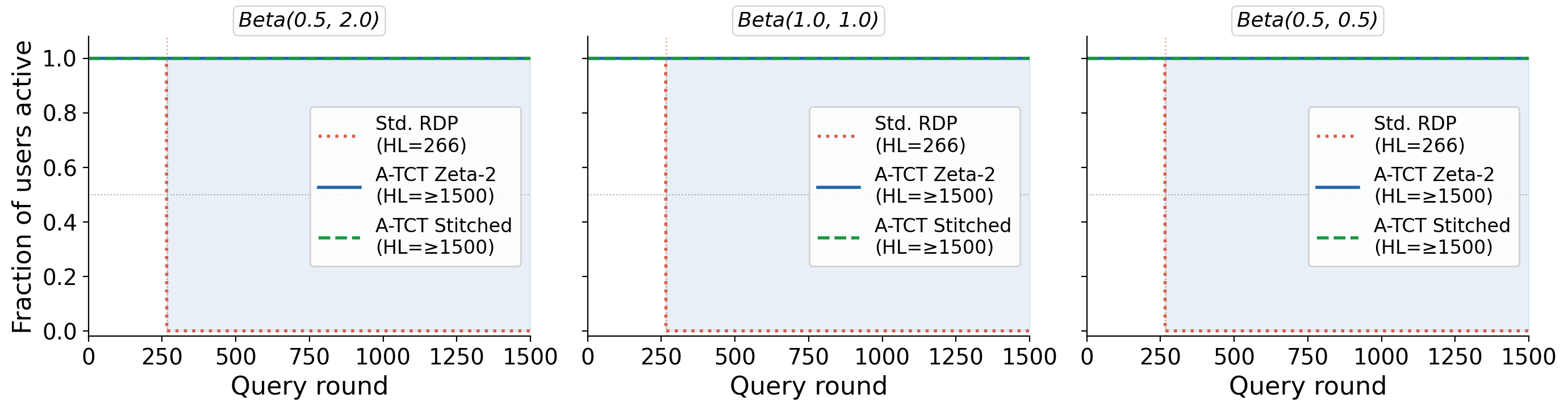}
  \caption{%
    \textbf{Population distribution sweep --- user retention.} ($\varepsilon = 0.01$, $\delta_{\infty} = 10^{-2}$, $\alpha = 75$, S1)
  }
  \label{fig:abl-pop-retention}
\end{figure}

\begin{figure}[h]
  \centering
  \includegraphics[width=\linewidth]{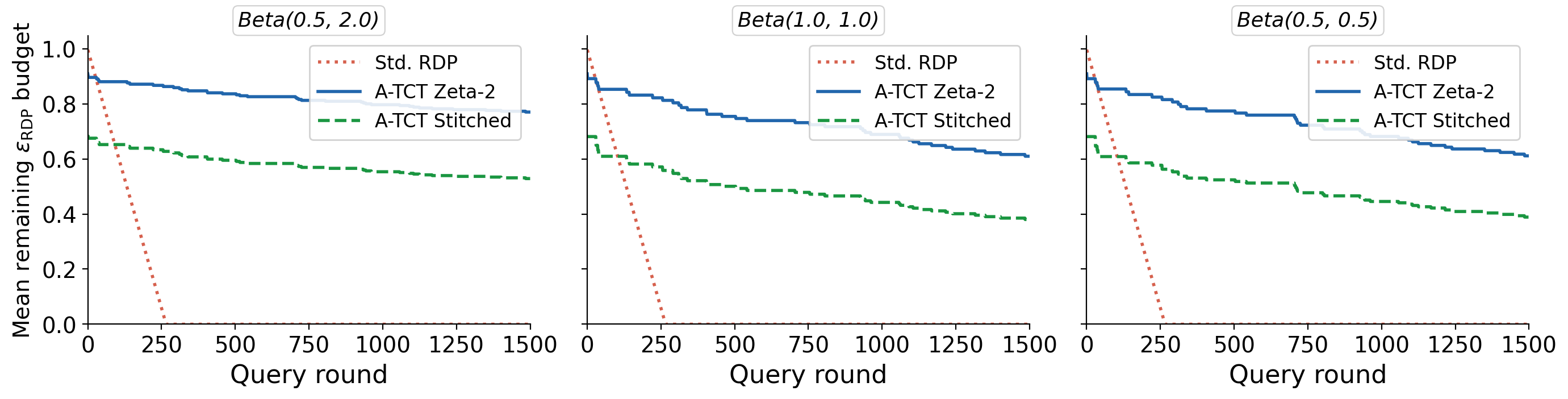}
  \caption{%
    \textbf{Population distribution sweep --- mean remaining budget.} ($\varepsilon = 0.01$, $\delta_{\infty} = 10^{-2}$, $\alpha = 75$, S1)
  }
  \label{fig:abl-pop-budget}
\end{figure}

\textbf{Population Distribution (Figures \ref{fig:abl-pop-retention} and \ref{fig:abl-pop-budget})} User conversion intensities are drawn from a Beta distribution whose shape determines how concentrated contributions are. We compare three regimes: \begin{itemize}
  \item \textbf{Beta(0.5, 2.0)} --- right-skewed, mean 0.20.  Most users contribute little; a heavy tail drives threshold crossings. 
  \item \textbf{Beta(1.0, 1.0)} --- uniform on $[0,1]$, mean 0.50.  Fully symmetric baseline.
  \item \textbf{Beta(0.5, 0.5)} --- bimodal (U-shaped), mean 0.50.  Users cluster near 0 or 1, representing near-binary conversion behavior.
\end{itemize}
In all three cases, the threshold $T$ is calibrated to maintain a 2\% empirical hit rate, so $q \approx 0.02$ regardless of distribution shape.  As a result, the Std. RDP half-life is 266 rounds and both A-TCT methods survive $\ge 1{,}500$ rounds for every distribution tested. The results confirm that the adaptivity advantage depends on the \emph{sparsity of threshold crossings} ($q \ll 1$), not on the specific shape of the contribution distribution. Our choice of Beta(0.5, 2.0) is motivated by empirical attribution data where conversion rates are typically low and unequal.

\begin{figure}[h]
  \centering
  \includegraphics[width=\linewidth]{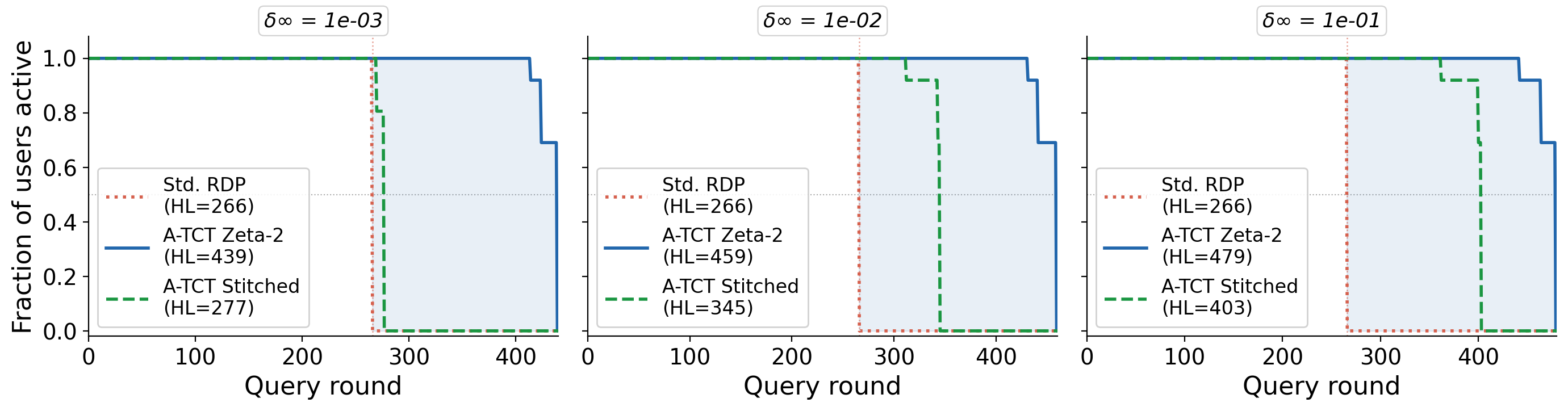}
  \caption{%
    \textbf{Delta sweep --- user retention.} ($\varepsilon = 0.01$, $\alpha = 75$, S1)
  }
  \label{fig:abl-delta-retention}
\end{figure}

\begin{figure}[h]
  \centering
  \includegraphics[width=\linewidth]{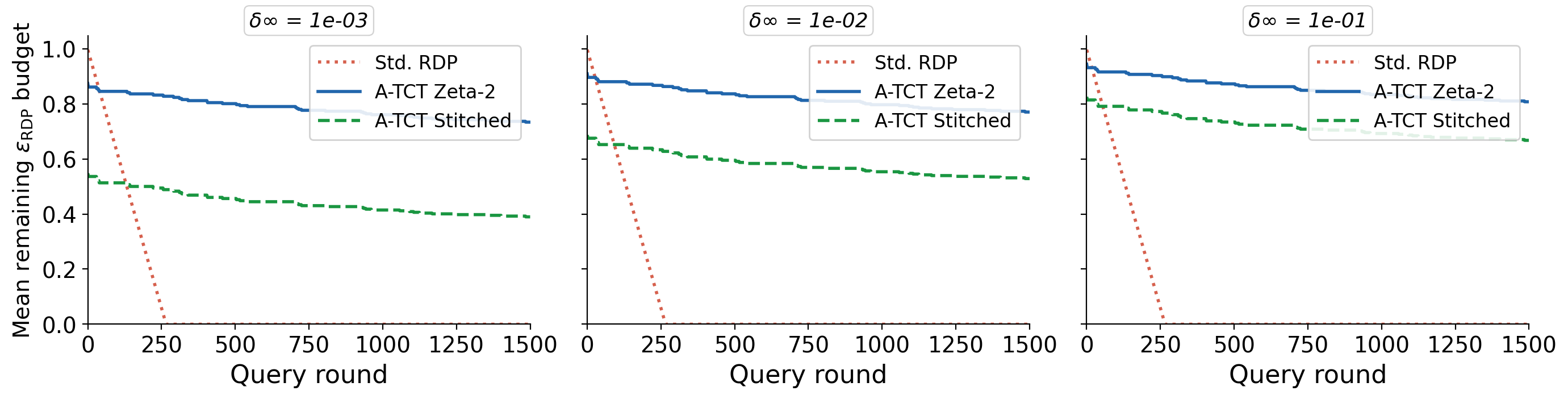}
  \caption{%
    \textbf{Delta sweep --- mean remaining budget.} ($\varepsilon = 0.01$, $\alpha = 75$, S1)
  }
  \label{fig:abl-delta-budget}
\end{figure}

\textbf{Failure Tolerance (Figures \ref{fig:abl-delta-retention} and \ref{fig:abl-delta-budget})}. We sweep $\delta_\infty \in \{10^{-3}, 10^{-2}, 10^{-1}\}$ under S1 with $\alpha = 75$.  The effect on Zeta-2 is mild: registration costs change from 12.6\% at $\delta_\infty=10^{-3}$ to 5.6\% at $\delta_\infty=10^{-1}$. Stitched is more sensitive---45.4\% to 17.6\%---because its schedule has a larger additive constant that amplifies the $\log(1/\delta_\infty)$ term. 

We chose $\delta_\infty = 10^{-2}$ as the main evaluation value.  It provides a moderately tight bound while keeping Stitched's registration cost below one third of the budget (31.5\%), preserving meaningful headroom over Std RDP.

\end{document}